\documentclass[twocolumn]{aastex702}
\usepackage{comment}
\usepackage{graphicx}
\usepackage{subcaption}
\usepackage{amsmath}

\usepackage{xcolor}

\begin{document}

\accepted{December 17, 2026}
\submitjournal{AJ}

\title{Orbit Recovery and Demographics from a Simulated Exo-Earth Survey with the Habitable Worlds Observatory}

\author[orcid=0009-0006-4626-832X,sname='Abbas']{Asif Abbas}
\affiliation{Dept of Astronomy, New Mexico State University, Las Cruces, NM 88003}
\email[show]{asif@nmsu.edu}  

\author[orcid=0000-0001-6975-9056, sname='Nielsen']{Eric L. Nielsen} 
\affiliation{Dept of Astronomy, New Mexico State University, Las Cruces, NM 88003}
\email{}

\author[orcid=0000-0003-1212-7538, sname='Macintosh']{Bruce Macintosh}
\affiliation{UC Observatories, Astronomy \& Astrophysics Department, University of California Santa Cruz, CA 95064, USA}
\email{}

\author[orcid=0000-0002-9156-9651, sname='Smith']{Adam J. R. W. Smith}
\affiliation{Dept of Astronomy, New Mexico State University, Las Cruces, NM 88003}
\email{}

\author[orcid=0000-0003-2461-6881, sname='Peck']{Anne E. Peck} 
\affiliation{Dept of Astronomy, New Mexico State University, Las Cruces, NM 88003}
\email{}

\author[orcid=0009-0008-9687-1877, sname='Roberson']{William Roberson} 
\affiliation{Dept of Astronomy, New Mexico State University, Las Cruces, NM 88003}
\email{}

\author[orcid=0000-0002-3199-2888, sname='Blunt']{Sarah Blunt}
\affiliation{Department of Astronomy \& Astrophysics, University of California, Santa Cruz, CA 95064, USA}
\email{}

\author[orcid=0000-0003-4150-841X]{Elisabeth R. Newton}
\affiliation{Department of Physics and Astronomy, Dartmouth College, Hanover, NH 03755, USA}
\email{}

\author[orcid=0000-0002-8035-4778]{Jessie Christiansen}
\affiliation{NASA Exoplanet Science Institute, IPAC, MS 100-22, Caltech, 1200 E. California Blvd, Pasadena, CA 91125}
\email{}

\author[orcid=0000-0002-6939-9211]{Tansu Daylan}
\affiliation{Department of Physics and McDonnell Center for the Space Sciences, Washington University, St. Louis, MO 63130, USA}
\email{}

\author[orcid=0000-0001-8189-0233]{Courtney Dressing}
\affiliation{Department of Astronomy, 501 Campbell Hall \#3411, University of California, Berkeley, CA 94720, USA}
\email{}

\author[orcid=0000-0001-5737-1687]{Caleb K.\ Harada}
\affiliation{Department of Astronomy, 501 Campbell Hall \#3411, University of California, Berkeley, CA 94720, USA}
\affiliation{Institute for Astronomy, University of Hawai`i, 2680 Woodlawn Drive, Honolulu, HI 96822, USA}
\affiliation{Department of Earth Sciences, University of Hawai`i at Man\=oa, 1680 East-West Road, Honolulu, HI 96822, USA}
\email{}

\author[orcid=0000-0002-7084-0529]{Stephen R. Kane}
\affiliation{Department of Earth and Planetary Sciences, University of California, Riverside, CA 92521, USA}
\email{}

\author[orcid=0000-0002-7670-670X]{Malena Rice}
\affiliation{Department of Astronomy, Yale University, New Haven, CT 06511, USA}
\email{}

\author[orcid=0000-0003-1445-9923]{Romy Rodr\'iguez Mart\'inez}
\affiliation{Center for Astrophysics \textbar \ Harvard \& Smithsonian, 60 Garden St, Cambridge, MA 02138, USA}
\email{}

\author[orcid=0000-0002-6650-3829]{Sabina Sagynbayeva}
\affiliation{Department of Physics and Astronomy, Stony Brook University, Stony Brook, NY 11794, USA}
\email{}

\begin{abstract}
The Habitable Worlds Observatory (HWO) aims to obtain reflected-light spectra of $\sim25$ exo-Earths for biosignature searches, requiring both high-contrast direct imaging and precise orbital characterization. Yet a single detection of an exo-Earth candidate does not alone capture whether it remains in the habitable zone for the duration of its orbit, or whether the resulting catalog can support unbiased demographic inference. We generate a SAG13-based small planet population ($0.5-3.4\,R_\oplus$, $0.03-10$ yr) around 98 ExEP Tier A/B targets, simulate multi-epoch observations with a 6m class telescope, fit orbital posteriors and infer demographic trends. We compare a uniform eight-epoch cadence with an adaptive ``detect-fit-schedule" strategy, then infer occurrence rates across nine combinations of inner working angle ($0.04'', 0.06'',0.08''$) and contrast floor ($10^{-9},10^{-10},10^{-11}$) using architecture-dependent completeness maps. In a controlled post-detection comparison at a contrast floor of $2.5\times10^{-11}$, adaptive scheduling classifies 13 of 24 exo-Earths at 95\% confidence by epoch 4, compared to 8 under uniform scheduling. Across the architecture grid, contrast dominates exo-Earth recovery: at $10^{-9}$, only $0-5$ exo-Earths are detected, whereas architectures with contrast $\leq10^{-10}$ and inner working angle $\leq0.06''$ detect $\geq18$. A smaller inner working angle nevertheless improves demographic constraints at poor contrast. We conclude that contrast and cadence act as complementary levers: contrast sets the detectable planet sample, while adaptive cadence reduces the follow-up required to turn detections into high-confidence habitable zone classifications and provide orbital constraints for demographic inference.
\end{abstract}


\section{Introduction}
A central goal of the next flagship direct imaging mission, the Habitable Worlds Observatory (HWO), is to obtain reflected-light spectra of $\sim25$ temperate, terrestrial exo-Earths for biosignature searches \citep{Decadal2020}. Meeting this goal requires detecting Earth-size planets in the habitable zones (HZs) of nearby FGK stars and monitoring their orbits to confirm sustained HZ membership throughout their orbit. Practically, these requirements translate into stringent starlight suppression and angular resolution, i.e., contrast floors $\lesssim10^{-10}$ and small inner working angles (IWA), applied to a carefully curated nearby target list \citep[e.g.][]{mamajek2024-starlist, Tuchow2024-HPICList}.

Mission performance for HWO and other future direct imaging missions has traditionally been framed in terms of exo-Earth yield: the number of exo-Earth candidates expected as a function of instrument parameters, astrophysical assumptions, and observing strategy. Early completeness-based frameworks formalized the probability that a planet around a given star would be detectable in a single observation, subject to both angular separation and planet-star contrast limits \citep{Brown2005-CompletenessBasedYield}. Subsequent work extended this idea to dynamic completeness, in which non-detections at one epoch modify the ensemble of planets that remain detectable at later epochs and therefore inform the timing of revisits \citep{Brown2010-CompletenessBasedYield}. This completeness-based view was later incorporated into increasingly sophisticated yield-optimization and mission-simulation frameworks. The Altruistic Yield Optimization framework used completeness calculations to optimize target selection and exposure time allocation for maximizing exo-Earth candidate yield \citep{Stark2014-AYO}. This approach was later extended to multi-visit surveys, including the optimization of repeat observations and the time required for spectral characterization \citep{Stark2015-ApertureSizeDIMission}. In parallel, full mission-simulation frameworks generated ensembles of synthetic observing timelines, allowing yield metrics to be evaluated under explicit assumptions about the planet population, target list, observatory constraints, and instrument model \citep{Savransky2010, Savransky2016-exosims1, Morgan2019-EXOSIMS}. Together, these studies established exo-Earth yield as the standard metric for comparing direct imaging architectures and survey strategies, and showed that predicted yield depends on both the hardware design and the adopted survey optimization framework \citep{Stark2019-ExoEarthYield, Gaudi2020}.

Yield estimates provide the necessary starting point for evaluating future direct imaging missions, but a single detection of a candidate planet in the HZ of its star is not yet a confirmed exo-Earth. A single image provides only the sky-projected position and planet-star flux ratio of a candidate: the projected position does not uniquely determine the planet's three-dimensional separation or orbital phase, while the reflected-light flux ratio depends jointly on radius, albedo, phase angle, and star-planet separation. These degeneracies can produce substantial false-positive populations. For example, \citet{Guimond2018-FalsePositives} found that, in their simulated blind single-epoch search, 77\% of detected Earth-twin candidates were not true Earth twins, with the false positive rate reduced, but still not eliminated, when orbital phase information was assumed.

Multi-epoch astrometry provides one route to breaking these degeneracies. By measuring the motion of a candidate on the sky, repeated imaging can constrain the orbit, especially the semi-major axis and eccentricity, to the precision needed to assess whether the planet remains in the HZ for the duration of its orbit. Previous studies have shown that a small number of well-spaced detections can be highly informative for this purpose under favorable assumptions \citep{Guimond2019-ThreeEpochs, RomeroWolf2021-StarshadeRendezvous}. However, the efficiency of this process depends on when revisits occur, whether the planet is detectable at those epochs, and how instrumental limits such as IWA and contrast shape the accessible orbital phase space \citep[e.g.][]{Kane2013-Eccentricities, Kane2018-Eccentricity-MaximumAngSeparation}.

In this work, we focus on this post-detection problem of converting candidate detections into exo-Earths with constrained orbits. We simulate HWO-like observations of nearby stars, fit orbits to the relative astrometry, and compare strategies for selecting follow-up epochs. Our adaptive strategy uses the current orbit posterior to favor revisit times when HZ-consistent and HZ-inconsistent orbital solutions are maximally separated in the sky. This allows us to test whether the timing of follow-up imaging can reduce the number of observations required to establish HZ membership.

Beyond the detection and characterization of exo-Earths, HWO will also constrain the demographics of other exoplanets, especially small terrestrial planets and sub-Neptunes at wider separations than can be reached by transit missions \citep[e.g.][]{petigura2013-keplerOR, fressin2013-keplerOR, Silburt2015_KeplerPop, Hsu2019-KeplerDR25+GaiaDR2-OR, bryson2021-keplerOR}. Improved occurrence rates for these planets help place exo-Earths in the context of small planet populations and inform planet formation theories \citep[e.g.,][]{howard2012-keplerOR, Fulton2017-RadiusGap, Hsu2019-KeplerDR25+GaiaDR2-OR, Nielsen2019}. The fidelity of these demographic constraints depends on the choice of telescope architecture and observing cadence. For close-in, terrestrial planets, contrast and IWA jointly determine the range of separations and brightnesses accessible to the survey, and orbit recovery from multi-epoch astrometry sets the precision of the recovered orbital parameters for demographic inference. In this work, we also vary IWA and contrast to quantify how HWO-like architectures propagate from planet detections to completeness-weighted recovery of the underlying occurrence distribution.

Overall, we connect instrument architecture (IWA and contrast) and observing cadence to two coupled outcomes: (1) how HZ membership can be established with the fewest number of follow-up visits to provide spectral follow-up candidates, and (2) the fidelity of completeness-weighted demographics on the detected exoplanet population.

The paper is organized as follows: Section \ref{Sec: Methods} describes the targets, planet population, and orbit-fitting framework. Section \ref{Sec: Cadence} analyzes cadence performance for HZ classification in both number of epochs and elapsed calendar time. Section \ref{Sec: Demographics} presents our completeness-weighted demographic model and validation before comparing architectures and testing occurrence model assumptions.

\section{Methods} \label{Sec: Methods}

\subsection{Target Stars} \label{Sec: Target Stars}

Our simulations use the 98 Tier A and Tier B stars from the NASA Exoplanet Exploration Program (ExEP) Mission Star List for the Habitable Worlds Observatory (HWO) \citep{mamajek2024-starlist}. This list, compiled in response to the Astro2020 Decadal Survey’s call for a high-contrast direct imaging mission, identifies the most promising nearby targets for an exo-Earth survey. These stars are considered promising because their habitable zones (HZs) are at least partially accessible to a coronagraph with an inner working angle of $\sim$70 mas and a contrast floor of $4\times10^{-11}$, the instrumental assumptions used in constructing the list of Tier A and B stars. Spanning mid-F to early-M spectral types ($\sim$0.44-1.39 $\mathrm{M_\odot}$, $\sim$0.02-3.25 $\mathrm{L_\odot}$), this sample provides a representative set of nearby stars accessible to HWO.

Tier A stars are the most favorable targets: bright, with well-separated HZs free of known disruptive giant planets or significant dust. Tier B stars meet more relaxed criteria: they may be binaries, host optically thin cold disks, or have HZ planets that are fainter and/or closer in. \citet{mamajek2024-starlist} also provide stellar properties such as mass and luminosity, which we use to define each star's HZ boundaries and to set detectability constraints in our completeness calculations.

\subsection{Habitable Zone} \label{Sec: Habitable Zone + exo-Earths}
For each star in the target list, the HZ edges are defined using the empirical ``Recent Venus" and ``Early Mars" limits from \citet{kopparapu2013-hz}, and scaling by stellar luminosity:  
\begin{equation} \label{eqn:HZ}
    HZ_{\rm in} = \sqrt{\frac{L}{1.78}}, \qquad
    HZ_{\rm out} = \sqrt{\frac{L}{0.32}},
\end{equation}
where $L$ is the stellar luminosity in units of $L_\odot$, and the resulting distances are in au. 

A planet is considered to be in the HZ if both periastron and apastron are inside the HZ. We define our exo-Earths as HZ planets with radii in the range $0.8-1.4\,R_{\oplus}$. This fixed-radius cut is motivated by the exo-Earth candidate definitions used in yield studies, which typically adopt an upper bound near $1.4\,R_\oplus$ and an insolation-dependent lower bound \citep[e.g.][]{Stark2015-ApertureSizeDIMission, Morgan2021-EPRVYield}. For the lower bound, we use $0.8\,R_\oplus$, the Earth-equivalent value of the lower bound adopted by \citet{Morgan2021-EPRVYield}, as a simple uniform criterion across the sample. Having established the target catalog and defined the HZ, we proceed to generate synthetic planetary systems around each star.

\subsection{Occurrence Rate Model} \label{Sec: OR Model}
We model planet occurrence rates using the prescription from NASA’s ExoPAG Study Analysis Group 13 (SAG13; \citealt{belikov2017-sag13}). SAG13 derived these rates by compiling occurrence measurements from multiple Kepler and radial velocity studies and mapping them onto a standardized grid in orbital period and planet radius. Rather than relying on a single analysis, they adopted an ensemble approach, taking median values and quantiles across studies to capture both statistical uncertainties and methodological systematics. SAG13 parametrizes the number of planets per logarithmic interval in radius ($R$) and orbital period ($P$) as:
\begin{equation} \label{eqn:SAG13}
\frac{d^2N}{d\ln R\,d\ln P} = \Gamma R^\alpha P^\beta .
\end{equation}
The model includes a break at $R = 3.4\,R_\oplus$, informed by \citet{burke2015}, who identified a statistically significant change in the occurrence rate distribution near this radius in the Kepler GK-dwarf sample. We use SAG13 in the small-planet regime ($R < 3.4\,R_\oplus$), where $\Gamma = 0.38$, $\alpha = -0.19$ (radius exponent), and $\beta = 0.26$ (period exponent). This regime encompasses exo-Earths, which are primary targets for HWO, along with super-Earths and sub-Neptunes, which dominate Kepler occurrence rate statistics \citep[e.g.][]{howard2012-keplerOR, fressin2013-keplerOR, dressing&charbonneau2013-small-planet-OR}.

We adopt SAG13 as our occurrence rate model because it provides a community-vetted, Kepler-based framework, consolidating multiple occurrence rate studies into a single parametric form for simulating mission yields. It is also widely used as the baseline in HWO yield analyses \citep[e.g.][]{Morgan2021-EPRVYield, Morgan2024} and other general yield studies \citep[e.g.][]{Stark2019-ExoEarthYield, Dulz2020-RV-DI-Yield}, ensuring comparability with prior work. Although derived for G-type stars, we apply it to our target list containing late-F to K stars, assuming similar occurrence rates across this range. This choice does not significantly affect our results, given the broad consistency of FGK occurrence rates in Kepler \citep[e.g.][]{howard2012-keplerOR, fressin2013-keplerOR, petigura2013-keplerOR, burke2015, bryson2021-keplerOR}. More fundamentally, one of HWO's central science goals is to directly measure this occurrence rate. Our aim here is therefore not to test the validity of SAG13 itself, but to assess how HWO architectures impact HZ recovery and demographics under a reasonable occurrence rate model.

\subsection{Planet Generation} \label{Sec: Planet Gen}
For each star in the target list, we evaluate the SAG13 joint probability density function (PDF) spanning $0.5$-$3.4\,R_\oplus$ in radius and $0.03$-$10$ years in orbital period. Our chosen radius range is broader than in previous HWO yield studies \citep[e.g.][]{Morgan2024, stark2024-HWOYield}, which have primarily focused on exo-Earth candidates ($\sim$0.6-1.4\,$R_\oplus$). By encompassing the full SAG13 small-planet regime, our range extends both below the traditionally defined exo-Earth band and above it, capturing smaller terrestrial planets as well as super-Earths and sub-Neptunes. This broader scope enables us to evaluate overall yield and demographic trends for all planets likely detectable by HWO.

Our chosen period range corresponds to a semi-major axis range of $\sim$0.1-5 au for a Solar-mass star, sufficient to encompass the HZs of all stars in our sample. The range also includes planets on interior and exterior orbits that cross the HZ due to eccentricity \citep{kane&gelino2012-eccentric-planets-HZ, Kane2013-Eccentricities, kopparapu2013-hz}.

Integrating the SAG13 PDF over these bounds gives an expected 3.80 planets per star. The actual number of planets per target star is then drawn from a Poisson distribution with this mean. In our representative realization, this procedure produced 390 planets across the 98 targets, resulting in 3.98 planets per star. Poisson scatter introduces star-to-star variation in planet multiplicity, which propagates through our completeness and orbit-recovery calculations.

\subsection{Planet Properties} \label{Sec: Planet Prop}
\begin{figure}[htbp]
    \centering
    \includegraphics[width=0.47\textwidth]{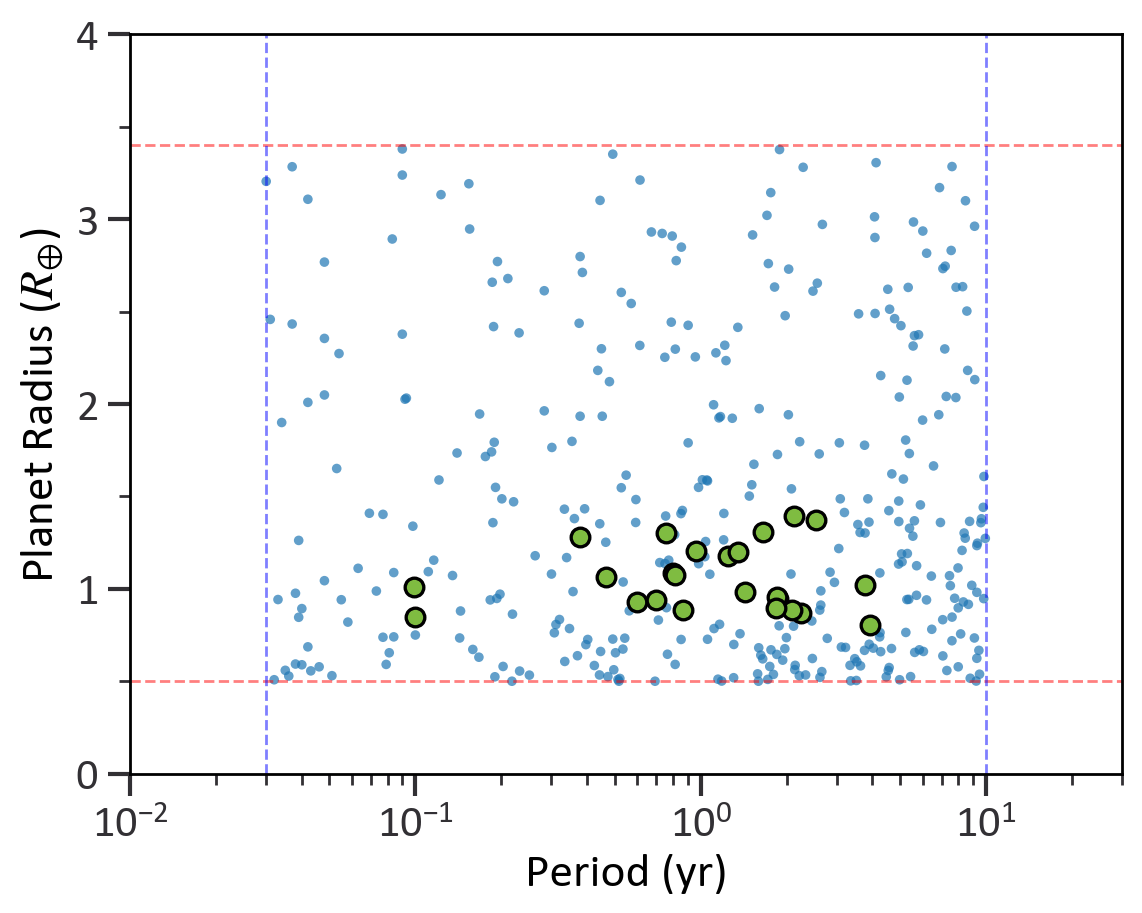}
    \caption{Simulated planet population in radius-period space, sampled from the SAG13 double power-law occurrence rate model. Red horizontal lines mark the adopted radius range ($0.5$-$3.4\,R_\oplus$), and blue vertical lines denote the period range ($0.03$-$10$ yr). Green circles represent the 24 exo-Earths in the sample (HZ planets with $R\in (0.8, 1.4)R_\oplus$). The increasing planet density toward longer periods and smaller radii reflects the positive period slope ($\beta$) and negative radius slope ($\alpha$) of the SAG13 occurrence rate model.}
    \label{fig:period_vs_radius}
\end{figure}

We generate planetary radii and orbital periods by sampling from the SAG13 $(\log R, \log P)$ distribution (Section~\ref{Sec: OR Model}), using inverse transform sampling over the bounds defined in Section~\ref{Sec: Planet Gen}. The resulting distribution is shown in Figure~\ref{fig:period_vs_radius}.

Planet masses are then inferred from radii using the probabilistic mass-radius relation from \texttt{Forecaster} \citep{Chen2017-Forecaster}. Geometric albedos are assigned using a simplified mass-dependent empirical prescription anchored to the \texttt{Forecaster} mass regime boundaries. Small planets ($M_p < 10\,M_\oplus$) are assigned albedos drawn from a truncated normal distribution centered on Earth-like values (mean 0.3, clipped between 0.15-0.6) consistent with the range found in terrestrial planets \citep{hu2012}. Neptunes and sub-Neptunes ($M_p\geq10$) are assigned albedos from a Beta distribution, reflecting the comparatively lower reflectivities of colder, Neptune-like atmospheres (e.g., \citealt{cahoy2010}).

Orbital elements are sampled as follows: inclinations follow a $\sin i$ distribution; arguments of periastron, longitudes of ascending node, and mean anomalies are drawn uniformly from $[0, 2\pi]$; and eccentricities are drawn from a Rayleigh distribution with scale parameter $\sigma = 0.061$, consistent with Kepler multi-planet systems \citep{Sagear2023-smallPlanetEcc, Gilbert2025-PlanetEcc} and broadly representative of theoretical expectations \citep{Ormel&Liu2018}.  

The planet population is generated using our custom analysis pipeline, which incorporates adapted components from the open-source EXOSIMS framework \citep{Savransky2016-exosims1, Delacroix2016-exosims2}.

\subsection{Simulated Observations}
For each planet in the simulated population, we compute the sky-projected separation and position angle implied by its Keplerian orbital elements at each observational epoch. For detected planets, we generate synthetic astrometric measurements by adding independent Gaussian noise to the separation and position angle. We adopt a separation uncertainty of $\sigma_\rho=3$ mas and a position-angle uncertainty of
\begin{equation}
    \sigma_{\rm PA} = \frac{\sigma_\rho}{\rho},
\end{equation}
where $\rho$ is the planet's true projected angular separation. This prescription approximates an isotropic 3 mas sky-plane astrometric uncertainty in separation--position angle coordinates. Non-detections provide no astrometric measurement and are therefore not included as constraints in the orbit fit. This assumed precision is consistent with astrometric performance adopted in prior Roman CGI and HWO yield studies \citep[e.g.][]{Gaudi2020, Stark2015-ApertureSizeDIMission}.

\subsection{Orbit Fitting} \label{Sec: Orbit Fitting}
We fit the relative astrometry using a custom Python orbit-fitting package that combines Orbits For The Impatient (OFTI; \citealt{blunt2017-ofti}) rejection sampling with Markov Chain Monte Carlo (MCMC), following the strategy outlined by \citet{nielsen2014-mcmc}. We fit six independent parameters: the logarithm of the semi-major axis, eccentricity, cosine of the inclination, argument of periastron, longitude of the ascending node, and the orbital phase $\tau$ at a reference epoch. These correspond to the six Keplerian elements $(a,e,i,\omega,\Omega,\tau)$ corresponding to semi-major axis, eccentricity, inclination, argument of periastron, longitude of the ascending node and the epoch of periastron passage, with the orbital period computed from $a$ and the stellar mass using Kepler's Third Law. We adopt a log-uniform prior on $a$ within the specified fitting bounds, a Beta$(0.867,3.03)$ eccentricity prior \citep{kipping2013-betaecc}, an isotropic orientation prior uniform in $\cos i$, and uniform priors on $\omega$, $\Omega$, and $\tau$.

For a single astrometric epoch, OFTI draws eccentricity, inclination, argument of periastron, and orbital phase from the adopted priors, perturbs the measured separation and position angle according to their uncertainties, and analytically rescales the semi-major axis and rotates the longitude of the ascending node so that each trial orbit passes through the perturbed sky position. For two epochs, the first observation serves as the OFTI anchor. These trial orbits are propagated to the second epoch and retained by rejection sampling with probability $\exp(-\chi^2/2)$, where $\chi^2$ includes the separation and position angle residuals at the second epoch. If a low acceptance rate prevents OFTI from producing the requested sample within 300 seconds, the accepted trials are used to initialize an MCMC fit to both epochs.

For three or more detected epochs, we sample the posterior with the affine-invariant ensemble sampler implemented in \texttt{emcee} \citep{foremanmackey2013-emcee}. We adopt independent Gaussian likelihoods for the measured separation and position angle, calculating position angle residuals using the smallest angular difference. When available, posterior samples from the preceding fit are used to initialize the walkers. Otherwise, an OFTI fit to the first two epochs provides the initial sample pool. For the final orbit fits, we use 100 walkers for 20,000 steps, discard the first 2,000 steps as burn-in, and flatten the remaining chains to obtain the orbital posteriors.

\section{Observing Cadence Strategies for HZ Characterization} \label{Sec: Cadence}
\subsection{Motivation}
A central goal of HWO is to identify and characterize 25 planets in the HZ as prime candidates for biosignature searches, as highlighted by the Astro2020 Decadal Survey \citep{Gaudi2020, Decadal2020}. To reach this goal, a planet’s orbit must be constrained well enough to confirm that it remains in the HZ over time. This demands precise estimates of semimajor axis and eccentricity, which can only be constrained through multiple observations.  

Although additional observations improve orbital constraints, HWO cannot devote unlimited visits to a single system without sacrificing coverage across the broader target list. The challenge, therefore, is to constrain orbital parameters and establish HZ membership with as few observations as possible. The critical factor in addressing this challenge is observing cadence, since the timing of visits dictates how much each new epoch improves orbital constraints.

We consider two contrasting cadence strategies with the same total number of visits per target. The first is a uniform cadence, in which each planet is observed on a fixed cycle for eight epochs. The second is an adaptive cadence, in which initial detections are followed by orbit fitting, and subsequent visits are scheduled to maximize the predicted divergence between HZ-consistent (both periastron and apastron in the HZ) and HZ-inconsistent orbital solutions. By applying both strategies to simulated HWO observations, we assess how efficiently each achieves robust HZ classification, providing guidance for HWO mission design and future direct imaging surveys.

\subsection{Instrument Architecture and Detection Criteria}
We model a simplified HWO-like visible-band coronagraph characterized by a primary diameter of $6$ m, an inner working angle (IWA) of 60 mas, an outer working angle (OWA) of $1''$, and a total throughput of 0.27 at 0.6 $\mu$m. These choices approximate the HabEx visible-band coronagraph \citep{Gaudi2020} and serve as a proxy for HWO. We consider two fixed contrast floors of $4\times10^{-11}$ and $2.5\times10^{-11}$, consistent with the assumptions used in constructing the ExEP Mission Star List \citep{mamajek2024-starlist}.  

Planets are considered detected when two conditions are satisfied:  
\begin{enumerate}
    \item the projected angular separation lies within the working angles;  
    \item the planet-star contrast ratio exceeds the adopted contrast floor.  
\end{enumerate}

The contrast ratio is given by:
\begin{equation} \label{Eqn : Contrast}
    \epsilon = A \left(\frac{R_p}{r}\right)^2 \Phi(\alpha),
\end{equation}
where $A$ is the geometric albedo, $R_p$ the planet radius, $r$ the star-planet separation, and $\Phi(\alpha)$ the Lambertian phase function at phase angle $\alpha$:  
\begin{equation}
    \Phi(\alpha) = \frac{1}{\pi} \left[\sin(\alpha) + (\pi - \alpha)\cos(\alpha)\right].
\end{equation}

In multi-planet systems, we assume perfect deconfusion i.e. each detection is uniquely associated with the correct planet. This isolates cadence performance from source-confusion effects. In practice, confusion may occur in crowded systems or with irregularly spaced observations, but dedicated tools and methods (e.g., \cite{Morgan2021-EPRVYield}, \citealt{pogorelyuk2022-deconfuser}, \cite{Hasler2026-Deconfuser}) address this issue.  

Observations are capped at eight epochs per star for both cadence strategies, regardless of detection success, to approximate scheduling constraints for a flagship mission such as HWO. This is a finite revisit budget motivated by previous multi-epoch direct imaging studies. Prior work has shown that three to four successful detections can be sufficient to constrain the orbit of an exo-Earth candidate under favorable assumptions, while HabEx/LUVOIR-style observing scenarios require repeated photometric detections after discovery before committing to spectral characterization \citep{Guimond2019-ThreeEpochs, RomeroWolf2021-StarshadeRendezvous, Morgan2021-EPRVYield}. Multi-visit yield studies likewise treat revisits as a limited resource, optimizing the number and timing of repeat observations rather than assuming unlimited follow-up \citep{Stark2015-ApertureSizeDIMission}. We therefore adopt eight attempted epochs as a deliberately generous upper limit that allows for intermittent non-detections. As shown below, this is sufficient: the vast majority of simulated HZ exo-Earths are classified within eight epochs. 

To isolate cadence-driven effects, we adopt idealized observing conditions. We neglect additional noise sources, including quasi-static speckles, zodiacal and exozodiacal dust, telescope jitter, PSF variability, background sources, and albedo variability, and we hold instrument throughput fixed in time. Under these assumptions, no spurious detections arise from backgrounds or instrumental artifacts. This provides an optimistic baseline against which to compare cadence strategies. In Section \ref{Sec: Noise Model}, we return to the consequences of this assumption in the context of demographic inference by comparing the noise-free optimistic baseline with an exposure time limited noise model.

\subsection{Cadence Strategies}
With the detection framework established, we now examine how scheduling choices affect orbit recovery, and by extension, HZ classification. For each fitted orbit, the orbital posterior used for classification consists of $N_{\rm samp} = 500$ draws from the accepted OFTI rejection sampling or the MCMC posterior, and 2,000 for the illustrative examples (Figures \ref{fig:orbit_fit_short_period}, \ref{fig:orbit_fit_long_period}, \ref{fig:orbit_fit_long_period_edge_on}). In the MCMC case, burn-in samples are discarded and the remaining chains are concatenated before draws. For each posterior draw $i$, we compute the periastron and apastron distances, $q_i=a_i(1-e_i)$ and $Q_i=a_i(1+e_i)$, to check whether the planet stays in the HZ if it was to trace this orbit. The probability that this planet remains in the HZ as derived from the orbital posteriors is then:
\begin{equation} \label{Eqn: HZ Classification}
    p_{\rm HZ}=\frac{1}{N_{\rm samp}}\sum_{i=1}^{N_{\rm samp}}
\mathbb{I}\left(q_i\geq HZ_{\rm in}\ \land\ Q_i\leq HZ_{\rm out}\right)
\end{equation}

where $\mathbb{I}$ is an indicator function that maps draws from the posterior that satisfy the HZ limits to 1 and all other draws to 0. We report classifications at the 68\% and 95\% levels, corresponding to $p_{\rm HZ}\geq0.68$ and $p_{\rm HZ}\geq0.95$, respectively.

We apply this orbit recovery framework to both our chosen cadences to evaluate their efficiency in HZ classification for candidate exo-Earths.

\subsubsection{Uniform Cadence} 

In the uniform cadence, visits are spaced evenly in time, independent of planet detections or orbital fits. Instead of adopting the same interval for all stars, we scale revisit times to the characteristic orbital period of the HZ. Specifically, the interval is set to one quarter of the orbital period at the geometric mean of the HZ edges:  
\begin{equation}\label{eqn:HZscaling}
    P_{HZ} = \sqrt{\frac{a_{HZ}^3}{M_\star}}, \qquad 
    a_{HZ} = \sqrt{HZ_{\rm in}\,HZ_{\rm out}},
\end{equation}
where $M_\star$ is the stellar mass in solar units, and $HZ_{\rm in}$ and $HZ_{\rm out}$ are the inner and outer HZ edges in au from \citet{kopparapu2013-hz} (Equation \ref{eqn:HZ}). For a star with solar mass and luminosity, this prescription gives a revisit interval of approximately 3.7 months. The interval varies with both stellar mass and luminosity, accounting for differences in HZ orbital periods while retaining the simplicity of a uniform, feedback-free schedule.

\subsubsection{Adaptive Cadence} \label{Sec: Adaptive Cadence}

The adaptive cadence is designed to prioritize rapid HZ classification in the fewest possible epochs by leveraging the information gained per epoch. After an initial planet detection, we fit orbital posteriors to the astrometry using the methods described in Section \ref{Sec: Orbit Fitting}. These samples are then classified as HZ-consistent or HZ-inconsistent, depending on whether the orbit remains confined to the HZ, following Equation \ref{Eqn: HZ Classification}. An orbit is considered HZ-consistent if both its periastron and apastron lie within the host star's HZ.  

After classifying posterior samples as HZ-consistent or inconsistent, we propagate the fitted orbits forward in time to predict on-sky positions of the planet at future epochs. The next observation time is chosen by maximizing an objective function that balances information gain against geometric observability:
\begin{equation} 
    J(t) = \Delta(t) \times p_\mathrm{geom}(t).
\end{equation}
Here, $\Delta(t)$ measures the predicted separation between the HZ-consistent and inconsistent orbital classes relative to their internal spreads. The factor $p_\mathrm{geom}(t)$ is the posterior probability that the planet lies within the instrument working angle limits at time $t$:

\begin{equation} \label{Eqn: p_geom}
p_\mathrm{geom}(t)=\frac{1}{N_{\rm samp}} \sum_{i=1}^{N_{\rm samp}}\mathbb{I}(\text{IWA} \leq \rho(\boldsymbol{\theta_i}, t) \leq \text{OWA})
\end{equation}

where $\boldsymbol{\theta_i}$ denotes the six Keplerian orbital elements defined in Section \ref{Sec: Orbit Fitting}, $\rho(\boldsymbol{\theta_i}, t)$ is the projected sky-separation for a given set of Keplerian elements at time $t$, $N_{\rm samp}$ is the number of draws from the orbital posterior, and $\mathbb{I}$ is an indicator function that maps draws from the orbital posterior that satisfy the working angle constraints at time $t$ to 1 and all other draws to 0.

We emphasize that $p_\mathrm{geom}$ is a geometric observability proxy used only for adaptive scheduling. It is distinct from the simulated detection criterion, which includes both working angle and contrast limits consistent with previous direct-imaging completeness works \citep[e.g.][]{Brown2005-CompletenessBasedYield, Brown2010-CompletenessBasedYield}. We do not include contrast in $p_\mathrm{geom}$, because doing so for a specific detected planet would require assumptions or priors on the planet radius, albedo, and phase function. These quantities are degenerate in reflected-light observations and are not generally known after the initial imaging epochs \citep[e.g.][]{Guimond2018-FalsePositives, Guimond2019-ThreeEpochs}. Including contrast in the initial epochs would consequently require imposing priors on radius, albedo, and atmospheric reflectance. The latter is a valid extension, but would make the scheduler explicitly population and atmosphere-model dependent. We therefore design the adaptive cadence to isolate the orbital information of future epochs without assumptions on a planet population or an atmospheric reflectance model. This choice can slow classification in instances where a planet meets working angle constraints but is not above the contrast floor. In a realistic mission scenario, appropriate modeling can be done on each detected exo-Earth candidate to incorporate contrast limitations into the adaptive scheduler, thereby reducing the odds of a non-detection.

Maximizing $J(t)$ therefore selects epochs that are both informative for orbit recovery and geometrically observable within the adopted working angle limits. Formal definitions and implementation details are provided in Appendix \ref{App: Adaptive Cadence}.

For systems with multiple detected planets, we evaluate the objective function $J(t)$ independently for each planet. For each planet, we identify the epoch $t_{\star}$ that maximizes its objective function. We then compare the $J(t_{\star})$ across planets and select the planet-epoch pair with the largest $J(t_{\star})$. In this way, the scheduler prioritizes the planet for which the next observation is expected to provide the greatest incremental leverage on HZ classification, subject to the same detectability constraints described above. 

After each subsequent detection, the orbit is refitted using all available data, and the scheduling step is repeated until the eight-epoch limit is reached.

To maintain realistic mission scheduling, adaptive observations are constrained to occur at least one quarter of the HZ orbital period (Equation \ref{eqn:HZscaling}) and at most one year after the previous epoch. The lower bound prevents visits from being scheduled so closely that projected motion is negligible, while the upper bound avoids gaps so long that classification would be delayed beyond mission-relevant timescales.

If a planned adaptive-epoch visit does not detect the planet (due to contrast or separation limits), we retain the most recent orbital posteriors and re-maximize $J(t)$ to select the next epoch. This preserves the possibility of achieving HZ classification in later observations. However, a non-detection at an epoch chosen to maximize $J(t)$ yields no new information and consequently slows classification. 

Classification is considered complete when the posterior reaches 95\% confidence for either HZ-consistent or HZ-inconsistent classification. In practice, such a definitive classification could serve as a natural stopping point. For comparability, however, all targets in our simulations are observed to eight epochs.  

Once a planet has been classified, the adaptive cadence shifts from maximizing separation between HZ-consistent and inconsistent orbits to maximizing the internal spread of the posterior distribution (again weighted by detectability). This strategy tightens orbital constraints, with a successful detection yielding the largest reduction in orbital uncertainty and efficiently constraining the underlying orbit.

\begin{figure*}[htbp]
    \centering
    \begin{subfigure}[t]{\textwidth}
        \centering
        \includegraphics[width=\textwidth]{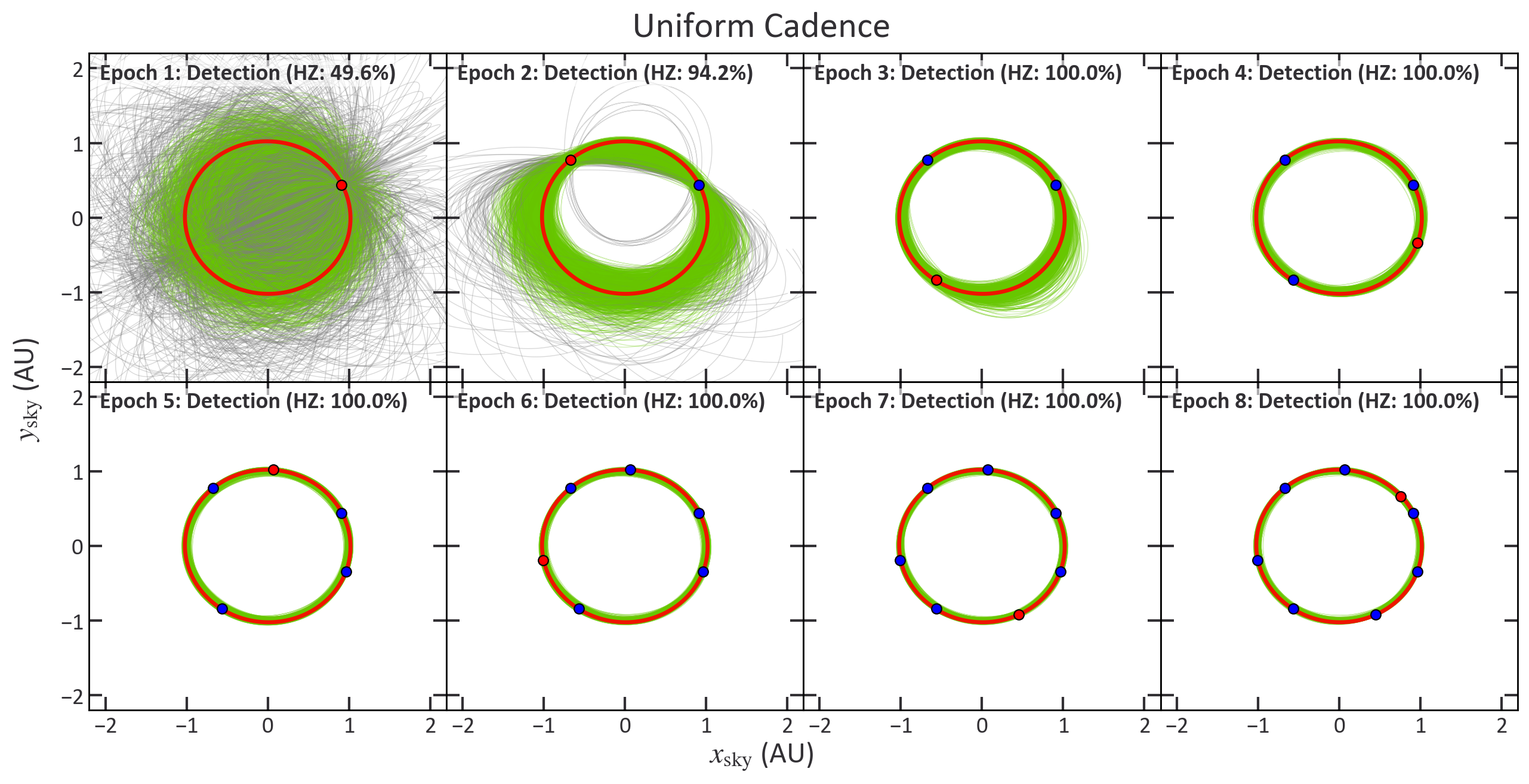}
        \label{fig:orbit_fit_short_period_simple}
    \end{subfigure}

    \begin{subfigure}[t]{\textwidth}
        \centering
        \includegraphics[width=\textwidth]{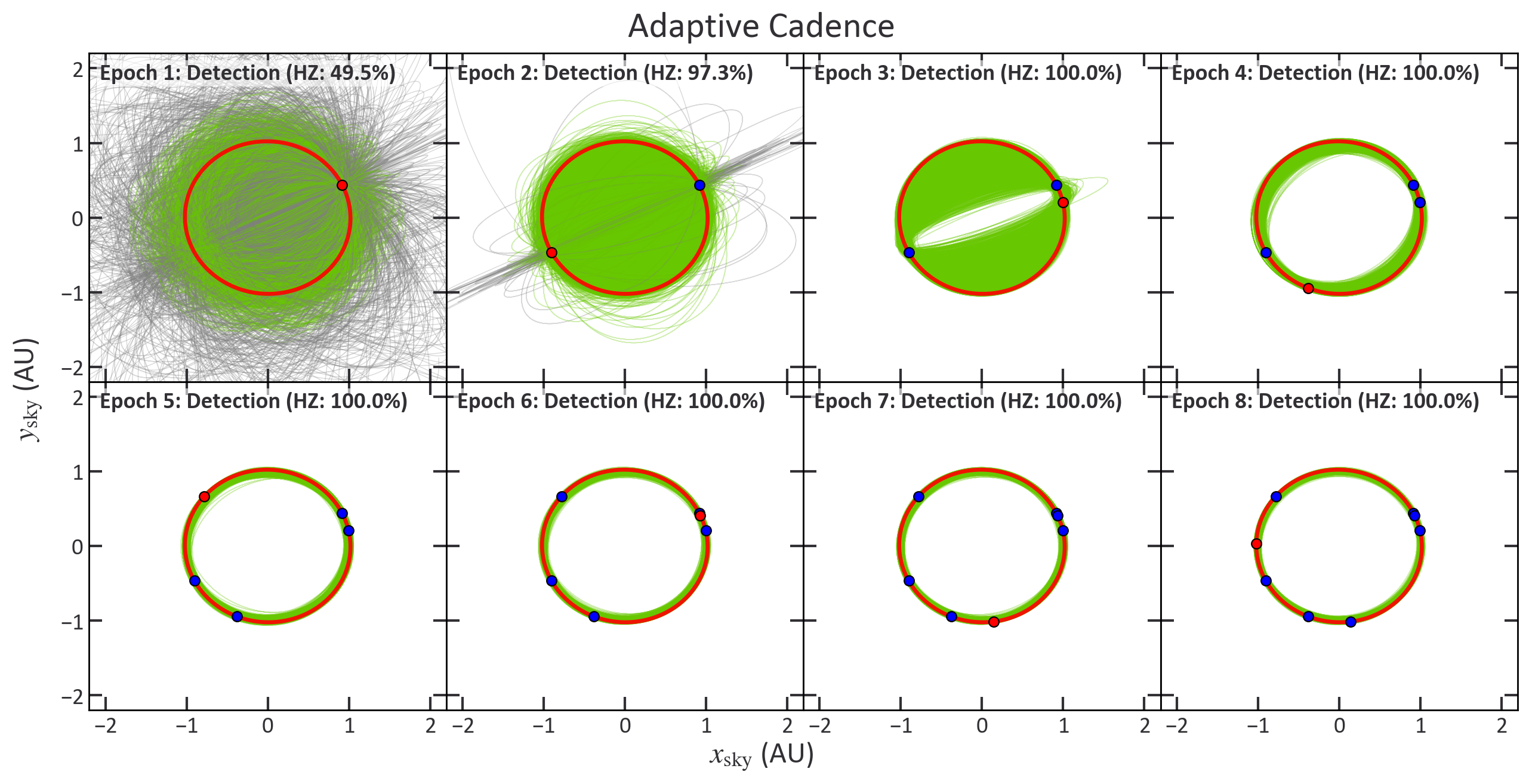}
        \label{fig:orbit_fit_short_period_adaptive}
    \end{subfigure}

    \caption{
    2000 draws from the orbital posteriors across eight epochs for the uniform (top) and adaptive (bottom) cadence strategies, shown for a large planet on a circular, face-on orbit ($R_p = 3.4\,R_\oplus$, $P = 1$ yr, $e=0$, $i = 8.1^\circ$, $M_\star = 1.08\,M_\odot$; true orbit shown in thick red). Red points mark the most recent observation, blue points previous epochs. The text shows whether the current epoch was a detection, and what the current HZ confidence is (Equation \ref{Eqn: HZ Classification}). Green and gray curves denote HZ-consistent and inconsistent orbital posteriors respectively. The planet is detectable at all times, so both cadences rapidly achieve classification and converge on the orbit. For bright, continuously visible planets, adaptive scheduling offers no significant advantage over uniform spacing.
    }
    \label{fig:orbit_fit_short_period}
\end{figure*}

\begin{figure*}[htbp]
    \centering
    \begin{subfigure}[t]{\textwidth}
        \centering
        \includegraphics[width=\textwidth]{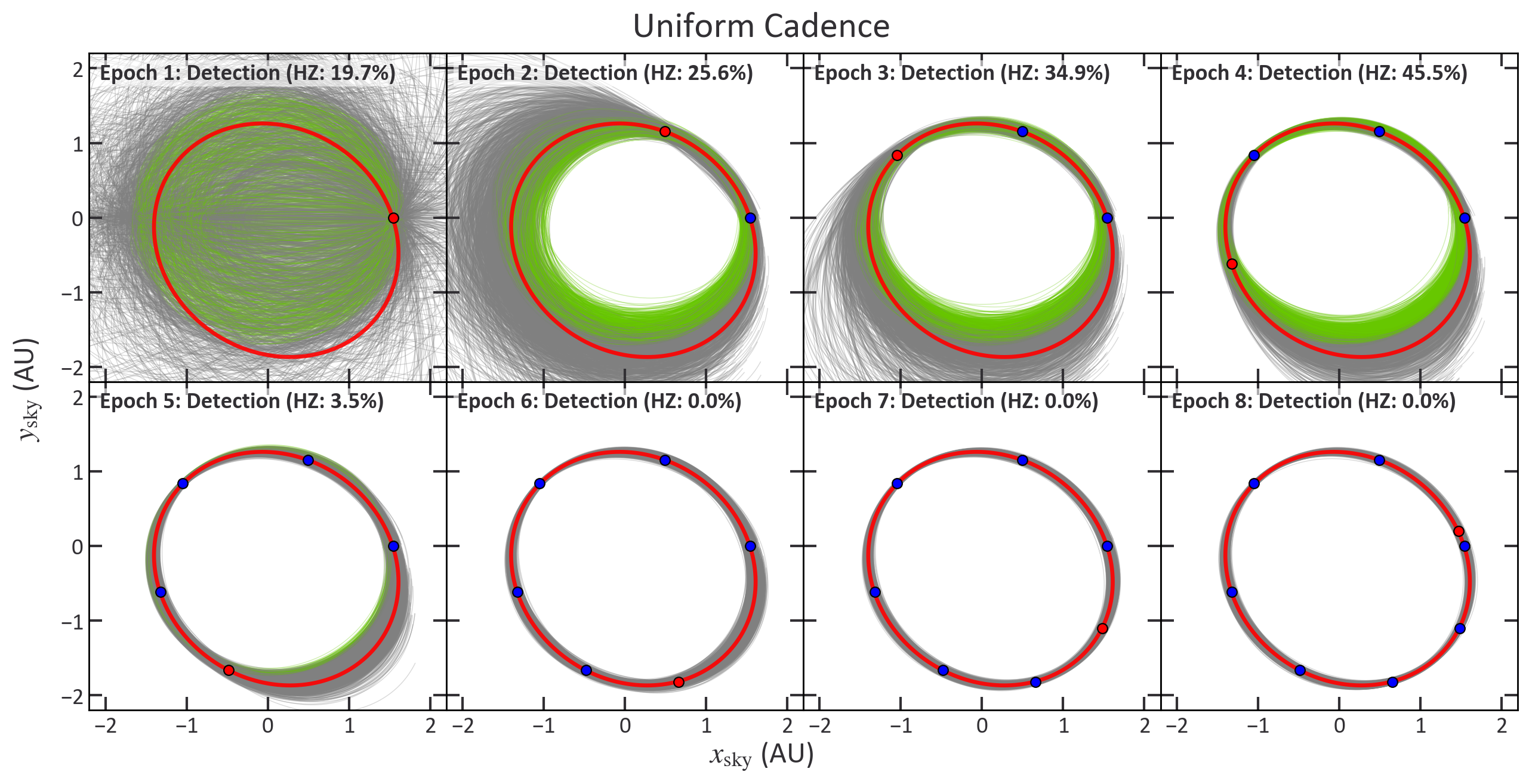}
        \label{fig:orbit_fit_long_period_simple}
    \end{subfigure}

    \begin{subfigure}[t]{\textwidth}
        \centering
        \includegraphics[width=\textwidth]{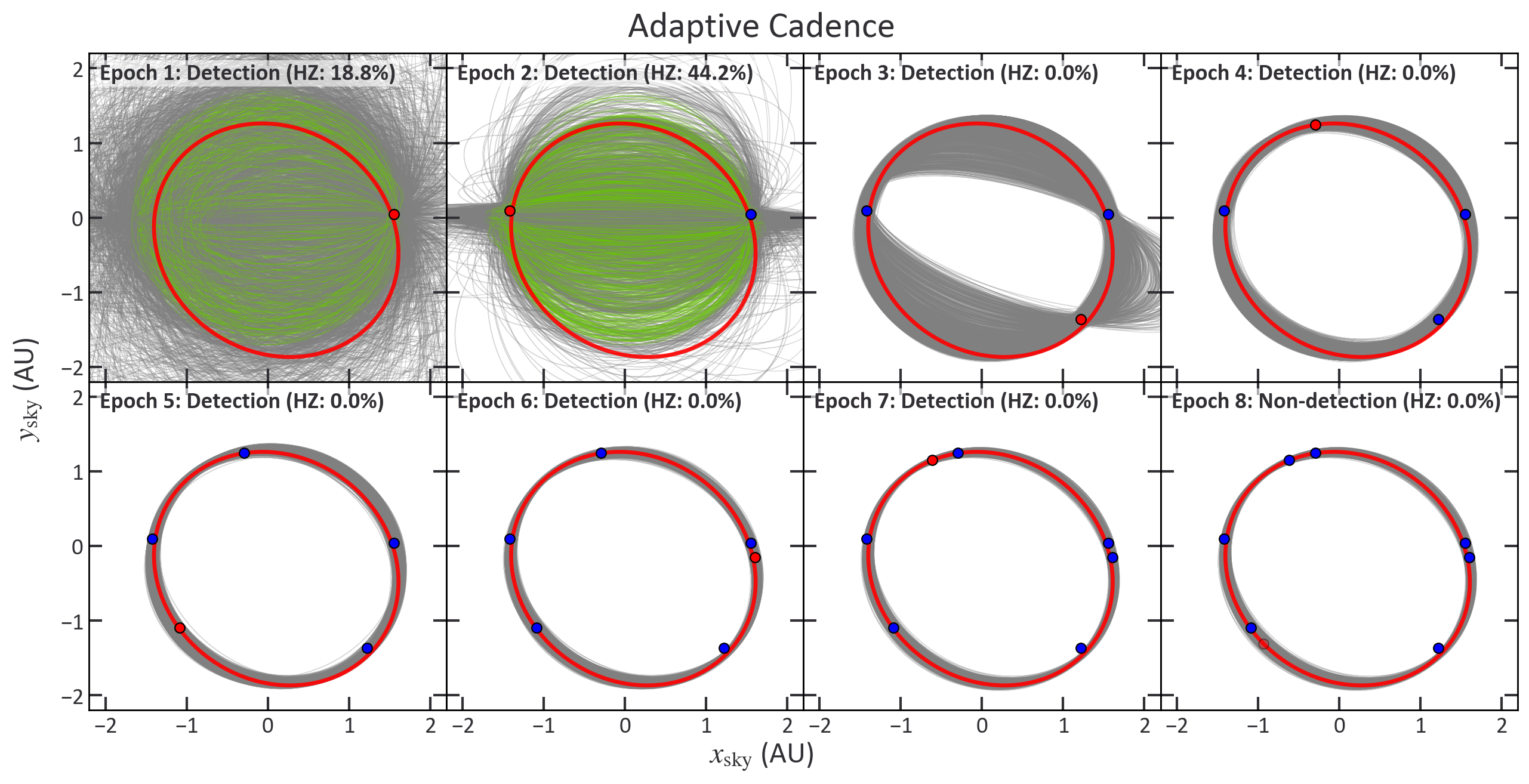}
        \label{fig:orbit_fit_long_period_adaptive}
    \end{subfigure}

    \caption{
    2000 draws from the orbital posteriors across eight epochs for the uniform (top) and adaptive (bottom) cadence strategies, shown for an Earth-sized planet on an eccentric, moderately inclined orbit ($R_p = 1\,R_\oplus$, $P = 2$ yr, $e=0.2$, $i=25.8^\circ$; true orbit shown in thick red). Adaptive cadence classifies the planet as non-HZ with 100\% confidence by the third epoch and constrains the orbit by epoch 4, while uniform cadence requires six epochs for classification and for comparable orbital constraints. Adaptive scheduling therefore accelerates both classification and orbit recovery for long-period planets, and efficiently reduces exo-Earth candidates requiring spectral follow-up. Color scheme follows Figure \ref{fig:orbit_fit_short_period}.
    }
    \label{fig:orbit_fit_long_period}
\end{figure*}

\begin{figure*}[htbp]
    \centering
    \begin{subfigure}[t]{\textwidth}
        \centering
        \includegraphics[width=\textwidth]{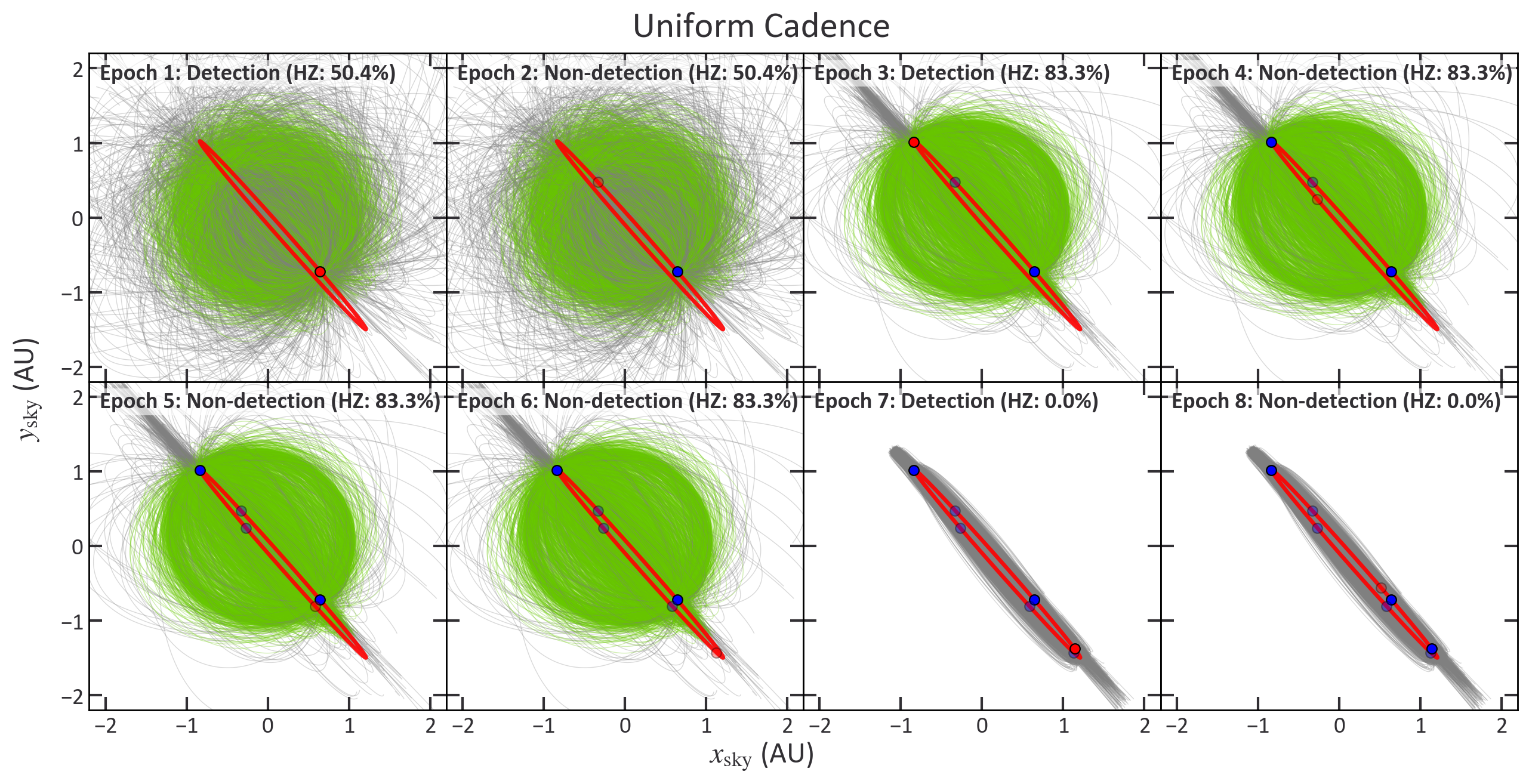}
        \label{fig:orbit_fit_long_period_large_rad_simple}
    \end{subfigure}

    \begin{subfigure}[t]{\textwidth}
        \centering
        \includegraphics[width=\textwidth]{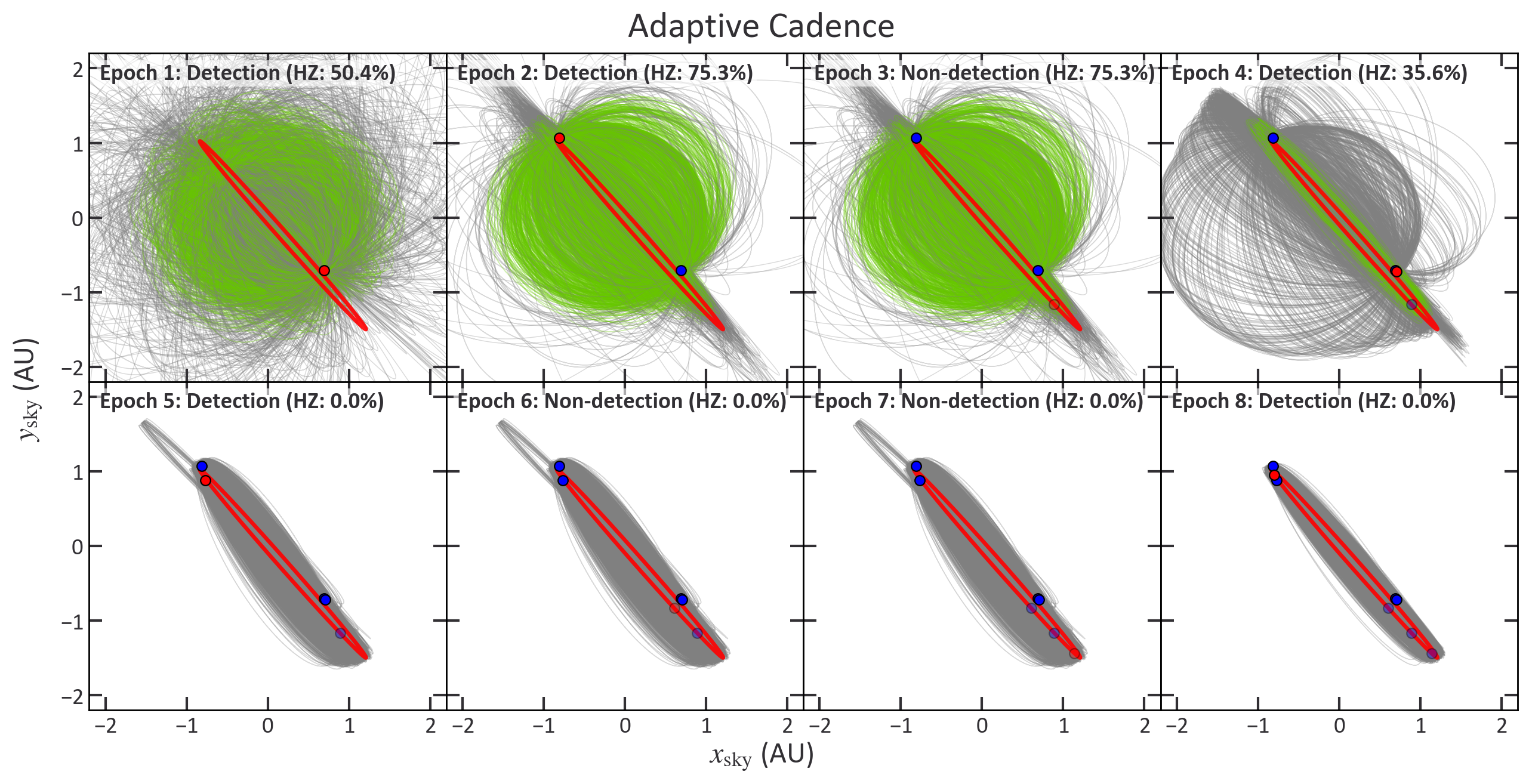}
        \label{fig:orbit_fit_long_period_large_rad_adaptive}
    \end{subfigure}

    \caption{
    2000 draws from the orbital posteriors across eight epochs for the uniform (top) and adaptive (bottom) cadence strategies, shown for an Earth-sized planet on an eccentric, nearly edge-on orbit ($R_p = 1\,R_\oplus$, $P = 2$ yr, $e=0.2$, $i=88^\circ$; true orbit shown in thick red). In this geometry, the planet is hidden inside the IWA for most of its orbit, detectable only near the nodes. The adaptive cadence correctly targets both nodes but suffers a non-detection at epoch 3 due to a photometrically unfavorable phase not predicted by the geometry-only scheduling metric. Even in this unfavorable case, adaptive scheduling achieves HZ classification by epoch 5, 2 epochs earlier than uniform cadence, highlighting its resilience to stochastic non-detections. Color scheme follows Figure \ref{fig:orbit_fit_short_period}.
    }
    \label{fig:orbit_fit_long_period_edge_on}
\end{figure*}

\subsection{Cadence Performance on Illustrative Systems} \label{sec:Illustrative Cadence Cases}
To explore how cadence affects orbital characterization, we examine three representative planets orbiting HD 72905 ($M_\star = 1.08\,M_\odot$), each selected to probe a distinct region of detection completeness space. 

\subsubsection{Case 1: Short period, large radius, circular orbit  ($R_p = 3.4\,R_\oplus$, $P = 1$ yr, $e = 0$, $i=8.1^\circ$)} 
As shown in Figure \ref{fig:orbit_fit_short_period}, this case provides the simplest test case: a large planet on a circular, face-on orbit that remains continuously detectable.
Both uniform and adaptive cadences classify it as HZ with $\sim90\%$ confidence by the second epoch, $\sim100\%$ confidence by the third epoch, and converge on a well-constrained orbit well before the eight-epoch limit. Since the planet remains detectable throughout its orbit, the performance of the two strategies is essentially identical. This illustrates that adaptive scheduling offers little advantage for bright, continuously detectable planets, where even a fixed uniform cadence suffices. This represents an idealized scenario, and such continuously detectable systems are expected to be uncommon in practice since orbital inclinations follow a $\sin\,i$ distribution, making face-on orbits far less likely than edge-on ones. Direct imaging of planets on edge-on orbits are more challenging (See Fig. \ref{fig:orbit_fit_long_period_edge_on}).

\subsubsection{Case 2: Long period, small radius, face-on eccentric orbit  ($R_p = 1\,R_\oplus$, $P = 2$ yr, $e = 0.2$, $i=25.8^\circ$)}
This case probes a slightly more challenging regime: an Earth-sized planet on a two-year, moderately inclined orbit with modest eccentricity. Such planets can be harder to detect and characterize than the bright, short-period example in Case 1, but are more representative of the systems HWO aims to characterize.

As shown in Figure \ref{fig:orbit_fit_long_period}, the uniform cadence requires six epochs to classify the planet as HZ-inconsistent with $100\%$ confidence and to constrain the orbit. The adaptive cadence, by contrast, achieves classification in three epochs and orbital characterization by the fourth epoch. The improvement arises because adaptive scheduling deliberately targets epochs of maximum orbital divergence, rather than spacing observations evenly in time. The evolution of $J(t)$, $\Delta(t)$ and $p_{geom}(t)$ over all 8 epochs is detailed in Appendix \ref{App: Adaptive Cadence} and Figure \ref{fig:AC Diagnostics}.

This case demonstrates the main advantage of adaptive strategies: when detectability is limited and orbital geometry introduces degeneracies, adaptive scheduling accelerates both classification and orbit recovery, conserving valuable mission time. Additionally, this also shows that the adaptive cadence can efficiently rule planets out of the HZ and therefore reduce the number of exo-Earth candidates for spectral follow-up.

\subsubsection{Case 3: Same as Case 2, with $i=88^\circ$}
This case represents one of the most challenging scenarios HWO may encounter: an Earth-sized planet on a two-year, eccentric, nearly edge-on orbit. Edge-on inclinations are expected to be common because randomly oriented orbital planes result in a $\sin i$ distribution of inclination angle, but such systems spend most of their orbits inside the IWA, producing long stretches of non-detections that can significantly hamper orbit characterization. This makes geometric detectability constraints critical when planning cadence strategies.

As shown in Figure \ref{fig:orbit_fit_long_period_edge_on}, the planet is only visible near the orbital nodes. The adaptive cadence correctly schedules observations at both nodes, but suffers a non-detection at epoch 3: the planet is at an unfavorable orbital phase, preventing it from being detectable, which is not predicted by the geometry-only scheduling metric. 

Even in this unfavorable scenario, where adaptive cadence is slowed down by a non-detection, it still retains advantage in HZ classification over uniform cadence, classifying the orbit as HZ-inconsistent with $>95\%$ confidence by epoch 5. This highlights the efficiency of adaptive scheduling and its resilience to stochastic non-detections.

While these individual illustrative cases build intuition for how cadence reacts to orbital geometry and detectability, mission design ultimately depends on population-level outcomes. We therefore apply both strategies to our full catalog of simulated exo-earth candidates to quantify their relative performance across the ensemble.

\begin{figure*}[htbp]
    \centering
    \includegraphics[width=\textwidth]{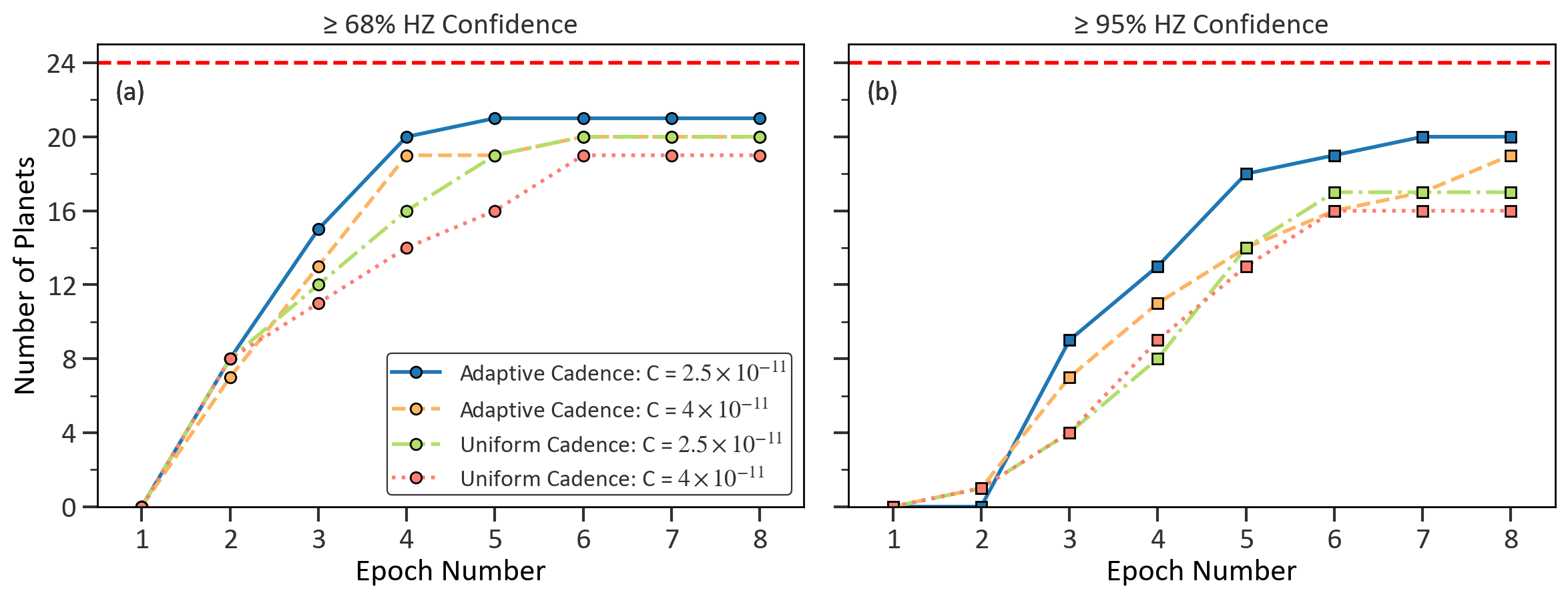}
    \caption{
   Number of exo-Earths classified as a function of attempted revisit epoch number under two cadence strategies and two contrast floor assumptions. Note that the epoch number only corresponds to the number of follow-up visits, and not to detections i.e. a planet around a target observed 3 times could have been detected 3, 2, 1 or 0 times. The left and right panels show classifications at the 68\% and 95\% confidence levels respectively, where confidence reflects the fraction of orbital posteriors consistent with HZ-membership (Equation \ref{Eqn: HZ Classification}). The red horizontal line denotes the total number of simulated exo-Earths in the SAG13 sample. Adaptive cadence with the deeper contrast (solid blue) consistently yields the highest number of classified planets at all epochs, with a pronounced advantage during epochs $3-6$. Adaptive cadence with the shallower contrast (dashed orange) surpasses even the uniform cadence with the deeper contrast (dash-dot green) at intermediate epochs, before converging to similar totals by epoch 8. Even with the deepest contrast floor, 3 exo-Earths remain unclassified at 68\% confidence and 4 at 95\% confidence.}
    
    \label{fig:hz_classification_comparison}
\end{figure*}

\begin{figure*}[htbp]
    \centering
    \includegraphics[width=\textwidth]{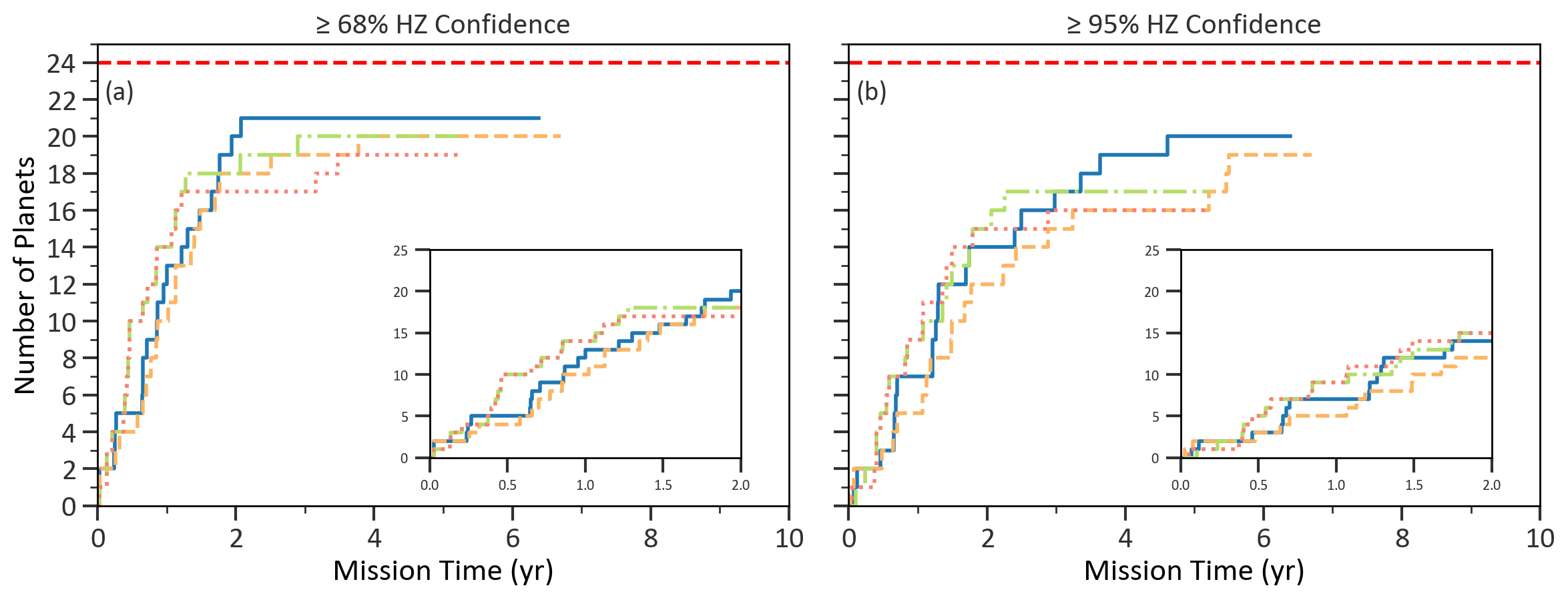}
    \caption{
    Number of HZ planets classified as a function of mission calendar time for two cadence strategies and two contrast floors. Definitions and color scheme follow Figure \ref{fig:hz_classification_comparison}. The adaptive cadence with the $4\times10^{-11}$ contrast floor (dashed orange) lags behind the other cadence strategies in clock time, while the others are largely indistinguishable during the early mission, classifying $\sim$50\% of the planets within 1 year at 68\% confidence and 2 years at 95\% confidence. But the adaptive cadence makes these classifications in fewer epochs, as shown in Figure \ref{fig:hz_classification_comparison}. The zoomed in inset panel compares early performance in detail for the first 2 years. The longer tail for adaptive cadences stems from a combination of sparse detections due to unfavorable geometry and contrast-limited recovery, especially for orbital phases where geometric information gain as computed by the adaptive scheduler and photometric detectability do not coincide. These long tail systems may require a different follow-up policy, such as the incorporation of photometric observability once radius and albedo constraints can be modeled from initial detections, or prioritization using precursor RV or astrometric information.
    }
    \label{fig:hz_classification_comparison_time}
\end{figure*}

\subsection{Results: Cadence Performance on the SAG13 Sample}
We evaluate whether the adaptive cadence improves post-detection HZ classification across the simulated exo-Earth population shown in Figure \ref{fig:period_vs_radius}. The purpose of this comparison is to ask how efficiently candidate exo-Earth detections can be classified as confirmed HZ with an informed revisit sequence. The cadences should not be viewed as yield optimization metrics.

Exo-Earths are defined here as planets with $R_P = 0.8-1.4\,R_\oplus$ whose orbits reside within the HZ. The simulated SAG13 population contains 24 such planets. Classifications are reported at both the 68\% and 95\% confidence levels, where confidence is the fraction of orbital posteriors whose periastron and apastron both lie within the stellar HZ (Equation \ref{Eqn: HZ Classification}). We consider two contrast floors, $2.5\times10^{-11}$ and $4\times10^{-11}$, following \citet{mamajek2024-starlist}, consistent with NASA's starlight-suppression technology goals.

Figures \ref{fig:hz_classification_comparison} and \ref{fig:hz_classification_comparison_time} present two complementary views of the same experiment. Figure \ref{fig:hz_classification_comparison} shows classification as a function of epoch number, and therefore measures how efficiently each cadence uses follow-up visits. Figure \ref{fig:hz_classification_comparison_time} shows classification as a function of mission calendar time, and therefore tests whether improved visit efficiency comes at the cost of delaying confident classifications.

Figure \ref{fig:hz_classification_comparison} shows that adaptive scheduling improves HZ classification efficiency relative to the uniform cadence. The difference is largest in the first several epochs, when each additional detection has the greatest influence on constraining the orbital posterior. By epoch 4, the adaptive cadence with the $2.5\times10^{-11}$ contrast floor classifies 13 exo-Earths at 95\% confidence, compared to 11 for the adaptive cadence with the $4\times10^{-11}$ floor, and 9 and 8 for the uniform strategies. Thus, in this classification-per-epoch metric, adaptive scheduling with the shallower contrast floor temporarily exceeds uniform scheduling with the deeper floor. This shows that information-aware revisit timing can reduce the number of follow-up observations needed to classify candidates that have already been detected.

The later epochs separate two effects: whether a planet is detected repeatedly, and whether the repeated detections are geometrically informative enough to constrain the orbit. The adaptive cadence with the $2.5\times10^{-11}$ floor classifies 20 of the 24 exo-Earths at 95\% confidence by the end of the eight-epoch sequence. The uniform cadence at the same contrast floor leaves seven planets unclassified overall. The remaining failures include both sparsely detected planets and planets whose repeated detections do not sufficiently constrain HZ membership within eight visits. This indicates that adaptive scheduling gains more information per usable detection, thereby reducing the number of follow-up observations required per target.

Figure \ref{fig:hz_classification_comparison_time} asks whether this gain in visit efficiency introduces a penalty in calendar time. During the first $1-2$ years, all strategies classify roughly half of the exo-Earth sample at 95\% confidence, corresponding to the systems that are both readily detectable and rapidly constrained by multi-epoch astrometry. After this initial phase, the cadence strategies diverge. The uniform cadences and the adaptive cadence with the more sensitive $2.5\times10^{-11}$ contrast floor reach nearly all of their final classified samples within the first few years. By contrast, the adaptive cadence with the less sensitive $4\times10^{-11}$ floor has a slightly longer calendar time tail. This is because the scheduler can select revisit times that are geometrically informative but do not satisfy the contrast threshold in the simulated detection model. The adaptive sequence must then wait for later informative and detectable epochs, leading to a long tail. This effect is less pronounced for the deeper contrast floor due to the increased number of detectable epochs, allowing the adaptive strategy to recover its advantage.

This comparison highlights the main trade-off between the two strategies. Uniform cadence provides a predictable observing sequence, but some visits occur at phases that add limited orbital information, thereby reducing information gain per epoch. Adaptive cadence uses the follow-up budget more efficiently by targeting epochs expected to be informative, but its calendar time performance is more sensitive to missed detections when the planet is near the contrast limit. With the more sensitive contrast floor, this penalty is small and the adaptive cadence retains its advantage. With the less sensitive floor, the adaptive cadence still conserves visits, but some classifications are delayed because informative epochs are not always detectable.

The calendar time comparison therefore suggests a two-stage interpretation of the cadence problem. During the first few years, when many of the more favorable candidates are repeatedly detectable, adaptive scheduling reduces the number of follow-up visits needed to classify them, as illustrated by Figure \ref{fig:hz_classification_comparison}. After this early phase, the remaining unclassified planets likely stem from a combination of sparse detections due to unfavorable geometry and contrast-limited recovery, especially for orbital phases where geometric information gain as computed by the adaptive scheduler and photometric detectability do not coincide. These long tail systems may require a different follow-up policy, such as the incorporation of photometric observability once radius and albedo constraints can be modeled from initial detections, or prioritization using precursor RV or astrometric information. Thus, adaptive cadence is most effective as an early classification accelerator, while the small remaining population motivates a more targeted triage strategy rather than a uniform extension of the same observing rule.

\section{Demographics Analysis of Detected Planets} \label{Sec: Demographics}
\subsection{Motivation and Goals}
The cadence analysis above considered how follow-up observations of target stars can be scheduled to efficiently transform individual detections into planets with constrained orbits and confidently determined HZ status. We now extend the same adaptive cadence framework described previously from the classification of individual planets to the characterization of the underlying planet population. 

This population-level perspective is a natural extension of HWO's primary exo-Earth science. In addition to identifying terrestrial planets in nearby HZs, HWO will probe small planets and sub-Neptunes at separations that are difficult to access with transit surveys. Measuring the occurrence and orbital distributions of these planets will place exo-Earths in the context of the broader planetary population and provide constraints on the formation and evolution of small planets \citep[e.g.,][]{Fischer2005-PlanetZCorrelation, Buchhave2012-SmallPlanetsMetallicity, howard2012-keplerOR, Mulders2015-OR-StellarMass, Fulton2017-RadiusGap, Hsu2019-KeplerDR25+GaiaDR2-OR, Nielsen2019, Vigan2021-SPHERE}. These measurements can also inform estimates of HZ planet occurrence across the Galaxy \citep[e.g.,][]{burke2015, Hsu2019-KeplerDR25+GaiaDR2-OR, bryson2021-keplerOR}.

Inferring the underlying population from a reflected-light direct imaging survey requires accounting for the strong dependence of detectability on planet radius, albedo, orbital separation and phase, and host-star properties such as luminosity and distance \citep[e.g.,][]{Bowler2016-DIReview, Nielsen2019, Vigan2021-SPHERE}. It also requires propagating the orbital uncertainties associated with each detection through the demographics framework: planets with broad period or eccentricity posteriors may be consistent with multiple regions of parameter space. We therefore combine the architecture-dependent survey completeness with the recovered orbital posteriors of the detected planets when fitting the population model.

We apply this framework to nine combinations of inner working angle and contrast floor. For each architecture, we ask: (1) how many planets are detected by the adaptive observing sequence; and (2) how the resulting demographic constraints depend on instrument architecture and assumptions about the functional form of the population model. Together with the cadence analysis, this traces how instrument sensitivity and revisit scheduling propagate from individual planet detections, through orbital and HZ classification, to inference of the underlying planet population.

\subsection{Occurrence Rate Model and Fitting Methodology} \label{sec: Demographics Model}
We model the planet occurrence rate as a parametric function of planet radius $R_P \in [0.5, 3.4]\,R_{\oplus}$, orbital period $P \in [0.03, 10]\,\mathrm{yr}$, and eccentricity $e \in [10^{-4},0.99]$. This form is chosen to mirror the SAG13 prescription used to generate the simulated population (Section \ref{Sec: Planet Gen}), with eccentricity modeled by a flexible Beta distribution \citep{kipping2013-betaecc}. The differential occurrence rate takes the form:
\begin{equation} \label{Eqn: OR Model}
\frac{d^3N}{dR_P\,dP\,de} = f\,C\,R_P^{\alpha}\,P^{\beta}\,\mathrm{Beta}(e;\alpha_e,\beta_e)\,\left(\frac{M_\star}{M_\odot}\right)^{\gamma}
\end{equation}

where $\alpha$, $\beta$, and $\gamma$ are the power-law indices in radius, period, and stellar mass. 

$\mathrm{Beta}(e;\alpha_e,\beta_e)$ denotes the Beta distribution used to model planet eccentricities truncated at $e=0.99$. Although the input eccentricities are drawn from a Rayleigh distribution, we adopt a Beta distribution for fitting since no single analytic form is universally favored for small rocky planets - Rayleigh, half-normal, and Beta have all been used in the literature \citep[e.g.,][]{VanEylen2019-SmallPlanetEcc, Sagear2023-smallPlanetEcc, Gilbert2025-PlanetEcc}. Given the lack of consensus in the literature, the bounded and flexible Beta family provides a useful empirical description of exoplanet eccentricities. We verify a posteriori that it reproduces the detected eccentricity distribution in our survey (Section \ref{sec: Model Validation}).

Following \citet{Nielsen2019}, $f$ is the total occurrence rate over the adopted $(R_P,P,e)$ domain for a Solar-mass star, and $C$ normalizes the radius, period, and eccentricity distributions:
\begin{equation}
    \frac{1}{C}
    =
    \int_{0.5}^{3.4}{R_P}^\alpha\,dR_P
    \int_{0.03}^{10}P^\beta\,dP
    \int_{10^{-4}}^{0.99}
    \mathrm{Beta}(e;\alpha_e,\beta_e)\,de .
\end{equation}
The expected number of planets around a star of mass $M_\star$ is therefore
\begin{equation}
\label{eqn:Planets_per_star}
N(M_\star)
=
f\left(\frac{M_\star}{M_\odot}\right)^\gamma .
\end{equation}
The stellar-mass distribution itself is fixed by the target list; $\gamma$ tests whether planet occurrence varies systematically across that sample.

For each architecture, we integrate the occurrence rate model over a 4D grid in $(R_P,P,e,M_\star)$ space and multiply it by the corresponding survey completeness to obtain the expected detected planet counts in each cell, which can then be compared to the observed counts. When placing the detected planets in the 4D grid, planet radius and stellar mass are treated as known. The known-radius assumption is an idealized but observationally motivated limiting case for a multi-epoch direct imaging campaign. Simultaneous retrievals of reflected light spectra of planets obtained at multiple phase angles have been shown to reduce correlations between radius, cloud properties, and atmospheric composition \citep[e.g.][]{Nayak2017-RadiusAlbedoDegeneracy, Damiano2020-MultiPhaseAtmosphicChar, Carrion-Gonzalez2021-RadiusAlbedoDegeneracy}. More recent calculations for HWO indicate that near-UV spectropolarimetry over six phases could constrain radius to approximately 14\% at ${\rm S/N}=5$ and 3\% at ${\rm S/N}=20$, even when the phases are not known beforehand \citep{Sanghavi2026-RadiusAlbedoDegeneracy}. These constraints depend on wavelength coverage, phase coverage, signal-to-noise ratio, polarimetric capability, and the adopted atmospheric model. We do not simulate or retrieve those additional observables here. Fixing $R_P$ therefore approximates the case in which the broader observing campaign supplies sufficiently informative radius constraints. 

But since we simulate the relative astrometry, uncertainty in period and eccentricity is propagated into the occurrence rate model using the final orbital posteriors for each detected planet. A planet whose posterior spans multiple cells therefore contributes likelihood to each of those cells. The full posterior-marginalized likelihood is defined in Section \ref{Sec: OR Fitting}.

We sample the occurrence rate model posterior using the No-U-Turn Sampler implemented in \texttt{Turing.jl} \citep{Hong2018-Turing.jl,Fjelde2025-Turing.jl}. We run 11 independent chains, each with 500 warm-up steps followed by 1,000 retained samples. We adopt uniform priors $\alpha,\beta,\gamma\sim U(-10,10)$, $f\sim U(10^{-4},20)$, $\alpha_e\sim U(0.5,10)$, and $\beta_e\sim U(0.5,200)$, together with an additional Jeffreys prior $p(f)\propto f^{-1/2}$ on $f$, which downweights implausibly high occurrence rates.

\begin{figure*}[htbp]
    \centering
    \includegraphics[width=\textwidth]{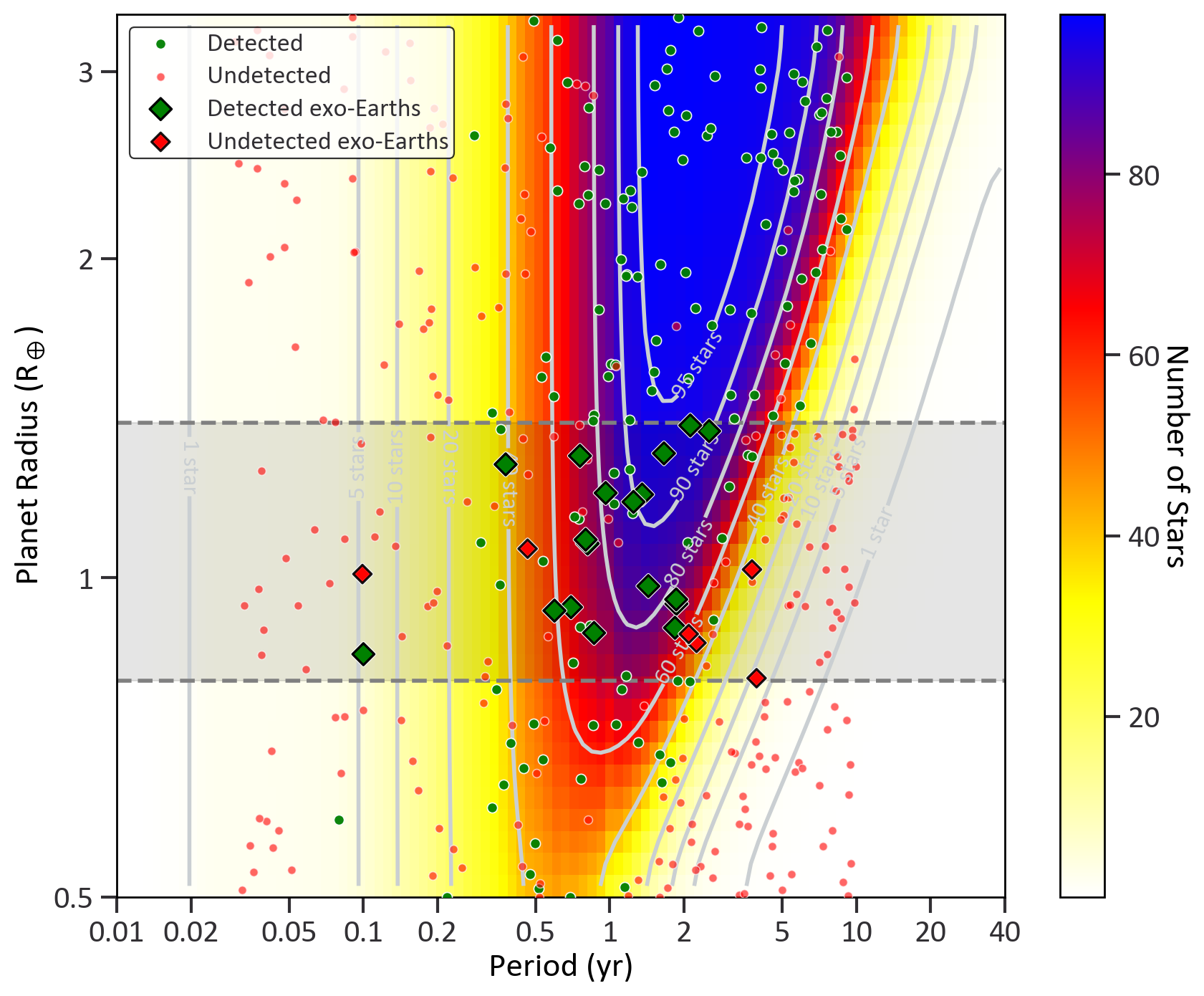}
    \caption{Detection sensitivity (completeness) for our fiducial HWO configuration (IWA = $0.06''$, contrast = $10^{-10}$, OWA = $1''$) in planet radius - period space, with the simulated planet population overlaid. Small circular green and red points show detected (156 total) and undetected (234) planets, respectively, after 8 scheduled epochs of observation by the adaptive cadence. Larger diamonds denote exo-Earths (18 detected, 6 undetected), with the horizontal shading corresponding to our exo-Earth radius limits. Contour lines indicate the number of target stars (98 total) around which a planet in each $(R_P, P)$ cell could have been detected. The 2D completeness map is generated by marginalizing over the target stars and eccentricity, weighting by the Beta eccentricity distribution of \cite{kipping2013-betaecc}}
    \label{fig:tongue_plot_fiducial}
\end{figure*}

\subsection{Fiducial HWO Configuration} \label{Sec: Fiducial Config}
To explore the range of planets accessible to HWO, we simulate detections under nine combinations of inner working angle ($0.04'', 0.06'', 0.08''$) and contrast floor ($10^{-9}, 10^{-10}, 10^{-11}$), with the outer working angle fixed at $1''$ for all cases. This grid is intended as a sensitivity study around the contrast regime relevant for future exo-Earth imaging missions. The central value, $10^{-10}$, corresponds to the raw starlight-suppression goal adopted in HabEx and LUVOIR studies, while practical post-processing and contrast-stability considerations motivate effective detection limits of a few $\times10^{-11}$ \citep[e.g.,][]{Gaudi2020, mamajek2024-starlist}. The $10^{-9}$ and $10^{-11}$ cases therefore bracket degraded and optimistic performance regimes and allow us to quantify how demographic recovery responds as contrast is relaxed or improved relative to the nominal HWO/HabEx/LUVOIR regime.

As an illustrative reference, we focus first on a ``fiducial" configuration with IWA = $0.06''$ and contrast floor = $10^{-10}$. We emphasize that this fiducial case is not intended as a baseline mission design, but rather as a convenient illustrative reference within the design space. We use this fiducial case to illustrate three elements of our framework - detection sensitivity, posterior inference, and model validation - before presenting results across the full grid of architectures.

\subsubsection{Observing Strategy and Detected Catalog} \label{Sec: Observing Strategy}
For each combination of IWA and contrast floor, we generate a separate observing log using the adaptive cadence described in Section \ref{Sec: Adaptive Cadence}. Initially, all targets are observed assuming an exposure time of 12 hours per target, which is approximately the per-visit exposure time obtained by distributing a one-year exposure time budget, motivated by \citet{Stark2015-ApertureSizeDIMission}, over our fixed survey of 98 stars observed at eight epochs. The timing of each subsequent visit to a target depends on the number of available planets and their orbital posteriors, as detailed in Section \ref{Sec: Adaptive Cadence}. Because planet detections at each epoch depend solely on the working angles and contrast floor, the resulting observing logs are architecture dependent rather than being inherited from a single fiducial schedule. For each architecture, the orbital properties of the planets in each detected catalog are obtained by orbit fitting all of its available astrometric measurements, producing architecture-specific orbital posteriors for every planet. 

Thus, the target list, simulated planetary systems, and a maximum of eight visits per star are held fixed across architectures, but the detected planet catalog and star-by-star revisit times vary between the 9 architectures being studied. The realized star-by-star visit times are then used to calculate the completeness map corresponding to each architecture, while the orbital posteriors of the detected planets are propagated into the demographic likelihood.

\subsubsection{Detection Completeness} \label{Sec: Completeness Map}
A critical step in any demographic analysis is to quantify the survey completeness, which is the probability that a planet with given properties would be detected by the observing program. Completeness maps define the effective selection function of the survey: without accounting for it, any inference from the detected sample would be biased toward the most easily observable systems \citep[e.g.][]{Lunine2008-Completeness, Nielsen2019}. We therefore begin by calculating the detection completeness of our fiducial HWO configuration in planet radius-period-eccentricity space, and overlaying the simulated detections for context.

To estimate completeness, we perform a Monte Carlo injection-recovery test following \citet{Nielsen2008-NACO} and \citet{Nielsen&Close2010-MCCompleteness}. We define a completeness grid in $(R_P,P,e,M_\star)$ space containing 40 logarithmically spaced cells in radius over $0.5-3.4\,R_\oplus$, 100 logarithmically spaced cells in period over $0.01-40$ yr, and 40 uniformly spaced cells in eccentricity over $10^{-4}-0.99$. For each grid cell in $(R_P,P,e,M_\star)$ space, we generate 100 trial planets with $R_P$, $P$ and $e$ consistent with the cell, and randomly generate the remaining orbital parameters and geometric albedo, following the process outlined in Section \ref{Sec: Planet Gen}. For each star, the injected planets are propagated to the eight visit times selected by the adaptive observing sequence for the architecture. Thus, the completeness calculation uses the same architecture- and target-specific observing epochs as the corresponding simulated survey. At every epoch, we compute the projected angular separation, three-dimensional star-planet separation, phase angle, and reflected-light contrast. An injected planet is recovered if, at any of the eight epochs, (i) its projected separation lies within the working angles and (ii) its planet-star flux ratio exceeds the adopted contrast floor.

We then count the fraction of the $100$ realizations detectable at least once around each star, giving the completeness for that cell:
\begin{equation}
    C(R_P,P,e,M_\star) = \frac{N_{\mathrm{det}}}{N_{\mathrm{inj}}} 
\end{equation}

where $N_{\rm inj} = 100$ corresponds to the number of injected planets in each grid cell around each star. For visualization, we marginalize over all the target stars by summing over the stellar mass dimension, and over eccentricity using the Beta distribution proposed by \citet{kipping2013-betaecc} for Kepler planets, producing the two-dimensional completeness map shown in Figure \ref{fig:tongue_plot_fiducial}. Detected and undetected planets from the simulated population are overlaid as green and red points, respectively. Exo-Earths in the sample are shown as larger diamonds. Of 390 planets simulated, 156 are detected at least once by the fiducial configuration, of which 18 are exo-Earths. Note that for visualization, this figure shows the true input period and radius of both the detected and undetected planets. 

The completeness map highlights several key features of the instrument response. Sensitivity is highest for large planets at moderate separations, extending down to true Earth analogs (1$R_\oplus$, 1\,yr) in radius-period space. At short periods, detectability is truncated sharply by the fixed IWA, producing a vertical cutoff in period space. At long periods, the contrast floor sets the boundary: because reflected flux scales as $R_P^2/a^2$, large planets remain detectable at wider separations, while small planets quickly drop below the contrast threshold.

Because completeness varies strongly across radius, period, eccentricity, and stellar properties, the detected catalog is not a direct representation of the underlying population. For example, detections in regions of low completeness could imply the existence of a much larger unseen population, while detections in regions of high completeness correspond more closely to the intrinsic frequency. To obtain unbiased demographic inferences, we incorporate this selection function into the demographic inference that follows in Section \ref{Sec: OR Fitting}.

\subsubsection{Sensitivity to a Noise Model} \label{Sec: Noise Model}
The completeness calculation above uses the same detection criteria as the cadence analysis: a planet is considered detectable if its projected separation lies within the working angles and the planet-star contrast exceeds the adopted contrast floor. This prescription captures the two dominant first-order direct imaging selection effects, but it does not explicitly model whether the planet reaches a specified signal-to-noise ratio once astrophysical and instrumental noise sources are included. We therefore perform an additional sensitivity test to determine whether imposing a more detailed noise model materially changes the number of detected planets.

The noise model is constructed to follow the count-rate structure used in coronagraphic yield calculations. For each planet that satisfies the working angle and contrast constraints, we compute the planet signal count rate $C_p$, the background count rate $C_B$ and a residual speckle systematic term $C_{sp,sys}$. The complete list of parameters included in the noise model and their adopted values are listed in Table \ref{Tab: Noise Model Parameters}.

\startlongtable
\begin{deluxetable*}{
    >{\raggedright\arraybackslash}p{0.22\textwidth}
    >{\centering\arraybackslash}p{0.18\textwidth}
    >{\raggedright\arraybackslash}p{0.50\textwidth}
}
\tablecaption{Parameters adopted in the noise-model sensitivity test.
\label{Tab: Noise Model Parameters}}
\tablewidth{\textwidth}
\tablehead{
\colhead{Quantity} &
\colhead{Adopted value} &
\colhead{Justification}
}
\startdata
Telescope diameter, $D$
& $6\,{\rm m}$
& Representative of the of the 6m-class aperture adopted in HWO target list
and exo-Earth yield studies \citep{Morgan2022, Morgan2024,  mamajek2024-starlist}.\\
Inner working angle, IWA
& $0.06''$
& From the definition of our fiducial architecture \\
Outer working angle, OWA
& $1''$
& From the definition of our fiducial architecture \\
Contrast floor, $\epsilon_{\rm floor}$
& $10^{-10}$
& From the definition of our fiducial architecture \\
Central wavelength, $\lambda_0$
& $0.6\,\micron$
& Representative visible-light wavelength for broadband reflected-light direct imaging with a space coronagraph \citep{Stark2014-AYO, Stark2019-ExoEarthYield, Gaudi2020}. \\
Fractional bandpass, $\Delta\lambda/\lambda_0$
& $0.20$
& A 20\% detection bandpass is commonly adopted in coronagraphic yield calculations \citep{Stark2014-AYO, Stark2019-ExoEarthYield}. \\
Instrument throughput, $\tau_{\rm inst}$
& $0.27$
& Expected performance for the HabEx Coronagraph \citep{Gaudi2020}. \\
Photometric-aperture radius
& $0.7\lambda/D$
& Consistent with the aperture adopted in direct-imaging exposure time and yield calculations \citep{Stark2014-AYO, Stark2019-ExoEarthYield}. \\
Near-IWA contrast degradation, $f_{\rm IWA}$
& $3$
& Adopted value giving raw contrast three times poorer at the IWA than at large separation. Spatially varying stellar leakage is included in detailed coronagraphic yield calculations \citep{Savransky2016-exosims1, Stark2019-ExoEarthYield}. \\
Contrast-transition width, $w$
& $0.5$
& Adopted analytic-surrogate parameter that makes the near-IWA degradation decay over a scale of order one IWA. \\
Contrast-transition exponent, $p$
& $2$
& Adopted analytic-surrogate parameter producing a smooth, approximately Gaussian transition to the contrast floor. \\
Local zodiacal-light surface brightness
& $23\,{\rm mag\,arcsec^{-2}}$
& Standard value adopted in exo-Earth yield calculations \citep{Stark2015-ApertureSizeDIMission, Stark2019-ExoEarthYield}. \\
One-zodi exozodiacal surface brightness
& $22\,{\rm mag\,arcsec^{-2}}$
& Standard normalization used in exo-Earth yield calculations
\citep{Stark2015-ApertureSizeDIMission, Stark2019-ExoEarthYield}. \\
Adopted exozodiacal dust level, $N_{\rm exozodi}$
& $3$ zodis
& Fixed for every target, motivated by the best-fit median HZ dust level inferred for Sun-like stars by the HOSTS survey \citep{Ertel2020-HOSTS}. \\
Dark current
& $10^{-4}\,{\rm e^{-}\,pixel^{-1}\,s^{-1}}$
& Consistent with low temperature electron multiplying CCD (EMCCD) measurements of approximately $10^{-3}-10^{-4}$ used in coronagraphic sensitivity calculations \citep{Wilkins2014-HighContrastEMCCD, Stark2019-ExoEarthYield}. Comparable detectors are being developed for the Roman Coronagraph \citep{Morrissey2023-RomanEMCCD}. \\
Read noise
& 0
& Treated as negligible in photon counting EMCCD operations, where electron multiplication gain and thresholding suppress the contribution from native amplifier read noise \citep{Wilkins2014-HighContrastEMCCD, Stark2019-ExoEarthYield, Morrissey2023-RomanEMCCD} \\
Clock-induced charge, CIC
& $10^{-3}\,{\rm e^{-}\,pixel^{-1}\,frame^{-1}}$
& Consistent with measured CIC levels of $\sim 7\times10^{-4}$ in photon counting EMCCDs \citep[e.g.][]{Wilkins2014-HighContrastEMCCD, Bush2021-CIC}. Also comparable to the CIC used by \citet{Stark2019-ExoEarthYield}. \\
Detector pixels in photometric aperture, $N_{\rm pix}$
& $6$
& Adopted approximation based on the size of the photometric aperture. Detailed yield calculations similarly integrate detector noise over multiple pixels \citep{Stark2019-ExoEarthYield}. \\
Detector-frame duration
& $1000\,{\rm s}$
& Adopted bookkeeping interval for converting per-frame detector noise into a count rate. Its effect is negligible in the photon-noise-dominated regime considered here. \\
Speckle stability factor, $f_{\rm PP}$
& $1/30$
& Corresponds to a $30\times$ reduction in the residual speckle intensity, representing the optimistic end of the $10-30\times$ post-processing gains explored in WFIRST-AFTA/EXOSIMS yield simulations \citep{Savransky2016-exosims1}. A gain of approximately $10\times$ is commonly adopted as a conservative assumption for future space-based coronagraphs \citep[e.g.][]{Ygouf2016-WFIRSTCoronagraph}, and strategies designed to improve residual-speckle suppression for Roman and HWO remain under active development \citep[e.g.][]{Choquet2024-Postprocessing}. \\
Post-processing gain, $G_{\rm PP}$
& $5$
& Represents additional algorithmic suppression of the remaining speckle signal \citep{Nemati_Stahl2024-HWOErrorBudget}\\
Detection threshold, $S/N$ 
& $7$
& Commonly adopted broadband-detection threshold in exo-Earth yield calculations, chosen to limit false positive and missed detection probabilities \citep{Kasdin2006-Planet_Detection_SNR, Stark2015-ApertureSizeDIMission}. \\
\enddata
\end{deluxetable*}

The planet signal count rate is:
\begin{equation}
    C_p = C_* \epsilon_p \tau_{\rm rel}(\rho)
\end{equation}
where $C_* = C_{*,0}\tau_{\rm inst}$ is the throughput-corrected stellar photon count rate estimated from the apparent V-band magnitude assuming a $20\%$ bandpass centered near $0.6\mu m$. $\tau_{\rm inst} = 0.27$ corresponds to the expected performance of the HabEx Coronagraph from the HabEx Final Report \citep{Gaudi2020}. $\epsilon_p$ is the planet-star contrast as defined in Equation \ref{Eqn : Contrast}, and $\tau_{\rm rel}(\rho)$ is a relative separation-dependent planet-core throughput factor. We define this separation-dependent throughput as:
\begin{equation}
    \tau_{\rm rel}(\rho) = \frac{x^4}{1+x^4} 
\end{equation}
where $x=\rho / \rm{IWA}$ is the sky-separation defined in units of the IWA. This analytical expression is chosen to encode the standard convention that the IWA is the separation where the off-axis transmission is approximately 50\% of its asymptotic value \citep[e.g.][]{Guimond2018-FalsePositives, Stark2019-ExoEarthYield}. The same form approaches unity at large separation, reflecting the expectation that planets well outside the IWA suffer little additional core-throughput penalty. Thus, planets close to the IWA have reduced signal count rates and require longer integrations to reach a fixed detection signal-to-noise ratio. 

The background count rate $C_B$ is modeled as the sum of the stellar leakage rate $C_{\rm speckle}$, the local zodiacal and exozodiacal count rates within the photometric aperture, and instrumental noise terms such as dark current, readout noise and clock-induced charge. We adopt a fixed exozodiacal dust level of $N_{\rm exozodi}=3$ for every target, such that the exozodiacal count rate is three times the one-zodi normalization listed in Table \ref{Tab: Noise Model Parameters}. The stellar leakage rate $C_{\rm speckle}$ is:
\begin{equation}
    C_{\rm speckle} = \epsilon_{\rm raw} C_{*}
\end{equation} 
where $\epsilon_{\rm raw}$ is the raw separation dependent contrast. Unlike our choice of a flat contrast floor bounded by the working angles, detailed coronagraphic yield calculators use spatially dependent coronagraph throughput and leaked stellar light terms when computing exposure times \citep[e.g.][]{Savransky2016-exosims1, Stark2019-ExoEarthYield}. To approximate this behaviour, we define an analytical surrogate for the raw separation dependent contrast that is degraded near the IWA and asymptotes to the adopted contrast floor at higher separations:
\begin{equation}
    \epsilon_{\rm raw} = \epsilon_{\rm floor}\left[1 + (f_{\rm IWA} - 1)\exp{\left(-\left[\frac{x - 1}{w}\right]^p\right)}\right]
\end{equation}
where $x=\rho / \rm{IWA}$ is the sky-separation defined in units of the IWA and $\epsilon_{\rm floor} = 10^{-10}$ is the chosen contrast floor. We set $f_{\rm IWA} = 3$, $w=0.5$ and $p = 2$, resulting in three times worse contrast at the IWA that approaches the contrast floor beyond a few IWA. This allows us to test whether a plausible near-IWA degradation in residual stellar leakage materially changes the detected catalog.

We model the systematic residual speckle structure not fully removed by calibration or post-processing as:
\begin{equation}
    C_{\rm sp, sys} = \frac{f_{\rm PP}}{G_{\rm PP}} C_{\rm speckle}
\end{equation}
where $f_{\rm PP}$ is the speckle stability factor and $G_{\rm PP}$ represents the improvement from algorithmic post-processing beyond the benefit of stability in differential imaging. We adopt $f_{\rm PP}=1/30$, motivated by the $30\times$ post-processing contrast gain explored in EXOSIMS/WFIRST-AFTA yield simulations \citep{Savransky2016-exosims1}. A gain of approximately $10\times$ is commonly adopted as a conservative assumption for future space-based coronagraphs \citep[e.g.][]{Ygouf2016-WFIRSTCoronagraph}, while more aggressive residual-speckle suppression remains an active area of development for HWO-class observations \citep[e.g.][]{Choquet2024-Postprocessing}. \added{Coupled with the post-processing gain, $G_{PP} = 5$, this leads to a combined speckle stability and post-processing improvement of a factor of $1/150$, which is deliberately more optimistic than previous LUVOIR and HabEx studies.}

Given $C_p$, $C_B$ and $C_{\rm sp, sys}$, we compute the exposure time $t_{\rm req}$ required to reach a broadband detection threshold of $S/N=7$ following \citet{Kasdin2006-Planet_Detection_SNR} who suggest the threshold for a reduced probability of false alarms and missed detections. The resulting $S/N$ is:
\begin{equation}
    \frac{S}{N} = \frac{C_pt_{\rm req}}{\sqrt{(C_p+C_B)t_{\rm req} + (C_{\rm sp,sys}t_{\rm req})^2}}
\end{equation}
where the first term in the denominator represents stochastic photon noise and the second term represents the residual non-averaging speckle floor. Solving for the exposure time required to reach the adopted threshold gives:
\begin{equation}
t_{\rm req} = \frac{(S/N)^2(C_p+C_B)}{C_p^2-(S/N)^2 C_{sp,sys}^2}.
\end{equation}
We then impose this as an additional detection criterion. A planet epoch that already satisfies the baseline working-angle and contrast cuts is retained in the noise-model-limited catalog only if:
\begin{equation}
t_{\rm exp} \geq t_{\rm req}
\end{equation}
where $t_{\rm exp}$ is the assumed exposure time available for that visit. This criterion converts the noise model into a simple post-processing filter on the observing logs, which can be used to test the effect of the model on the number of detections, which directly affects demographic inference.

\begin{figure*}[htbp]
    \centering
    \includegraphics[width=\textwidth]{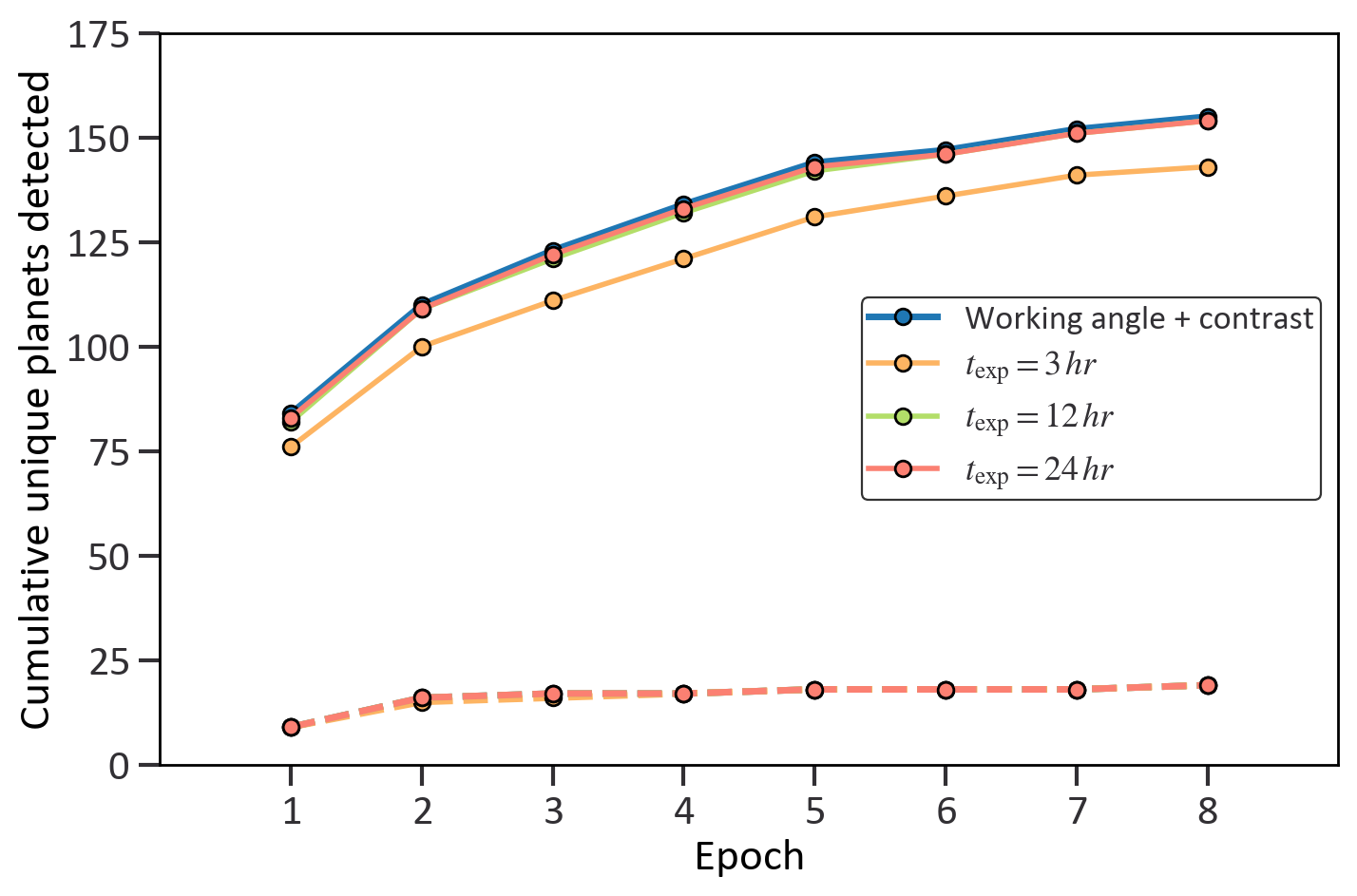}
    \caption{Cumulative number of unique planets detected as a function of observing epoch for the baseline working angle/contrast detection catalog and for catalogs additionally filtered by the noise-model limited exposure time criterion. All curves use the same target list, injected planet population, observing epochs, and cadence strategy - only the final detection criterion differs. The blue line corresponds to the baseline criterion and the red, green and orange lines correspond to $t_{\rm exp} = 3, 12, 24$ hr respectively. Solid curves show all detected planets, while dashed curves show the subset classified as exo-Earths. By epoch 8, the baseline catalog contains 155 unique planets, compared to 143, 154 and 154 respectively for the three noise-model catalogs, corresponding to fractional reductions of $7.7\%$, $0.6\%$ and $0.6\%$. Thus, for exposure times near the fiducial 12 hr case, imposing the additional noise model produces only a small reduction in the detected catalog.}
    \label{fig:ETC Comparison}
\end{figure*}

We test three choices of per-visit exposure time: $t_{\rm exp}=3$, 12, and 24 hr. We adopt $t_{\rm exp}=12$ hr as the fiducial case because it is approximately the per-visit exposure time obtained by distributing a one-year exposure-time budget, motivated by \citet{Stark2015-ApertureSizeDIMission}, over our fixed survey of 98 stars observed at eight epochs:
\begin{equation}
\frac{1\,{\rm yr}}{98\times 8} = 11.2\,{\rm hr}.
\end{equation} 
The 3 hr case represents a deliberately restrictive exposure time limit, while the 24 hr case tests a more permissive, deeper search limit. Unlike yield optimization algorithms like the Altruistic Yield Optimization (AYO; \citet{Stark2014-AYO, Stark2015-ApertureSizeDIMission}), we do not allocate exposure time among targets adaptively to maximize yield. The exposure time is distributed evenly across all targets as a threshold for testing whether the added noise model materially changes the detected catalog.

Figure \ref{fig:ETC Comparison} compares the cumulative number of unique planets detected as a function of epoch in the baseline working-angle and contrast catalog and in the three noise-model limited catalogs. The baseline catalog contains 84 unique planets by the first epoch, 134 by epoch 4 and 155 by epoch 8. The 3-hr, 12-hr and 24-hr catalogs contain 76, 82 and 83 planets by epoch 1, 121, 132 and 133 planets by epoch 4 and 143, 154 and 154 planets by epoch 8. In epoch 8, this corresponds to fractional reductions of $7.7\%$, $0.6\%$ and $0.6\%$, respectively, from the baseline catalog.

The dashed curves in Figure \ref{fig:ETC Comparison} show the corresponding cumulative detections of unique exo-Earths, using the radius and HZ criteria defined in Section \ref{Sec: Habitable Zone + exo-Earths}. The baseline catalog contains 9 exo-Earths after the first epoch, increasing to 16, 17, 18 and 19 after epochs 2, 3, 5 and 8, respectively. All four Figure \ref{fig:ETC Comparison} catalogs are evaluated at the same observing epochs, thereby isolating the effect of the exposure time criterion. This schedule advances the mission clock by 24 hours per stellar visit, whereas the fiducial observing log defined in Section \ref{Sec: Observing Strategy} advances it by 12 hours per visit. Consequently, the two simulations follow slightly different adaptive schedules and need not produce identical detected samples. The 12-hr and 24-hr limits reproduce this progression exactly, while the more restrictive 3-hr limit detects one fewer exo-Earth at epochs 2 and 3 but recovers the same 18 exo-Earths by epoch 5. Thus, in this realization, the assumed noise-model criterion can delay the first detection of some exo-Earths but does not reduce their final yield, even for the restrictive 3-hr exposure-time limit. These curves count detections of exo-Earths in the input catalog. They do not indicate that their HZ membership has been established from the available observations. The number of epochs required to infer and confirm HZ membership from the recovered orbital posteriors is instead shown in Figure \ref{fig:hz_classification_comparison}.

The reduction in detections is therefore minor for a 12-hr exposure per target, motivated by a 1 year total exposure time budget. This indicates that, for the fiducial architecture and cadence strategy considered here, the detected catalog is controlled primarily by the working angle and contrast cuts rather than by the additional noise-model limited exposure time criterion. This finding is similar to \citet{Stark2014-AYO}, who find that once the effective contrast floor is sufficiently deep, yield is primarily controlled by telescope diameter, inner working angle and coronagraph contrast more than the noise floor. We therefore retain the baseline working angle and contrast completeness maps for the occurrence rate analysis. This choice keeps the demographic inference tied directly to the two architectural parameters explored in this work, IWA and contrast floor, and avoids introducing additional model dependence from assumptions in the noise prescription.

\subsubsection{Fitting the Occurrence Rate Model} \label{Sec: OR Fitting}
To link the occurrence rate model to the data, we evaluate the likelihood on a four-dimensional grid in $(R_P, P, e, M_\star)$. Following \citet{Nielsen2019}, for a given set of model parameters, we integrate the parametric occurrence rate (Equation \ref{Eqn: OR Model}) over each grid cell and weight it by the corresponding completeness $C(R_P,P,e,M_\star)$ (Figure \ref{fig:tongue_plot_fiducial}). This gives the expected number of detected planets $\lambda_j$ for each grid cell $j$. 

Because the orbital period and eccentricity of a detected planet are not known exactly, we do not assign each planet to a single cell. Instead, each planet remains one discrete catalog event whose unknown cell assignment is marginalized over its orbital posterior. Let $q_{ij}$ be the fraction of the orbital posterior for planet $i$ in cell $j$, and let $\pi_j$ be the probability assigned to that cell by the priors used in the orbit fit. The resulting likelihood is:
\begin{equation}
\label{Eqn: Demographic likelihood}
\ln \mathcal{L} =\sum_{i=1}^N\ln\left[\sum_j \frac{q_{ij}}{\pi_j}\lambda_j\right] - \sum_j \lambda_j + \mathrm{const}
\end{equation}
The factor $q_{ij}/\pi_j$ removes the influence of the priors from the orbit fitting before the planet is evaluated under the population model. In our implementation, $\pi_j$ is obtained by integrating the log-uniform period prior and the Beta$(0.867,3.03)$ eccentricity prior over cell $j$. Planet radius and stellar mass are treated as known, so the marginalization is performed only over period and eccentricity. 

When an orbital posterior is confined to a single cell, Equation \ref{Eqn: Demographic likelihood} reduces to the ordinary Poisson likelihood. A derivation of this posterior-marginalized likelihood from an ordinary Poisson likelihood, and numerical tests of its limiting behavior are presented in Appendix \ref{Appendix: Marginalized Likelihood}.

\subsubsection{Occurrence Rate Posteriors}

\begin{figure*}[htbp]
    \centering
    \includegraphics[width=\textwidth]{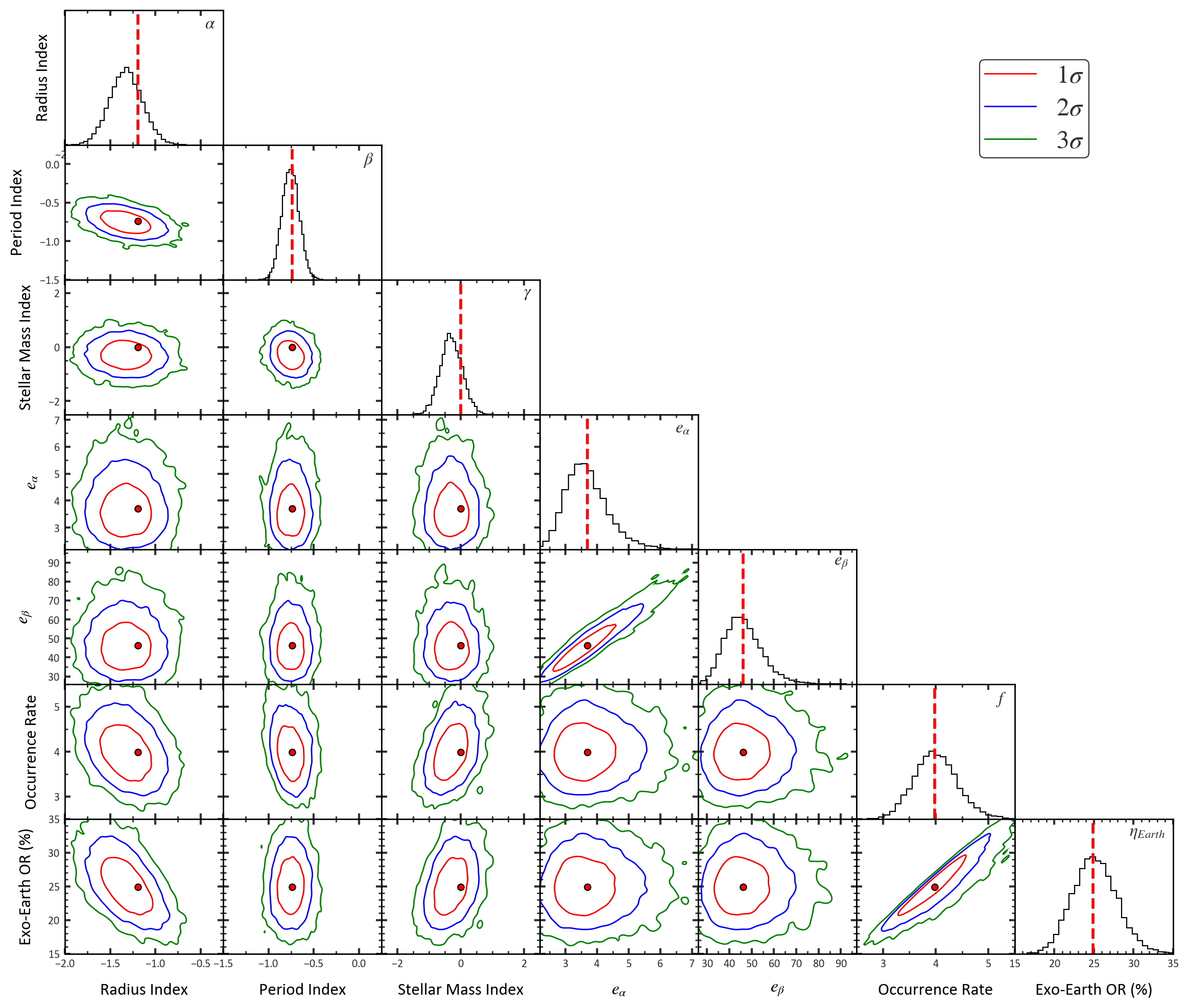}
    \caption{Posterior distributions of the parameters in the occurrence rate model fit to planets detected with our fiducial HWO configuration (IWA = $0.06''$, contrast = $10^{-10}$, OWA = $1''$). Contours show the 68\%, 95\%, and 99.7\% credible regions (red, blue, and green, respectively). The model is defined over $R_P \in [0.5, 3.4]\,R_\oplus$, $P \in [0.03, 10]$ yr, and $e \in (0, 0.99]$, with SAG13 shape parameters and the realized catalog mean $f=3.98$ overplotted in red. The recovered posteriors closely reproduce the input slopes and realized normalization, demonstrating that an exoplanet survey of 98 stars conducted with our fiducial configuration can robustly recover the underlying occurrence parameters.}
    \label{fig:corner_plot}
\end{figure*}

Posterior distributions for all model parameters under our fiducial HWO configuration are shown in Figure \ref{fig:corner_plot}, with the input SAG13 values overplotted in red for comparison.

SAG13 adopts power-law indices of $\alpha = -0.19$ in $\log R$ (equivalent to $-1.19$ in linear $R$) and $\beta = 0.26$ in $\log P$ (equivalent to $-0.74$ in linear $P$). In linear space, this model predicts smaller, short-period planets to be more common than larger, long-period planets. In this work, we report slopes in linear space, related to the SAG13 values by $\alpha_{\mathrm{linear}} = \alpha_{\log} - 1$ and $\beta_{\mathrm{linear}} = \beta_{\log} - 1$.

With the fiducial configuration, we recover $\alpha = -1.33 \pm 0.18$ and $\beta = -0.75 \pm 0.09$, both consistent with the input values at the $1\sigma$ level. This agreement indicates that HWO can accurately reproduce the SAG13 trends of decreasing occurrence with radius and period, validating the completeness-weighted inference.

The stellar mass index is less well constrained. While the input SAG13 population assumes no mass dependence ($\gamma = 0$), our fit yields $\gamma = -0.30\pm0.35$, nearly offset from zero at the $1\sigma$ level. However, tests across ten independent SAG13 realizations show that the recovered $\gamma$ scatters symmetrically around zero, demonstrating that this apparent offset is attributable to Poisson noise rather than systematic bias. The limited stellar mass range in the adopted target list ($0.4-1.5$ $M_\odot$), with 70\% of stars between 0.8 and 1.2 $M_\odot$ further weakens the survey’s leverage on this parameter.

The eccentricity distribution was simulated as a Rayleigh with scale parameter $\sigma = 0.061$. Fitting with a flexible Beta distribution, we obtain $e_{\alpha} = 3.61^{+0.71}_{-0.57}$ and $e_{\beta} = 45.60^{+8.85}_{-7.44}$. These values reproduce the eccentricity distribution of the detected planets closely (see Sec. \ref{sec: Model Validation}), confirming that the Beta form captures the underlying distribution without bias.

Though the total integrated occurrence rate predicted by SAG13 is $f=3.8$ planets per star across $0.5-3.4\,R_{\oplus}$, $0.03-10\,\mathrm{yr}$, and an eccentricity range of $0-0.99$, our realization contains 3.98 planets per star. Our model yields $f = 3.99^{+0.41}_{-0.39}$, fully consistent with the injected SAG13 occurrence rate and the realized catalog mean. This close agreement reflects the strong constraint on the total occurrence rate provided by the large number of detected planets, even when some of the other parameters remain comparatively weakly constrained.

\begin{figure*}[htbp]
    \centering
    \includegraphics[width=\textwidth]{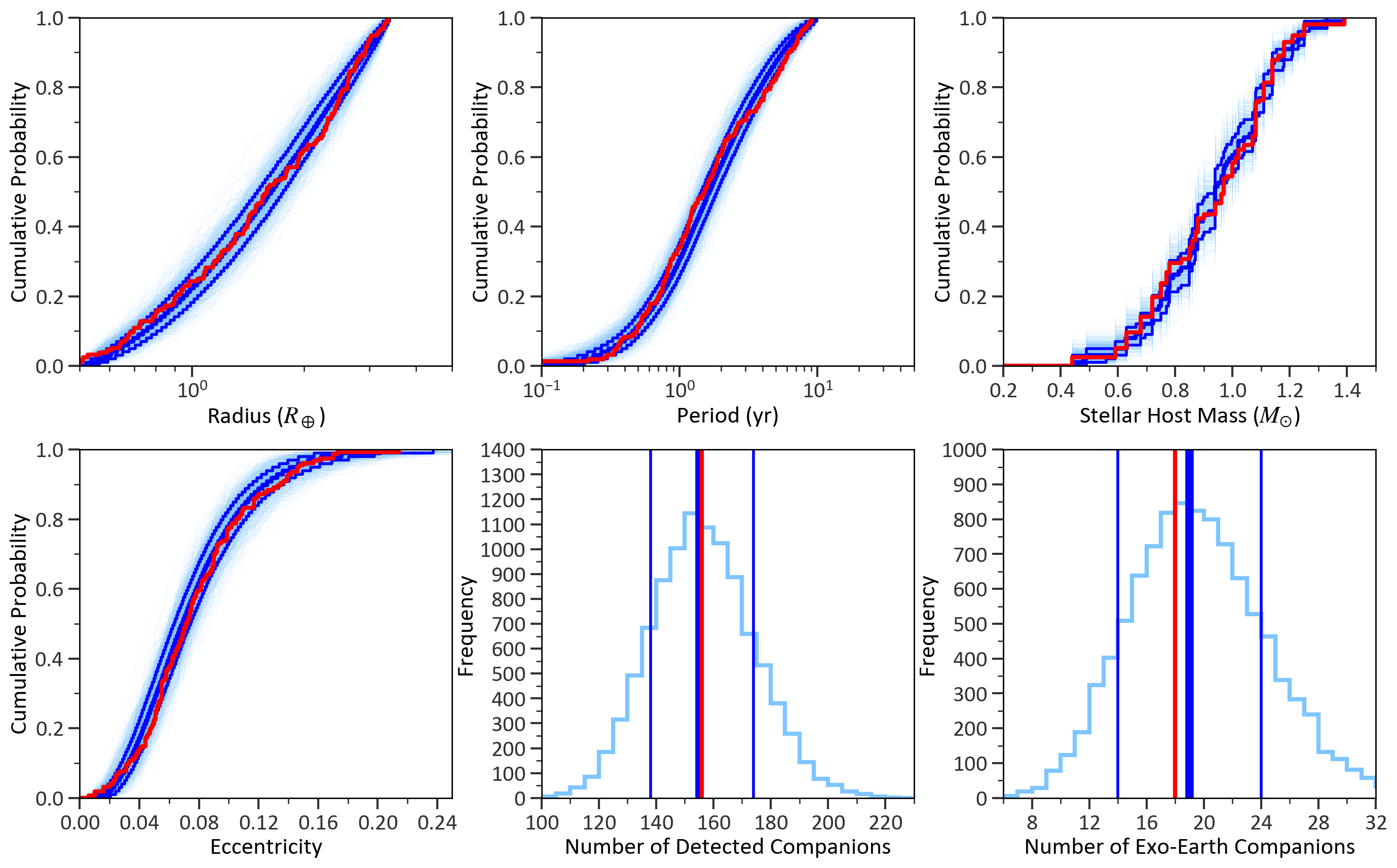}
    \caption{Cumulative distributions of detected planets (red) compared to 10,000 mock surveys generated from posterior draws of the occurrence rate model (blue). Thick blue curves denote the median and 16th-84th percentile ranges across the mock surveys. Panels show cumulative distributions in planet properties, while histograms summarize the total number of detections and the number of detected exo-Earths (defined as planets within the host star’s HZ and $R_P \in (0.8, 1.4)\,R_\oplus$). The close agreement between the observed survey and the posterior-predicted distributions indicates that the choice of occurrence rate model is justified and fit reproduces the detections within statistical uncertainty.}
    \label{fig:Cum_Dist}
\end{figure*}

We further compute the exo-Earth occurrence rate for a Sun-like star as $\eta_\oplus = 25.07^{+2.85}_{-2.71}\%$. For each posterior draw, we integrate the fitted occurrence-rate model over $R_P \in (0.8, 1.4)\,R_\oplus$ and over the combinations of period and eccentricity for which both periastron and apastron lie within the Solar HZ. For a circular orbit, the adopted HZ boundaries correspond to $P \in [0.65,2.35]$ yr with the permitted period range narrowing with increasing eccentricity. This is consistent with the true value of $\eta_\oplus = 24.90\%$ for the input population. 

The comparatively narrow credible intervals on $\eta_\oplus$ are conditional on the adopted parametric population model. In particular, the full-population fit constrains radius and period trends using detections spanning a substantially wider region of parameter space than the exo-Earth domain, and $\eta_\oplus$ inherits information from those shared trends. It should therefore not be interpreted as the
direct counting precision obtainable from the detected exo-Earths alone. For a catalog containing $N_\oplus$ detected exo-Earths, the naive Poisson counting scale is $N_\oplus^{-1/2}$ before accounting for incompleteness and uncertainty in HZ classification. We quantify the corresponding exo-Earth-only constraint in
Section \ref{Sec: Exo-Earth Only}.

In summary, the fit to our fiducial HWO configuration robustly recovers the SAG13 slopes in radius and period, shows no evidence for spurious stellar-mass trends, and yields total occurrence rates consistent with the input population. Across ten independent SAG13 realizations, we observe modest realization-to-realization scatter in the recovered posteriors for all parameters, but no systematic bias in any dimension. Together, these results demonstrate that HWO can reliably recover population-level demographics from a heterogeneous planet sample under realistic detection biases.

\subsubsection{Model Validation} \label{sec: Model Validation}
The results above demonstrate that, for the fiducial HWO configuration, our inference framework accurately recovers the input SAG13 occurrence rate distribution. Real surveys, however, lack such ground truth. In such cases, clean, well-constrained posteriors do not themselves guarantee that the fitted model accurately reproduces the observed detections. To mirror the workflow that would be required for HWO data, we therefore perform a posterior predictive check: using the inferred occurrence rate model to generate mock detected populations and comparing them to the actual survey outcomes. If the derived planet occurrence rate model accurately represents the underlying planet population, then the results from the mock survey should be similar to the results from a real survey.

To generate the mock surveys, we draw 10,000 random samples from the posterior distribution of the model parameters. Each draw provides the occurrence rate parameters for one mock survey, resulting in 10,000 total mock surveys. For each draw, we compute the expected number of planets for each star in the sample using Equation \ref{eqn:Planets_per_star}. Using this expectation value, we sample the actual number of planets around each star from a Poisson distribution centered on this expectation. Each planet is assigned $(R_P, P, e)$ by sampling from the parametric form of Equation \ref{Eqn: OR Model}. The detectability of a planet is then determined probabilistically: a planet is counted as detected if $u < C(R_P,P,e)$, where $u\sim U(0,1)$ and $C(R_P,P,e)$ is the completeness for the corresponding star in that $(R_P,P,e)$ bin. Repeating this process for all stars over 10,000 mock surveys produces 10,000 sets of `detected' exoplanets that can be compared directly to the planets detected by the true survey.

\begin{figure}[htbp]
    \centering
    \includegraphics[width=0.47\textwidth]{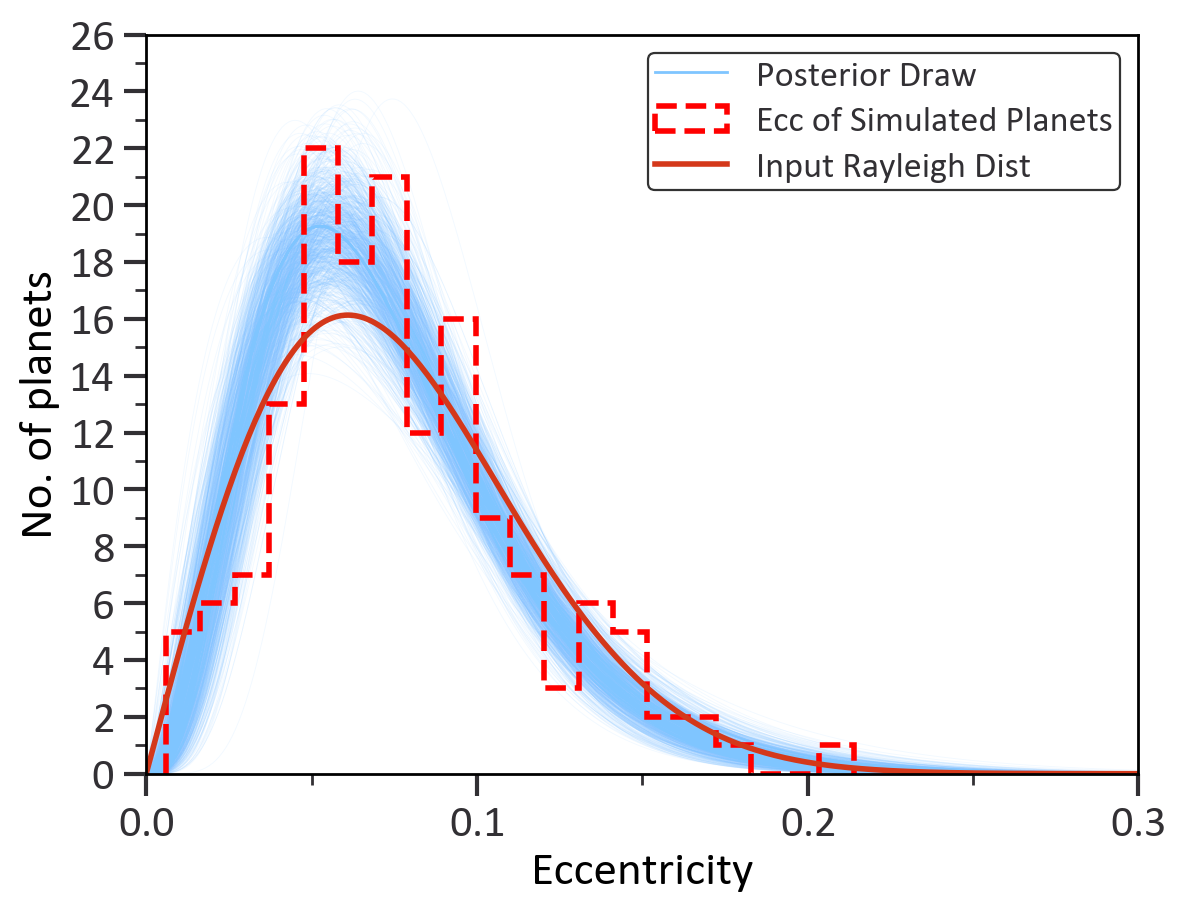}
    \caption{Comparison of eccentricity distributions. The input Rayleigh distribution ($\sigma=0.061$, maroon) is shown alongside the eccentricity distribution of the simulated detected planets (red). Blue curves are posterior draws from the fitted Beta distribution used in the occurrence rate model. Although the analytic forms differ slightly, the Beta distribution closely matches the detected-planet distribution, demonstrating its flexibility as a parameterization for eccentricity.}
    \label{fig:Ecc_Dist}
\end{figure}

Figure \ref{fig:Cum_Dist} shows this comparison. The red curves and vertical lines represent the cumulative distributions and counts of the actual detected planets, while the blue curves show the median and $16-84$th percentile ranges across the 10,000 mock surveys. We examine the cumulative distributions in planet radius, orbital period, stellar mass, and eccentricity, along with histograms of the total number of detections and of the detected exo-Earths. Here we define exo-Earths as planets with $R_P \in(0.8, 1.4)\,R_\oplus$ on orbits entirely within their host star's HZ (following \cite{kopparapu2013-hz}).

The observed survey falls comfortably within the predicted ranges in all parameters. Modest deviations (e.g., a slight overprediction in the number of exo-Earths) are consistent with Poisson scatter and do not indicate systematic model bias. We verified this by repeating the analysis on 10 independently simulated universes, confirming that the offsets are stochastic rather than systematic. These results demonstrate that the fitted model not only recovers the input SAG13 parameters but also reproduces the distribution of observed detections, validating the completeness-weighted inference framework.

Eccentricity provides a particularly unique test: The simulated planets were generated from a Rayleigh distribution ($\sigma = 0.061$), whereas the fitted model adopts a Beta distribution for greater flexibility. This choice is made since no universal eccentricity model is accepted across the literature \citep[e.g.,][]{VanEylen2019-SmallPlanetEcc, Sagear2023-smallPlanetEcc, Gilbert2025-PlanetEcc}. Figure \ref{fig:Ecc_Dist} compares the two: the maroon curve shows the Rayleigh input, the red histogram shows the eccentricity distribution of the detected population, and the blue lines are posterior draws from the fitted Beta distribution. As expected from their different analytic shapes, the Beta fit does not exactly reproduce the Rayleigh at very low eccentricities (slightly lower density for $e\lesssim0.05$ and a modest peak-height difference). But crucially, the Beta distribution closely matches the eccentricity distribution of the detected planets, which is the quantity actually constrained by the survey, confirming its adequacy for demographic inference. This shows that the Beta parameterization is adequate for demographic inference even if the parent distribution is Rayleigh.

In summary, the posterior predictive validation confirms that the fiducial HWO configuration detects a sufficient number of planets to perform accurate demographics. Together with our chosen occurrence rate model, this framework effectively recovers the underlying occurrence rate distribution. The framework correctly accounts for detection biases and survey incompleteness, and the eccentricity test demonstrates that modest flexibility in parameterization suffices to capture the true population. Additionally, the results demonstrate that the functional form of the occurrence rate model accurately reproduces the marginal distributions of detected planets across radius, period, stellar mass, and eccentricity. In later sections, we relax this assumption and show how departures from the true functional form manifest as systematic discrepancies in posterior predictive distributions (See Section \ref{sec: Model Mismatch}). Collectively, these results establish that demographic inference with the fiducial HWO configuration is robust under realistic survey conditions and a reasonable choice of an occurrence rate model, providing confidence that the mission can deliver unbiased population-level constraints in addition to its exo-Earth yield.

\begin{figure*}[htbp]
    \centering
    \includegraphics[width=\textwidth]{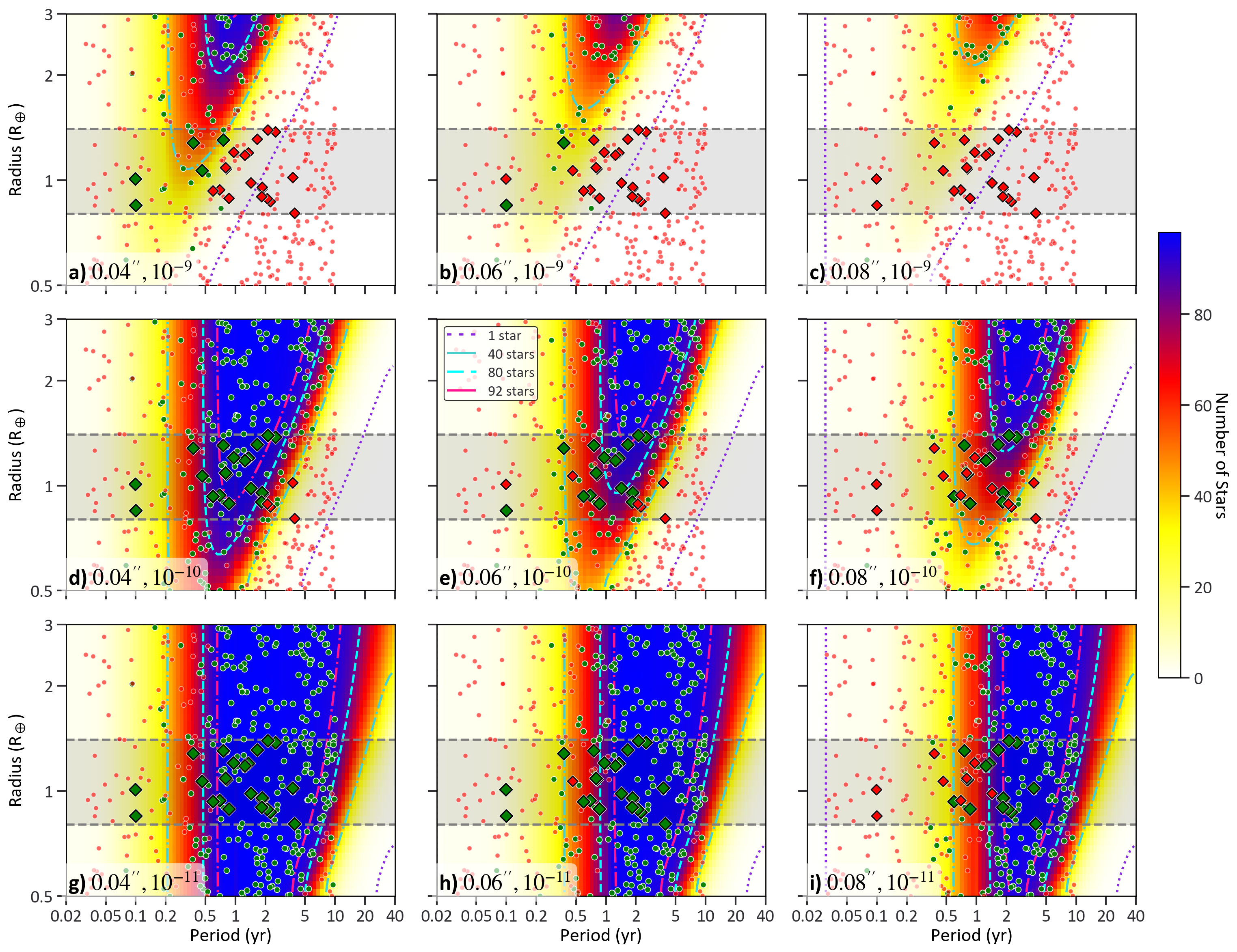}
    \caption{Detection completeness maps in planet radius-period space across nine HWO architectures. Rows correspond to contrast floors of $10^{-9}$, $10^{-10}$, and $10^{-11}$ (top to bottom), while columns correspond to IWAs of $0.04''$, $0.06''$, and $0.08''$ (left to right). Green and red points mark simulated planets that are detected or undetected, respectively, under each architecture. The same underlying planet population is used in all panels, with only the instrument parameters varied. As expected, decreasing the IWA and improving the contrast floor broaden and deepen the completeness region, yielding higher detection rates, with contrast playing the dominant role in overall sensitivity.}
    \label{fig:3x3_tplot}
\end{figure*}

\begin{figure*}[htbp]
    \centering
    \includegraphics[width=\textwidth]{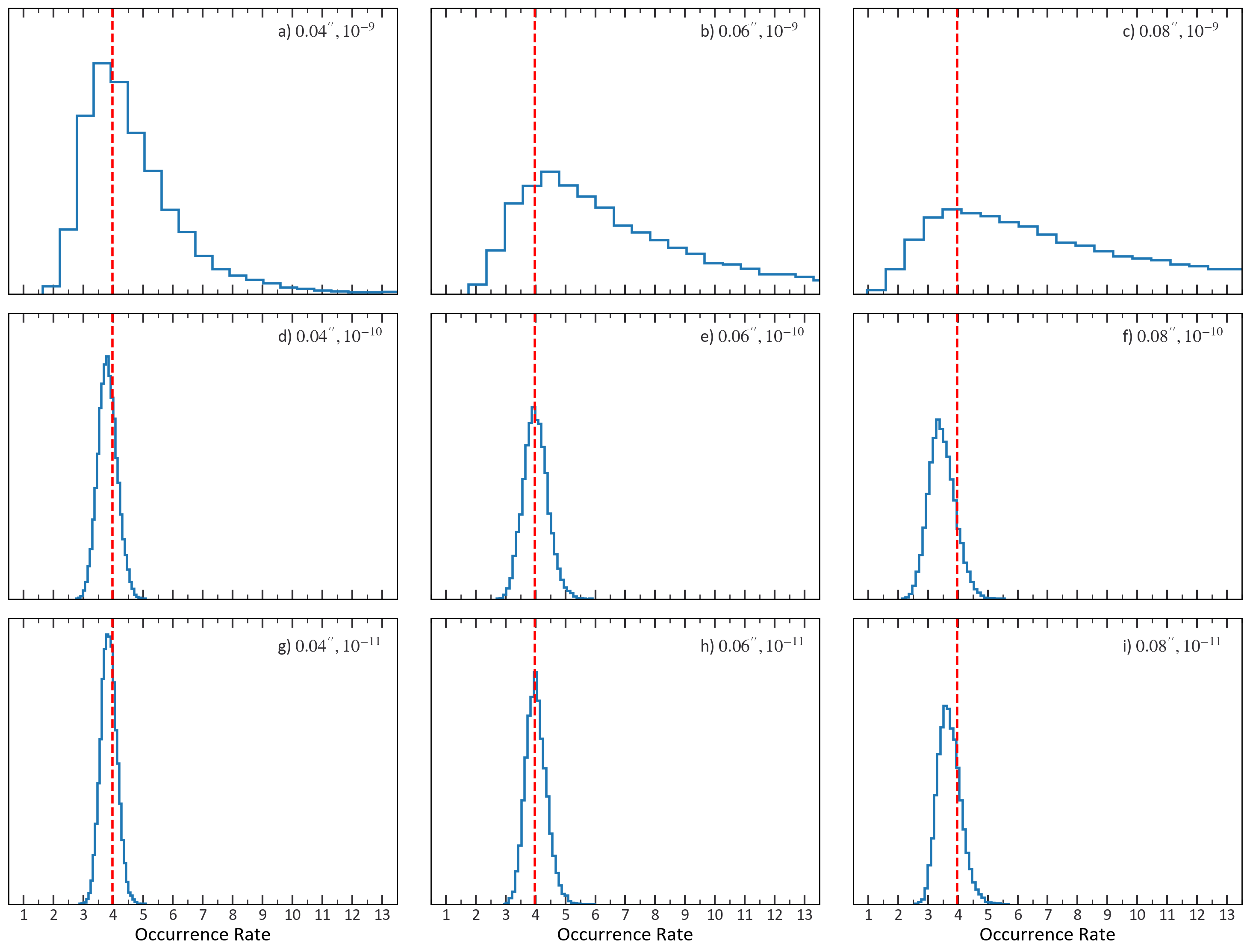}
    \caption{One-dimensional posteriors for the occurrence rate $f$ (planets per $1\,M_\odot$ star) across nine HWO architectures, evaluated over $R_P \in [0.5, 3.4]\,R_\oplus$, $P \in [0.03, 10]$ yr, and $e \in (0, 0.99]$. Rows correspond to contrast floors of $10^{-9}$, $10^{-10}$, and $10^{-11}$ (top to bottom), while columns correspond to IWAs of $0.04''$, $0.06''$, and $0.08''$ (left to right). The red vertical line marks the realized catalog mean of 3.98 planets per star, $f=3.98$. All architectures with contrast at or better than $10^{-10}$ recover posteriors tightly centered on this value. At the poorest contrast ($10^{-9}$), reducing the IWA from $0.08''$ to $0.06''$ noticeably improves recovery of $f$, though the constraints remain weaker than for deeper contrasts}
    \label{fig:3x3_OR_plot}
\end{figure*}

\subsection{Impact of Instrument Architecture} \label{Sec: Instrument Architecture}
Thus far, we have focused on a single, fiducial HWO architecture to study yield and demographic recovery. We now examine how these outcomes depend on instrument design, specifically the IWA and contrast floor. We simulate nine architectures spanning IWA = $0.04'', 0.06'', 0.08''$ and contrast floors of $10^{-9}, 10^{-10}, 10^{-11}$, with our fiducial configuration in the center, and compare their performance in terms of completeness, planet yield, and the fidelity of recovered occurrence rates.

We begin with completeness maps in planet radius-period space (Figure \ref{fig:3x3_tplot}). In the $3\times3$ grid, IWA increases left to right and contrast becomes deeper from top to bottom. The inner edge of each map is set by IWA: smaller IWAs permit detection of shorter-period planets. The outer and lower edges are defined by contrast: deeper contrast extends sensitivity to fainter, long-period planets. As expected, architectures with both a small IWA and a deep contrast floor show the broadest and deepest high-completeness regions, particularly in the Earth-analog regime ($R_P \sim 1\,R_\oplus$, $P \sim 1$ yr). In comparison, architectures limited to a contrast floor of $10^{-9}$ fail almost completely in this region regardless of IWA.

These trends translate directly into detection yield. Of the 390 simulated planets, 80 lie in their host star's HZ and 24 of those qualify as exo-Earths ($0.8-1.4\,R_\oplus$). Extending the analysis framework applied to our fiducial configuration described in Section \ref{Sec: Fiducial Config} to the remaining 8 architectures, we find that contrast is the dominant driver for exo-Earth detectability and planet yield: at $10^{-9}$, only 5, 2, and 0 exo-Earths are detected for IWAs of $0.04'', 0.06''$, and $0.08''$, respectively. In comparison, all architectures with contrast $\leq 10^{-10}$ and IWA $\leq 0.06''$ detect $\geq18$ of the 24 exo-Earths, with diminishing returns only beyond a contrast floor of $10^{-10}$. Holding IWA fixed (e.g., at $0.08''$) and improving contrast from $10^{-9}$ to $10^{-10}$ to $10^{-11}$ increases total detections from 26 to 119 to 225, and progressively tightens the $f$ posterior.

IWA plays a secondary, but sometimes decisive, role. At fixed contrast of $10^{-9}$, reducing IWA from $0.08''$ to $0.06''$ increases total detections from 26 to 41 and, crucially, narrows the total occurrence rate posteriors: the $(0.08'',10^{-9})$ design yields a broad posterior $f = 6.86^{+6.43}_{-3.21}$, whereas the $(0.06'',10^{-9})$ design recovers $f = 6.06^{+4.62}_{-2.23}$, consistent with the realized catalog mean of $f=3.98$ within $1\sigma$. Thus, even at poor contrast, a modest improvement in IWA can cross the sensitivity threshold needed for reliable recovery of $f$. Among all nine designs, the best case, $(0.04'',10^{-11})$, yields the tightest posteriors on the total occurrence rate: $f = 3.85^{+0.28}_{-0.26}$. Figure \ref{fig:3x3_OR_plot} shows the distribution of 1D posteriors for the total occurrence rate $f$ across all 9 architectures.

Other parameters show similar behavior. Architectures that only detect a small number of planets recover biased or weakly constrained slopes in radius ($\alpha$) and period ($\beta$), whereas high-contrast designs reproduce the input SAG13 slopes robustly.

Taken together, these comparisons highlight that contrast sets the overall floor for both exo-Earth yield and demographic fidelity, while IWA provides incremental boosts that can become decisive when they lift an architecture across key sensitivity thresholds. In practice, pushing contrast from $10^{-9}$ to $\leq 10^{-10}$ delivers the largest gains in both yield and parameter recovery; reductions in IWA further enhance total detections and, at a fixed poorer contrast, can improve precision in the recovery of $f$.

\subsection{Exo-Earth-centric Demographic Inference} \label{Sec: Exo-Earth Only}
To isolate how strongly the inferred $\eta_\oplus$ depends on the shared structure of the broader small planet population with exo-Earths, we repeat the demographic analysis under the deliberately restrictive assumption that exo-Earths constitute an independent population. We retain only planets with $R_P\in(0.8, 1.4)\,R_\oplus$ whose orbits remain entirely within their host stars' HZs, restrict the completeness calculation to the same domain, and fit this population without using detections outside the exo-Earth region. This experiment intentionally discards the statistical leverage supplied by the other terrestrial planets and sub-Neptunes in the survey.

For this experiment, membership in the exo-Earth demographic sample is determined from the injected planet radii and orbital parameters, so that only planets whose true orbits remain entirely within the HZ are retained. Although the demographic likelihood marginalizes over the recovered orbital posteriors, the selection of the exo-Earth population assumes correct HZ classification and known planet radii. This idealization allows us to isolate the statistical information provided by the exo-Earth detections independently of the broader small-planet population, without additionally introducing uncertainties associated with population classification.

\begin{figure*}[htbp]
    \centering
    \includegraphics[width=\textwidth]{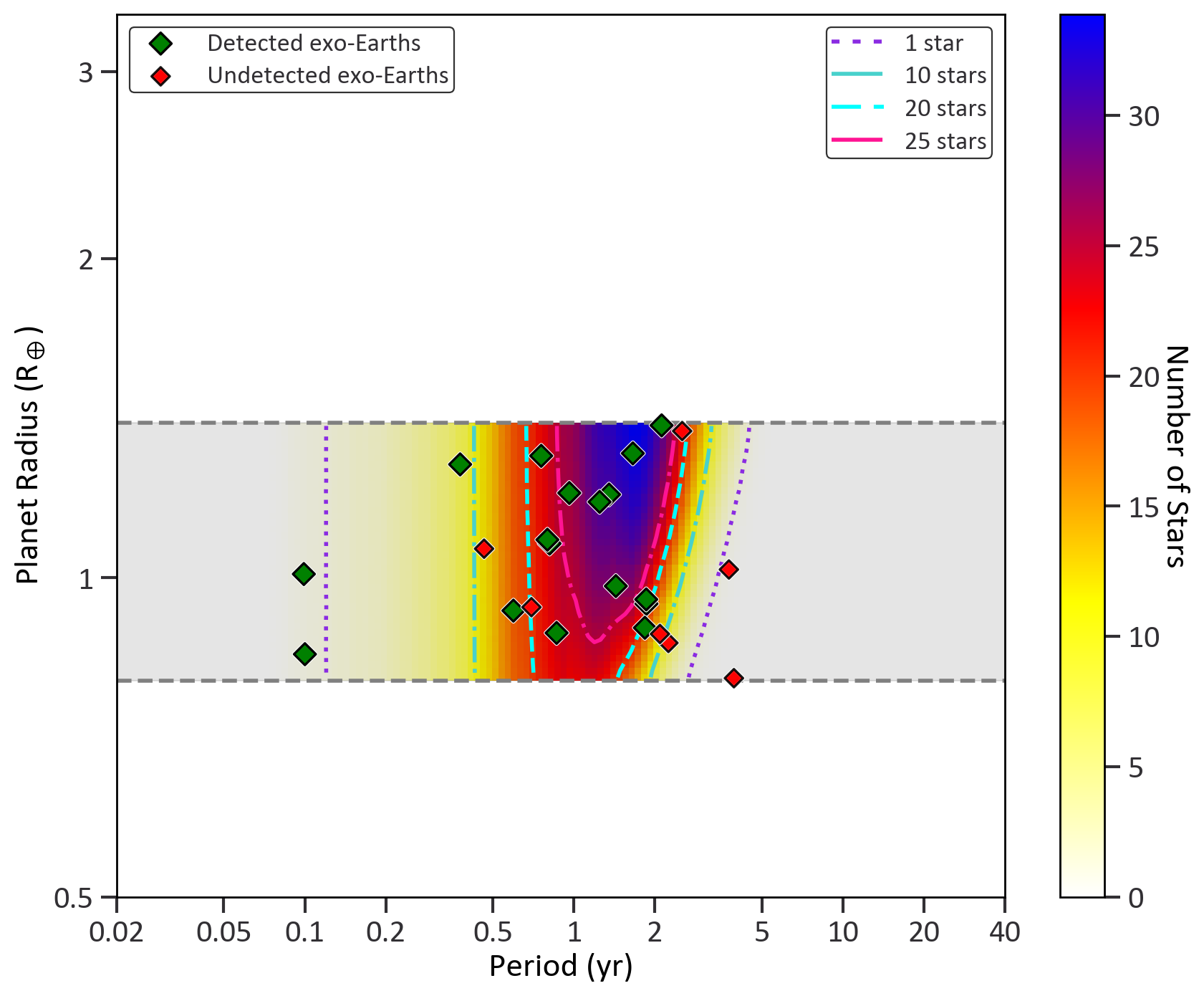}
    \caption{Exo-Earth-centric detection completeness for the fiducial HWO architecture. Green and red diamonds show detected and undetected exo-Earths, respectively, in the simulated population. Completeness is evaluated using the realized three-to-eight-visit adaptive schedule for each target and is restricted to the portion of period-eccentricity space corresponding to orbits that remain entirely within the host star's HZ. The color scale and contours show the effective number of target stars around which a planet at a given radius and period would be detected at least once, after marginalizing over the eccentricity and stellar mass dimension as described in Section \ref{Sec: Completeness Map}}.
    \label{fig:Exo-Earth Tongue Plot}
\end{figure*}

\subsubsection{Observing Strategy}
We generate a separate observing log for this experiment using the same target list, simulated SAG13 planetary systems, instrument model, and adaptive scheduling framework employed in the analysis for our fiducial architecture. But unlike the previous analysis, the number of visits to a target star is dependent on the existence of an exo-Earth candidate around it. 

Initially, every target receives three visits. Every simulated planet around an observed star is propagated in its orbit to each observing epoch, and is recorded as detected when its projected separation lies between the adopted working angles and its planet-star flux ratio exceeds the contrast floor. After the third visit, a star is removed from further follow-up if every detected planet can be excluded as an exo-Earth with greater than 95\% confidence, thereby making the observing strategy deliberately exo-Earth centric. In contrast, a star containing a planet with an unresolved HZ classification (i.e. HZ confidence between 5-95\%) continues to be observed, up to a maximum of eight visits. The resulting schedule therefore contains between three and eight visits per star, with the timing of the later visits determined from the available orbital posteriors using the adaptive scheduler described in Section \ref{Sec: Cadence}.

\begin{figure*}[htbp]
    \centering
    \includegraphics[width=\textwidth]{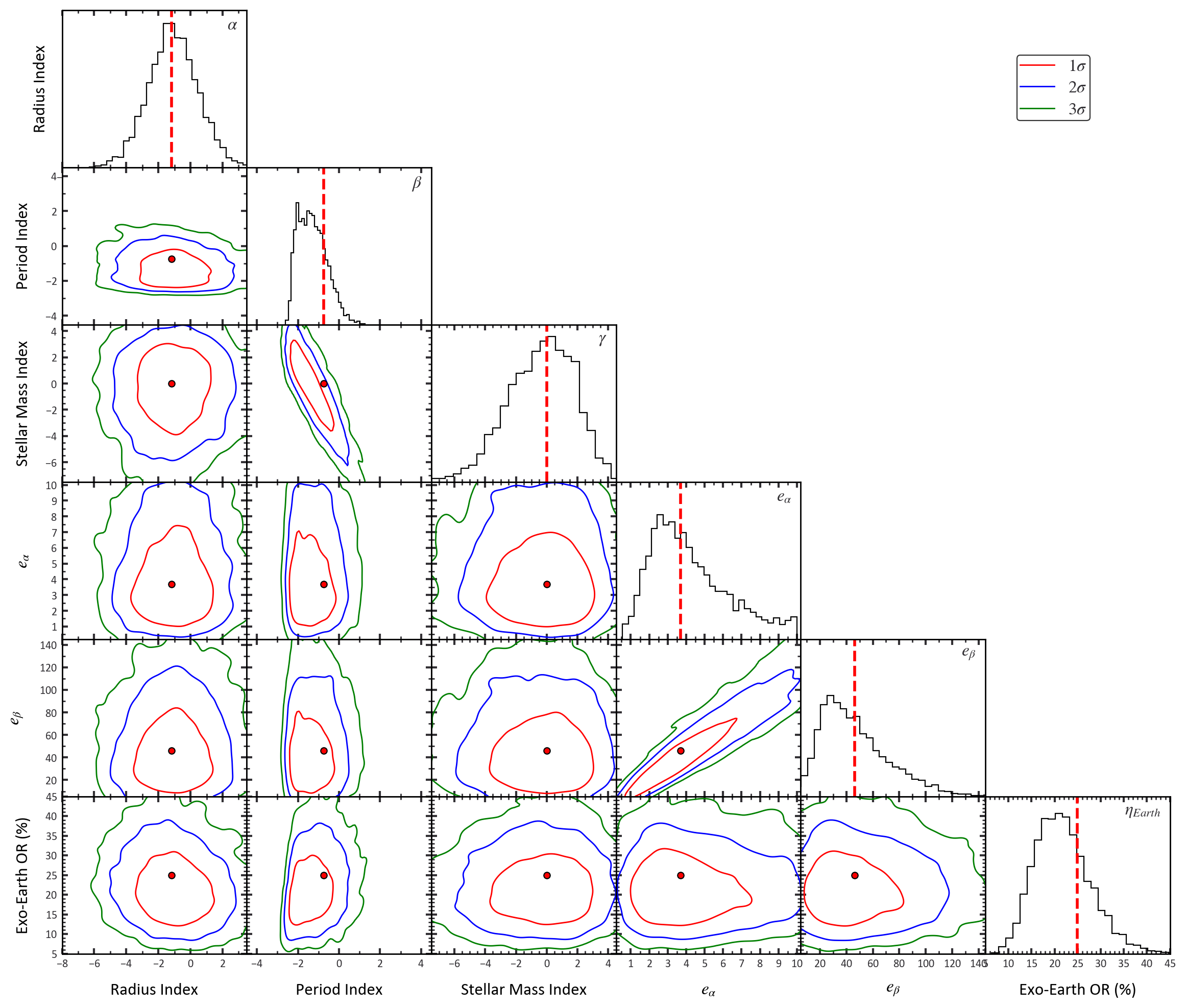}
    \caption{Posterior distributions from the exo-Earth-centric demographic analysis for our fiducial HWO architecture. The fit uses the 17 exo-Earths detected by the corresponding observing program and the exo-Earth completeness map shown in Figure \ref{fig:Exo-Earth Tongue Plot}. Diagonal panels show the one-dimensional marginalized posteriors, while off-diagonal panels show the 68\%, 95\%, and 99.7\% joint credible regions in red, blue, and green, respectively. Red dashed lines and points mark the reference SAG13 population parameters. The derived $\eta_\oplus$ is the occurrence rate of planets with $R_P\in(0.8, 1.4)\,R_\oplus$ whose entire orbits lie within the HZ of a Sun-like star.}
    \label{fig:Exo-Earth Corner Plot}
\end{figure*}

\subsubsection{Exo-Earth Completeness}
The completeness map is initially generated by applying the same strategy described in Section \ref{Sec: Completeness Map} on a grid spanning $R_P\in(0.8,1.4)\,R_\oplus$, $P\in[0.03,6]$ yr, and $e\in(0,0.99]$. Each injected planet in a $P\times R_P\times e\times M_\star$ grid cell is evaluated for detectability at the actual three-to-eight observing epochs generated for its host star by the adaptive cadence. Thus, the completeness map incorporates both the adaptive timing and the target-dependent stopping rule described above. To generate an exo-Earth centric version of this completeness map corresponding to the observing strategy, we restrict it to exo-Earth radii and keep only the regions of period-eccentricity space corresponding to orbits that remain entirely within the host star's HZ. For a star of mass $M_\star$ and luminosity $L_\star$, a period and eccentricity are retained only when:
\begin{equation}
    (P^2M_\star)^{1/3}(1-e) \geq HZ_{\rm in}(L_\star)
\end{equation}
and
\begin{equation}
    (P^2M_\star)^{1/3}(1+e) \leq HZ_{\rm out}(L_\star)
\end{equation}

\begin{figure*}[htbp]
    \centering
    \includegraphics[width=\textwidth]{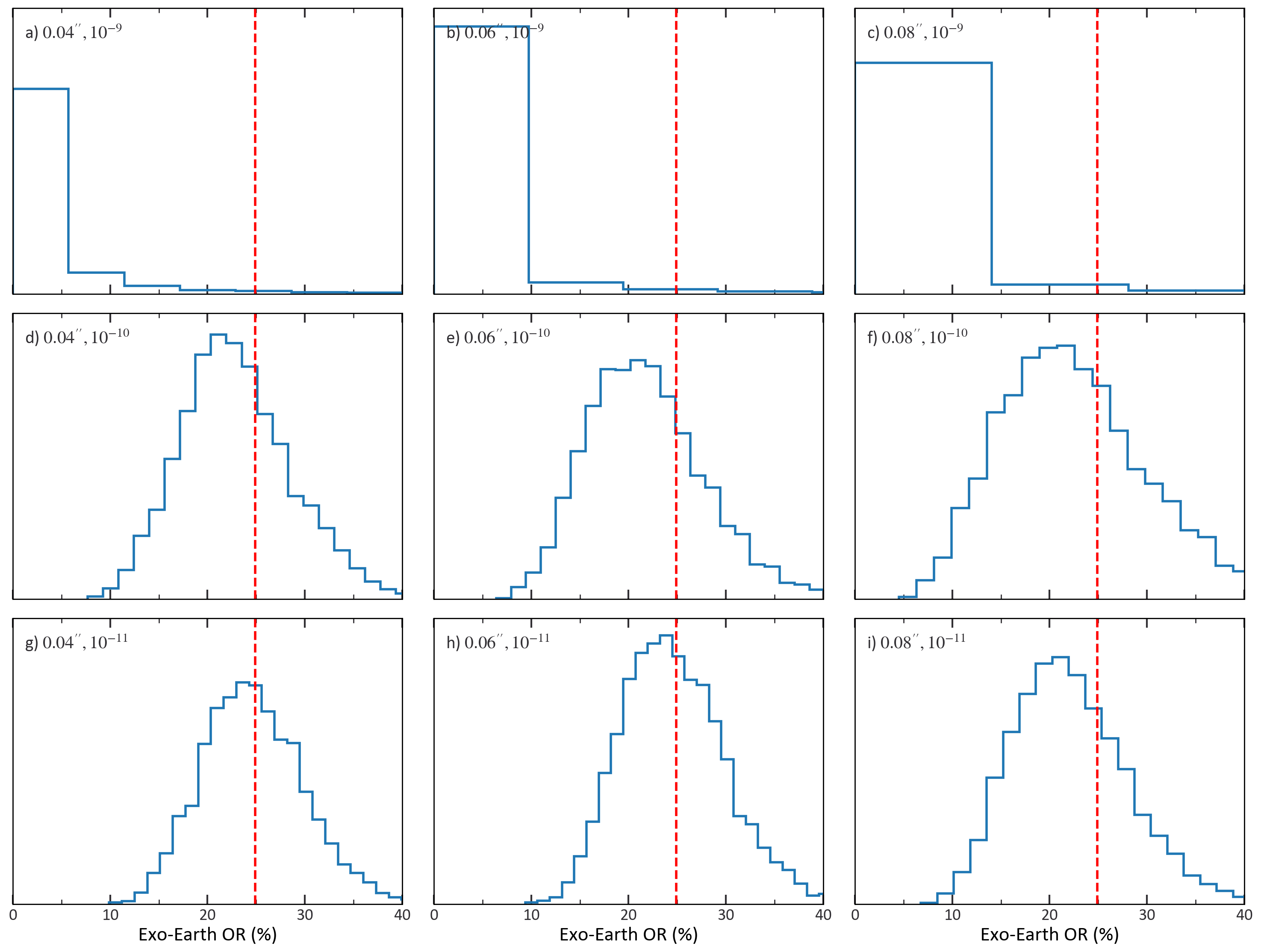}
    \caption{One-dimensional posteriors for the exo-Earth occurrence rate across nine HWO architectures. Rows correspond to contrast floors of $10^{-9}$, $10^{-10}$, and $10^{-11}$ from top to bottom, while columns correspond to IWAs of $0.04''$, $0.06''$, and $0.08''$ from left to right. In every panel, the exo-Earth OR ($\eta_\oplus$) denotes the occurrence rate of planets with $R_P\in(0.8, 1.4)\,R_\oplus$ whose entire orbits lie within the HZ of a 1$M_\odot$, 1$L_\odot$ star. The red dashed line marks the reference exo-Earth occurrence rate derived from the SAG13 population. The $10^{-9}$ architectures detect only 3, 3, and 0 exo-Earths respectively, producing weakly constrained and prior-dominated posteriors. Architectures with contrast floors of $10^{-10}$ or $10^{-11}$ recover the injected occurrence rate, with posterior widths that primarily reflect the number of detected exo-Earths. For consistency among panels, the displayed range is restricted to $0-40\%$; portions of the poorly constrained $10^{-9}$ posteriors extend beyond this interval.}
    \label{fig:ExoEarth_3x3}
\end{figure*}

Cells that do not satisfy both conditions are assigned a completeness of zero, corresponding to the same radius and HZ-membership definition of an exo-Earth used in the observing strategy. The resulting map therefore describes the probability that a planet belonging to the adopted exo-Earth definition would be detected by the realized observing sequence. Because the same radius and HZ-membership are applied to both the completeness map and the detected planet catalog, the completeness correction corresponds directly to the population fitted in the demographic analysis.

Figure \ref{fig:Exo-Earth Tongue Plot} illustrates how the exo-Earth restriction
changes the fiducial completeness map in Figure \ref{fig:tongue_plot_fiducial}.  In contrast to the completeness map for the full small planet population, sensitivity is limited to exo-Earth radii and is additionally bounded by the requirement that the entire orbit remain within the HZ of the host star. The location of this region varies among targets because the HZ depends on stellar luminosity. The figure therefore summarizes the sensitivity of this exo-Earth-centric observing program marginalized across all target stars, while the underlying star-dependent completeness map retains the star-specific HZ information in the demographic fit.

\subsubsection{Exo-Earth Occurrence Rate Posteriors}
Having constructed a selection function with the same boundaries as the exo-Earth catalog, we fit the occurrence rate model using the posterior-marginalized likelihood described in Section \ref{Sec: OR Fitting}. The differences from the full-population analysis are limited to the realized exo-Earth-centric visit schedule, the restricted completeness domain, and the exclusion of detections outside the exo-Earth population.

Figure \ref{fig:Exo-Earth Corner Plot} shows that restricting the analysis to exo-Earths substantially reduces the information available about the properties of the underlying population. We recover $\alpha=-1.09^{+1.54}_{-1.45}$, $\beta=-1.36^{+0.79}_{-0.66}$, $\gamma=-0.20^{+1.99}_{-2.36}$, $e_\alpha=3.78^{+2.71}_{-1.57}$, $e_\beta=41.92^{+30.94}_{-19.25}$ and $\eta_\oplus=21.25^{+6.62}_{-5.30}\%$. Relative to the full-population fit, the 68\% credible intervals on the radius and period indices are approximately eight times wider, while those on the stellar mass index and eccentricity parameters are approximately three times wider. This loss of precision is expected. The exo-Earth radius interval spans only $0.8-1.4\,R_\oplus$, fully HZ orbits occupy a comparatively narrow and star-dependent period range, and the fit contains only the detected exo-Earth sample rather than the much larger catalog of small planets.

Although the individual population shape parameters are only weakly constrained, the integrated exo-Earth occurrence rate remains comparatively well determined. This follows from the role of the normalization in the occurrence rate model (Equation \ref{Eqn: OR Model}). Even when multiple combinations of the radius, period, stellar mass, and eccentricity parameters provide similar descriptions of the detected sample, the occurrence rate is directly constrained by the observed number of planets. Poisson counting gives an approximate fractional uncertainty of $\sigma_{\eta_\oplus}/\eta_\oplus\simeq 1/\sqrt{N_{\rm det}}$.

For the 17 exo-Earths detected by this exo-Earth centric observing program, $1/\sqrt{N_{\rm det}}\simeq24.3\%$, comparable to the approximately 28\% relative uncertainty recovered from the posteriors of the exo-Earth-centric fit. The posterior width is therefore consistent with a measurement whose precision is primarily set by the number of detected exo-Earths, together with a smaller contribution from uncertainty in the population shape and completeness correction. By comparison, the approximately 10\% relative uncertainty obtained from the full-population fit reflects the additional information supplied by planets spanning a much wider range of radii and periods.

\subsubsection{Dependence on Instrument Architecture}
We finally repeat the exo-Earth-centric demographic analysis for the nine combinations of IWA and contrast floor introduced in Section \ref{Sec: Instrument Architecture}. For each architecture, we generate its corresponding exo-Earth-centric observing sequence, calculate completeness using the realized visits to every target, and fit the detected exo-Earth population using the same posterior-marginalized likelihood applied to the fiducial architecture. Figure \ref{fig:ExoEarth_3x3} shows the resulting one-dimensional posteriors for $\eta_\oplus$ around a Sun-like star. 

The strongest transition in the recovery of $\eta_\oplus$ occurs between contrast floors of $10^{-9}$ and $10^{-10}$. At $10^{-9}$, the three architectures detect only 3, 3, and 0 exo-Earths as the IWA increases from $0.04''$ to $0.08''$. These samples are insufficient to measure $\eta_\oplus$: the resulting posteriors are broad and dominated by the adopted prior. This behavior is consistent with the loss of exo-Earth sensitivity already seen in the architecture-dependent yields of Section \ref{Sec: Instrument Architecture}.

At contrast floors of $10^{-10}$ and $10^{-11}$, all six architectures recover an exo-Earth occurrence rate consistent with the injected value. For the $10^{-10}$ architectures, the posterior medians range from approximately 21.25\% to 22.57\%, with 68\% uncertainties of approximately $5-7\%$. The $10^{-11}$ architectures provide similar medians and uncertainties of approximately $5-6\%$. The comparatively modest improvement from $10^{-10}$ to $10^{-11}$ reflects the counting-limited nature of the measurement: once most accessible exo-Earths are detected, deeper contrast adds only a small number of planets to the demographic sample.

IWA has a secondary but measurable effect at fixed contrast. At $10^{-10}$, increasing the IWA from $0.04''$ to $0.08''$ reduces the number of detected exo-Earths from 20 to 9 and broadens the $\eta_\oplus$ posterior. At $10^{-11}$, the corresponding number decreases from \added{24 to 16}. Thus, contrast determines whether an architecture obtains a statistically useful exo-Earth sample at all, while IWA primarily controls the precision once sufficient contrast has been achieved. This reproduces the architectural trend inferred from the broader planet population, but shows that an exo-Earth-centric occurrence rate measurement remains limited by the small number of exo-Earth detections even for the more capable architectures.

\begin{figure*}[htbp]
  \centering
  \begin{subfigure}[b]{\textwidth}
  \centering
    \includegraphics[width=0.7\textwidth]{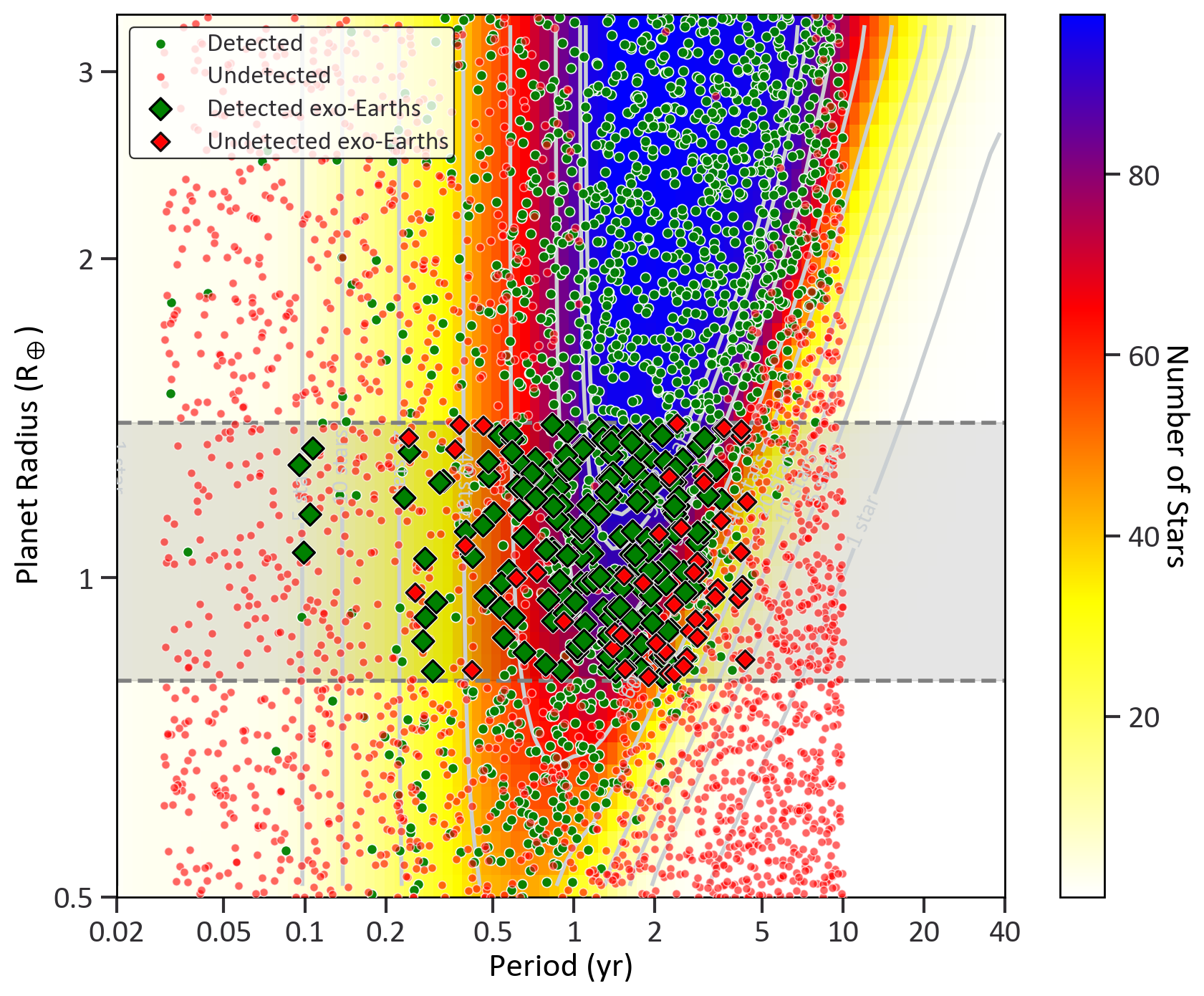}
    \phantomcaption
    \label{fig:ScaledOR_tplot}
  \end{subfigure}
  \hfill
  \begin{subfigure}[b]{\textwidth}
    \includegraphics[width=\textwidth]{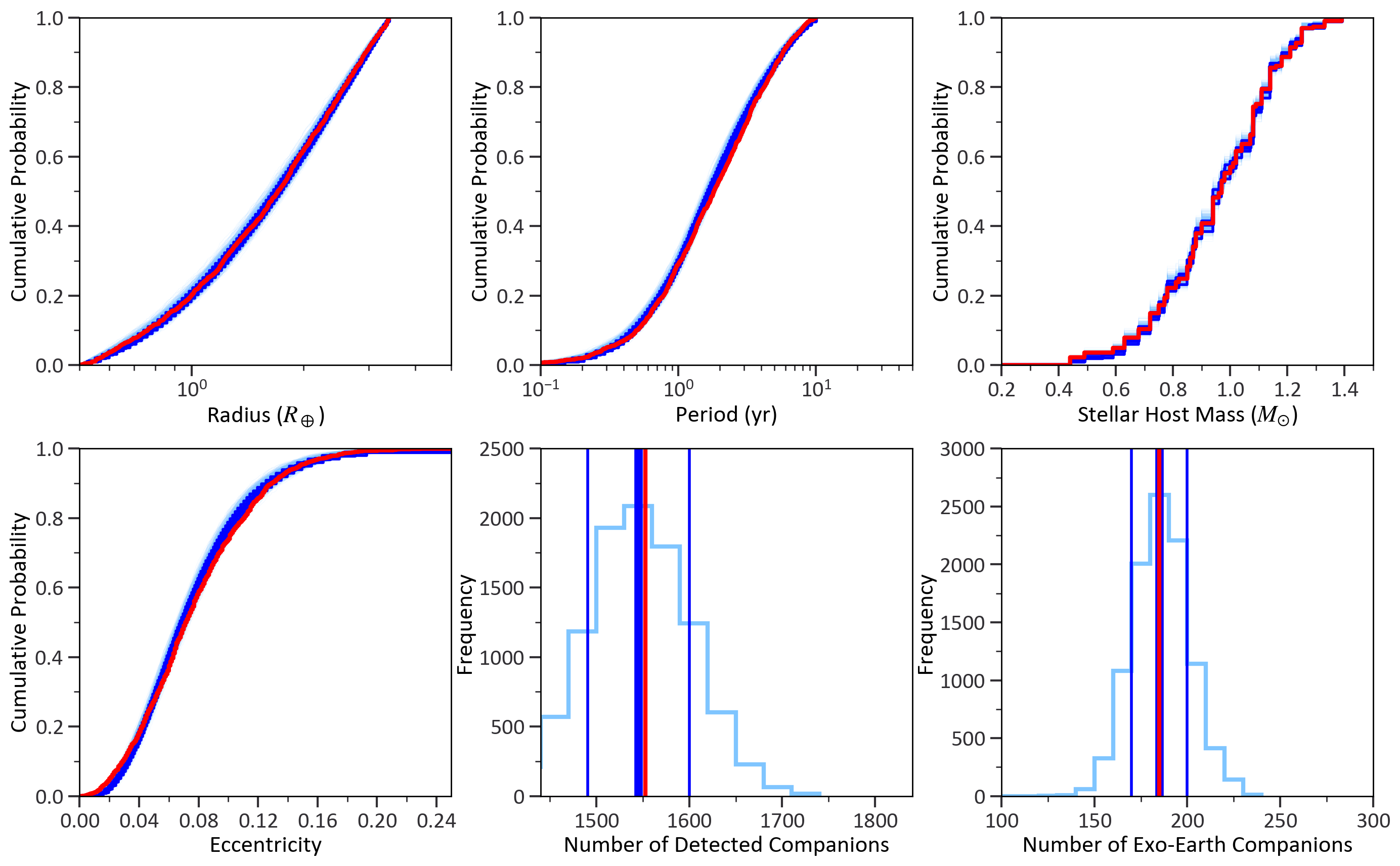}
    \phantomcaption
    \label{fig:ScaledOR_CumDist}
  \end{subfigure}
  \caption{Detection completeness and posterior validation under artificially high planet occurrence rates. Top: Radius-period completeness map for the fiducial HWO configuration (IWA = $0.06''$, contrast = $10^{-10}$), with detected planets shown in green and undetected planets in red. Despite inflating the SAG13 population by a factor of 10, more than 50\% of planets remain undetected, underscoring the persistent role of completeness. Bottom: Cumulative distributions of detected planets (red) compared to 10,000 mock surveys drawn from the model posteriors (blue). The nearly perfect overlap between the model predictions and observed detections confirms that the inference pipeline reproduces the true population under ideal, high-yield conditions.}
  \label{fig:Scaled_OR}
\end{figure*}

\subsection{Testing Model Assumptions}
Thus far, our analysis has assumed that the parametric occurrence rate model adopted in Section \ref{sec: Demographics Model} - power laws in radius and period with a Beta distribution in eccentricity - perfectly matches the true underlying population. This was a deliberate choice to isolate the effects of observational biases and test whether HWO can recover the input demographics when the functional form is correct. However, in real surveys the underlying distribution is not known a priori, and a clean posterior distribution does not itself guarantee that the model is appropriate. It is therefore essential to test how sensitive the demographic inference is to both statistical noise and potential model misspecification.

We design two complementary stress tests. First, we eliminate statistical noise by artificially inflating the planet population, creating a high-density realization in which the true demographic parameters should be recovered essentially exactly if the assumed model form is correct. This unphysical model, where the SAG13 occurrence rate was scaled by 10 giving $\sim38$ planets per star, provides a controlled check that the inference framework itself is unbiased under ideal conditions. Second, we deliberately fit a different, but still physically reasonable, occurrence rate model: power laws in planet mass and semi-major axis rather than radius and period. Since the simulated SAG13 population is defined in radius-period space, this choice is incorrect for our simulations. By examining how such a reasonable but mismatched assumption propagates into the inferred distributions, we demonstrate how model inadequacies can be diagnosed with our analysis framework. Together, these experiments highlight both the strengths and limitations of the HWO inference framework, and provide guidance for how future analyses can validate their occurrence rate models against the data.

\subsubsection{Extreme Planet Densities}
To verify that our inference framework is unbiased when the assumed occurrence rate model matches reality, we construct an extreme test case in which statistical noise is minimized. Specifically, we scale the SAG13 occurrence rates upward by a factor of 10, generating a population of 3730 planets around the 98 stars in the target sample. We then simulate observations of this dense population using the fiducial HWO configuration (IWA = $0.06''$, contrast floor = $10^{-10}$, see Section \ref{Sec: Fiducial Config}). Since the population is drawn from the same underlying model, just with many more planets, only $\sim42\%$ of the simulated planets are detected, similar to Section \ref{Sec: Fiducial Config}. The detected and undetected planets are overlaid on our fiducial completeness map in Figure \ref{fig:ScaledOR_tplot}.

Figure \ref{fig:ScaledOR_CumDist} compares the cumulative distributions of the detected planets (red) against 10,000 synthetic detected populations generated by drawing parameters from the posterior distribution of the fitted occurrence rate model (blue). For all quantities - planet radius, orbital period, stellar mass, and eccentricity - the observed distributions align precisely with the posterior predictive medians, with the number of total and HZ detections also matching within $1\sigma$. This agreement demonstrates that when the assumed functional form is correct, the inference framework accurately recovers the underlying population despite severe incompleteness in the raw detections.

In summary, this extreme-density test confirms that the analysis pipeline itself introduces no bias: given sufficient yield and a correctly specified occurrence rate model, the recovered posteriors converge on the true SAG13 inputs within statistical uncertainties.

\subsubsection{Alternative Functional Forms} \label{sec: Model Mismatch}

To test the impact of model misspecification, we deliberately fit an occurrence rate model in planet mass and semi-major axis, rather than in radius and period as used to generate the SAG13 population. The functional form is otherwise identical:
\begin{equation} \label{Eqn: Mismatched OR Model}
\frac{d^3N}{dM_P\,da\,de} = f\,C\,M_P^{\alpha}\,a^{\beta}\,\mathrm{Beta}(e;\alpha_e,\beta_e)\,\left(\frac{M_\star}{M_\odot}\right)^{\gamma}
\end{equation}
This test uses the same planet catalog generated in Section \ref{Sec: Planet Gen}.

For this test, the completeness map for each star is defined in $M_P\times a\times e$ space, instead of $R_P\times P\times e$ cells as described in Section \ref{Sec: Completeness Map}. But as defined in Section \ref{Sec: Completeness Map}, the completeness map is dependent on the contrast ratio, which is a function of planet radius (Equation \ref{Eqn : Contrast}). To compute the contrast ratio of the injected planets in the completeness map, all planet masses are converted to radius using the probabilistic \texttt{Forecaster} model \citep{Chen2017-Forecaster}. Using this completeness map and the planet catalog, the demographics analysis proceeds similarly to Section \ref{Sec: Demographics}.

\begin{figure*}[htbp]
    \centering
    \includegraphics[width=\textwidth]{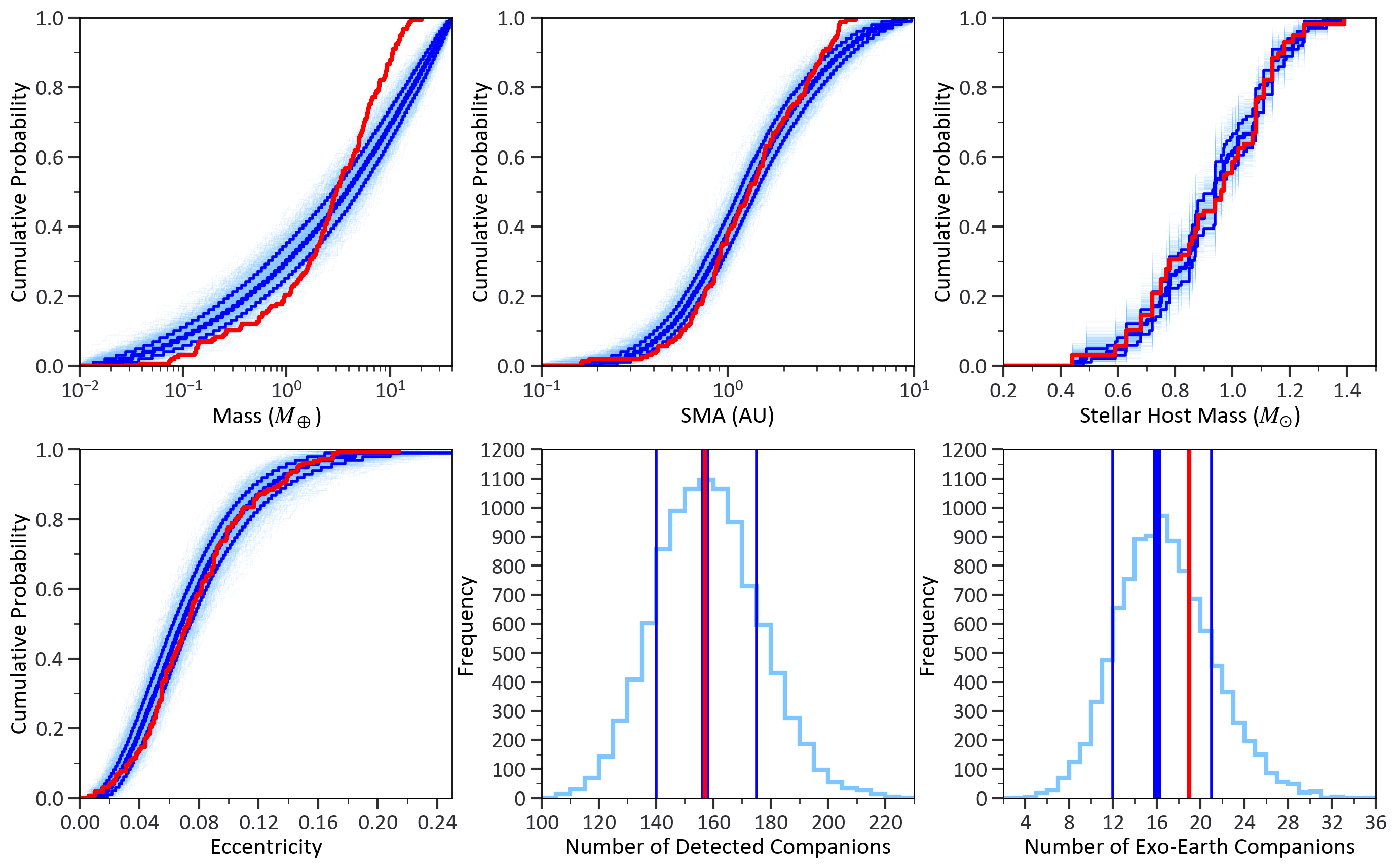}
    \caption{Posterior predictive check when fitting an occurrence rate model in mass and semi-major axis rather than in radius and period. Red curves show the observed detections; blue curves show the median and 16-84th percentile ranges from 10,000 mock surveys drawn from the posterior. While the semi-major axis distribution remains broadly consistent, the mass distribution deviates beyond the $1\sigma$ band, illustrating how an apparently reasonable but incorrect functional form can bias demographic inferences.}
    \label{fig:ModelMismatch}
\end{figure*}

Figure \ref{fig:ModelMismatch} compares the resulting mock surveys (blue) to the actual detections (red), now showing cumulative distributions in planet mass and semi-major axis rather than radius and period. The mass-SMA model reproduces the observed distribution in semi-major axis reasonably well, but systematic discrepancies appear in the mass distribution, which deviates beyond the $1\sigma$ posterior band. 

The source of these discrepancies is twofold. First, from Kepler's Third Law, a power law in period is a power law in semi-major axis only if stellar masses are constant. Our target stars largely span $0.8-1.2\,M_\odot$, so the mapping from $P$ to $a$ is not exact. This small but real spread introduces subtle biases when fitting in $a$ rather than $P$. Second, and more importantly, a power law in radius does not translate directly to a power law in mass. The \texttt{Forecaster} relation is probabilistic and piecewise, so radius and mass are not related by a simple monotonic scaling. As a result, fitting in mass space introduces a more pronounced mismatch, which manifests as bias in the recovered mass distribution.

Although power laws in mass and semi-major axis are physically well motivated, this experiment shows that mismatched functional forms can yield posteriors that look clean yet subtly diverge from the true population. In practice, this means that when the assumptions in the occurrence rate model are even slightly wrong, systematic biases emerge in the recovered distributions. This test demonstrates that in such cases, our posterior predictive test can reveal mismatches in the underlying occurrence rate models from the ground truth, provided the survey yield is sufficient, such as when $\sim100-200$ exoplanets are detected as in our fiducial HWO case.

\section{Discussion}
\subsection{Cadence Strategies In Context}
Spectral classification of exo-Earths through HWO observations will naturally follow a three-step sequence: candidate planets must first be detected, follow-up imaging must determine whether their orbits are consistent with the HZ, and only then can limited spectroscopic characterization time be allocated efficiently. Completeness and yield-optimization frameworks primarily address the first of these steps by estimating and subsequently maximizing the number of detectable exo-Earth candidates for a given architecture and observing program \citep[e.g.,][]{Brown2005-CompletenessBasedYield, Brown2010-CompletenessBasedYield, Savransky2010, Stark2014-AYO, Stark2015-ApertureSizeDIMission, Savransky2016-exosims1, Stark2019-ExoEarthYield}. Recent reflected-light retrieval and characterization studies have instead focused on the downstream problem of selecting wavelength coverage, sequencing spectral observations, and interpreting atmospheric constraints once a planet has been identified as a high-priority target \citep[e.g.][]{Feng2018-AtmosphericRetrieval, Damiano2022-ReflectedLightSpectra, Damiano2023-ReflectedLightSpectra, Young2024-DecisionTree}. \citet{Young2024-DecisionTree}, for example, developed a decision-tree sequence of spectral bandpasses for exo-Earth characterization after a target is ready for atmospheric follow-up. The cadence problem studied here lies between these regimes: after an initial direct imaging detection, we ask how the timing of subsequent astrometric observations affects the speed and reliability with which a candidate can be classified as residing fully in the HZ of its host star.

A complementary line of work has focused on how many successful imaging detections are needed to constrain orbits and assess HZ membership after a candidate has been found. Using simulated observations of nearby Sun-like stars, \citet{Guimond2018-FalsePositives} showed that a planet detected at an Earth-like projected separation and contrast is often not an Earth analog. In their fiducial blind-search case, 77\% of detected Earth-twin candidates were false positives, implying that only about one quarter of such single image candidates were true Earth twins. These false positives were dominated by larger planets whose albedos and orbital phases allowed them to mimic Earth-like planet-star contrasts, with a mean candidate radius of 2.3\,$R_\oplus$. When sufficient orbital information was assumed to be available to predict the planet's position and observe it at a favorable phase, approximating a targeted or multi-epoch search, the false-positive rate decreased to 47\%. Thus, Guimond and Cowan demonstrated that a single projected separation and contrast measurement is generally insufficient to establish exo-Earth status, and that multi-epoch orbital information is needed to reduce this degeneracy. \citet{Guimond2019-ThreeEpochs} showed that a small number of well-spaced astrometric detections can strongly constrain the semi-major axis of a directly imaged HZ planet. Their simulations included Keplerian orbit fits with imperfect astrometry and IWA obscuration, and explored both Beta and uniform eccentricity distributions, but did not include a brightness-dependent contrast floor in the detectability calculation. Under these assumptions, the third successful astrometric detection marks the point at which the orbit becomes substantially constrained, with semi-major-axis uncertainties reaching the few to ten percent level. \citet{RomeroWolf2021-StarshadeRendezvous} reached a similar conclusion for a Roman starshade rendezvous mission: among HZ planets detected in at least three of four observing windows, the median fractional semi-major-axis uncertainty was $\sim3\%$ and HZ membership was correctly identified for most systems. Our results are consistent with this picture. In our simulations, exo-Earths with three or more successful detections are classified correctly in almost all cases at the 68\% confidence level.

Our results show using an information-aware scheduler can accelerate the number of attempted observational epochs required to reach the three successful detections under inner working angle and contrast floor constraints. For a fixed number of attempted observing epochs, the adaptive cadence moves exo-Earths across the HZ-classification threshold more rapidly than the uniform cadence, because the revisit times are selected to be both geometrically accessible and maximally informative for separating HZ-consistent from HZ-inconsistent orbital solutions. In calendar time, however, the advantage is more nuanced: the most favorable systems are classified within the first $\sim1-2$ yr by both cadence strategies, while the remaining population forms a long tail of systems with too few successful detections, poor orbital phase coverage, or limited windows of working-angle accessibility. The persistence of a long tail population motivates target-specific triage in future end-to-end schedulers, where cadence decisions can be combined with precursor information, contrast modeling, and the expected cost of subsequent spectroscopic characterization \citep[e.g.,][]{Kane2018-Eccentricity-MaximumAngSeparation, Morgan2021-EPRVYield, Spohn2026-HWOFieldofRegard}.

\subsection{Exo-Earth Yield Studies In Context}
Exo-Earth yield has long served as the central performance metric for future direct imaging mission studies. The LUVOIR \citep{LUVOIRFinalReport2020} and HabEx \citep{Gaudi2020} Final Reports both defined architectural success partly in terms of the number of Earth-sized planets expected to be detected in their host stars' HZs. These yield estimates were anchored to curated target lists, most recently formalized in the ExEP Mission Star List \citep{mamajek2024-starlist}, which identifies $\sim$100 Tier A/B stars prioritized for HWO. More expansive catalogs, such as the HPIC sample of \citet{Tuchow2024-HPICList}, have demonstrated that extending target lists beyond the ExEP selection can alter yield forecasts substantially. Together, these mission reports and catalogs established yield forecasting as the community’s benchmark for evaluating flagship architectures, framing exo-Earth counts as the primary yardstick of performance.

Yield simulation frameworks have established how instrument parameters, astrophysical assumptions, and scheduling heuristics map onto expected exo-Earth counts. \citet{Stark2014-AYO, Stark2016-Coronagraphs, Stark2019-ExoEarthYield} developed the ``ExoEarth Yield Landscape", showing how yield depends sensitively on contrast, IWA, mission lifetime, and exozodi assumptions. In parallel, \citet{Morgan2019-EXOSIMS} incorporated realistic constraints such as visibility windows and keepout zones into the EXOSIMS framework, enabling standardized Design Reference Missions (DRMs) for yield evaluation. Together, these studies provided the methodological toolkit that underpins most modern yield estimates. 

Beyond architectural choices, several studies have examined how precursor information and complementary observations can enhance exo-Earth yield. \citet{Morgan2021-EPRVYield} showed that extreme-precision radial velocity (EPRV) monitoring can raise HabEx and LUVOIR yields by $\sim$30\% and reduce the number of revisits needed to secure detections by pre-identifying promising systems. More generally, \citet{Li2025-RV-for-Orbital-Refinement} showed that the timing, temporal baseline, and orbital phase coverage of RV follow-up observations can substantially reduce orbital-period uncertainties for future direct-imaging targets. \citet{Plavchan2024-DIYield} developed an analytic framework that isolates how orbital priors, phase knowledge, and multiplicity affect yield scaling, demonstrating that precursor constraints can substantially improve efficiency even when instrumental parameters remain fixed. Similarly, \citet{Harada2025-SPORES} used long-baseline RV monitoring of HWO targets to highlight the role of precursor surveys in reducing false positives and optimizing target selection. Collectively, these works emphasize that precursor knowledge acts as a yield multiplier, but still frame performance solely by the number of detectable Earth analogs rather than the fidelity of their recovered orbits or the accuracy of demographic analysis.

A shift toward population-level information appears in the Bioverse framework of \citet{Bixel2021-BioverseFramework}, which evaluates whether future exoplanet surveys have sufficient statistical power to test hypotheses about terrestrial-planet populations. Our work addresses a complementary question for HWO: whether the detected planet catalog, after orbit recovery and completeness correction, can recover the injected occurrence rate distribution. Using our detected SAG13 small-planet population ($0.5-3.4\,R_\oplus$), we use the recovered orbital posteriors of all detected planets in our architecture-dependent surveys, propagate the architecture-dependent selection function into the occurrence rate analysis and find that architectures with contrast floors of deeper than $10^{-10}$ recover the injected SAG13 occurrence trends within statistical uncertainty. In this sense, our results complement traditional yield calculations: contrast, IWA, and scheduling determine not only how many exo-Earth candidates are detected, but also whether those detections form a catalog with enough orbital and completeness information to support population-level inference.

\subsection{Implications for Mission Design}
Our results reinforce the central role of coronagraphic sensitivity in setting the accessible planet population for HWO. Across the demographic architecture grid, contrast is the dominant driver of both the number of detected planets and the fidelity of the recovered occurrence rate distribution, while IWA plays a secondary but sometimes decisive role for systems whose HZs lie close to the IWA boundary. Architectures with contrast floors of deeper than $10^{-10}$ recover the injected SAG13 occurrence trends within statistical uncertainty, whereas shallower contrast floors progressively truncate the accessible small-planet population. The sensitivity test with an approximate noise model supports the same qualitative conclusion: finite exposure time budgets reduce the number of detected planets relative to the baseline working angle and contrast floor catalog, but the reductions are modest for $12-24$ hr integrations and do not change the basic interpretation that the contrast floor plays the largest role in setting the accessible small-planet catalog for an architecture, assuming small planets follow SAG13 trends.

Once a planet has entered the detected sample, the limiting question is then whether the available follow-up detections provide enough orbital information to classify its HZ status. Our adaptive cadence improves this post-detection classification efficiency by selecting revisit times that are both geometrically accessible and informative for separating HZ-consistent from HZ-inconsistent orbital solutions. In our controlled experiment, the cadence choice produces the largest gains during the early-to-intermediate follow-up sequence, where favorable systems can be moved across the HZ-classification threshold, and planets can be moved out of consideration for spectral characterization by classifying them as HZ-inconsistent in fewer attempted observing epochs than under a uniform cadence. Though the choice of cadence should not be interpreted as a substitute for raw sensitivity, it shows how maximizing information gain per epoch in a multi-epoch sequence can accelerate HZ classification.

These results point toward a natural next step for HWO mission simulations of combining architecture, cadence, and target triage into a single end-to-end framework. The adaptive metric used here intentionally isolates the orbit-classification problem by using the posterior geometry of the detected planet and the working angle accessibility term $p_{\rm geom}$. A mission-ready scheduler would also need to include exposure-time calculations, keepout constraints, target competition, finite mission time, and the expected cost of subsequent spectroscopic characterization \citep[e.g.,][]{Morgan2021-EPRVYield, Harada2025-SPORES, Spohn2026-HWOFieldofRegard}. Precursor information from radial velocities, astrometry, and exozodi surveys can enter this framework by identifying targets that are dynamically unfavorable, photometrically expensive, or especially promising for follow-up. In this sense, the main design implication for the HWO science return will depend on coupling instrumental access, revisit cadence, and prior information so that detected planets can be efficiently transformed into candidates for spectral analysis and demographic analysis.

\section{Conclusions}
We simulated a Habitable Worlds Observatory (HWO)-like direct-imaging survey of the ExEP Tier A/B target list to ask two coupled questions: (1) How do instrument architecture and observing cadence jointly control the rate at which habitable-zone (HZ) planets are securely classified? (2) How does the choice of inner working angle (IWA) and contrast floor affect the quality of the demographic inference? 

We generated a SAG13-based small-planet population ($0.5-3.4\,R_\oplus$, $0.03-10\,\mathrm{yr}$) around the ExEP targets, modeled detection with realistic working-angle and contrast limits, compared a uniform eight-epoch cadence to an adaptive ``detect-fit-schedule" cadence, and fit completeness-weighted occurrence models to the detected planets.

Across nine architectures, deeper contrast drives both yield and demographic fidelity. At $10^{-9}$, exo-Earth sensitivity collapses; at $\le 10^{-10}$ with IWA $\le 0.06''$, architectures detect $\geq18$ of 24 exo-Earths in our realization, with diminishing returns toward $10^{-11}$. Reducing IWA shifts the inner-access boundary and can improve demographic precision at poor contrast by pushing systems just outside the inner working angle into view, but cannot be a substitute for poor contrast.

Contrast and IWA therefore define the accessible planet population and set the mission yield. Once a candidate has been detected, however, the timing of follow-up observations determines how efficiently those detections become useful orbital classifications. In our fixed eight-epoch comparison, our adaptive scheduling reduces the number of follow-up visits required for high-confidence HZ classification relative to uniform spacing, in some cases by an amount comparable to the modest contrast-floor change tested here. Thus, cadence and hardware improvements act on different stages of the observing problem: sensitivity controls access to planets, while adaptive scheduling improves the efficiency with which accessible planets are classified.

Demographic recovery is robust once contrast thresholds are met. For contrasts $\le 10^{-10}$, completeness-weighted inference recovers the input SAG13 slopes in radius and period and the total occurrence rate within $1\sigma$. At $10^{-9}$, posteriors broaden and can bias findings unless IWA is also improved. Stress tests confirm the pipeline's behavior and validate the choice of occurrence rate models: (i) at artificially high planet densities, posteriors converge to the injected values and posterior-predictive surveys reproduce the detections; (ii) fitting a reasonable but incorrect functional form (mass-semi-major axis rather than radius-period) produces detectable, systematic deviations in posterior-predictive distributions, diagnosing model misspecification.

In summary, contrast and cadence are complementary levers: contrast sets overall access to Earth analogs, while an adaptive cadence converts detections into rapid, high-confidence classifications and orbits precise enough for demographics. Under the adopted population and observing assumptions, architectures with sufficiently deep contrast ($\leq 10^{-10}$) provide substantial exo-Earth samples and recover the principal small-planet occurrence trends within statistical uncertainties.

\section*{Data and Code Availability}
The data products generated for this study and the scripts to generate all the figures in this work are archived in Zenodo:\dataset[10.5281/zenodo.23992856] {https://zenodo.org/records/23992856}. The live development version of the repository is available at \url{https://github.com/aa038/Abbas-2026}. 

\begin{acknowledgements}
We thank Kieran Gilmore for early work on orbit recovery that led to the development of this method. This material is based upon work supported by the National Science Foundation under Grant No. 2510959.
\end{acknowledgements}

\newpage
\appendix
\section{Adaptive Cadence - Mathematical Framework} \label{App: Adaptive Cadence}
\paragraph{Orbital posteriors}
By fitting all available astrometric data for a planet, we define $N$ posterior samples of the six Keplerian parameters $\{\theta_i\}_{i=1}^N = \{a_i,e_i,i_i,\omega_i,\Omega_i,\tau_i\}$.

\paragraph{Orbit propagation}
We propagate each orbit forward for a series of future times $t$ to obtain the predicted on-sky separation $\rho_i(t)$ and position angle $\phi_i(t)$.

Working in Cartesian coordinates:
\begin{equation}
    x_i(t) \;=\; \rho_i(t)\cos\phi_i(t), \qquad
    y_i(t) \;=\; \rho_i(t)\sin\phi_i(t)
\end{equation}

\paragraph{Detectability fraction}
We then compute the detectability of a planet on each of the $N$ orbits as a function of $t$. We only consider the working angles for detectability, since this allows us to avoid any assumptions of the planet radius or albedo used to compute contrast. Assuming (IWA, OWA) = $(0.06'', 1'')$, a sample is ``detectable'' at epoch $t$ if:
\begin{equation}
    0.06'' \le \rho_i(t) \le 1''
\end{equation}

This results in a binary detectability array $\mathcal{D}(t)$ for each of the $N$ orbits. The average geometric observability of the planet as a function of $t$, $p(t)$, can then be approximated as:
\begin{equation}
    p_{\rm geom}(t) \;=\; \frac{1}{N}\sum_{i=1}^N \mathcal{D}(t)
\end{equation}

\paragraph{Posterior classification}
For a given star, let the HZ edges be $(HZ_{\rm in}, HZ_{\rm out})$ in au. An orbit is labeled ``HZ'' if its periastron $q$ and apastron $Q$ both lie within the HZ,
\begin{equation}
q_i = a_i(1-e_i),\qquad Q_i = a_i(1+e_i), \qquad
\text{HZ if } \; q_i \ge HZ_{\rm in} \;\land\; Q_i \le HZ_{\rm out}.
\end{equation}
Doing this allows us to split the $N$ total posterior samples into two separate sets $\mathcal{H}=\{i:\text{HZ}\}$ and $\mathcal{N}=\{i:\text{not HZ}\}$.

\paragraph{Objective for unclassified planets} 
If both classes are present ($|\mathcal{H}|>0$ and $|\mathcal{N}|>0$), we compute the centroids for both classes as $\mu_\mathcal{H}$ and $\mu_\mathcal{N}$. Then, we define their sky-separation weighted by the spread in each class as:
\begin{equation} \label{eqn: AC Not classified}
    \mathrm{\Delta}(t) \;=\;
\frac{\big\|\mu_{\mathcal{H}}(t)-\mu_{\mathcal{N}}(t)\big\|}{\sqrt{\,\sigma_{\mathcal{H}}^2(t)+\sigma_{\mathcal{N}}^2(t)}}
\end{equation}

where $\big\|\mu_{\mathcal{H}}(t)-\mu_{\mathcal{N}}(t)\big\| = \sqrt{\left(\bar{x}_{\mathcal H}(t) - \bar{x}_{\mathcal N}(t)\right)^2 + \left(\bar{y}_{\mathcal H}(t) - \bar{y}_{\mathcal N}(t)\right)^2}$ and $\sigma_{\mathcal C}^2(t) = \sigma_{x_{\mathcal C}}^2(t) + \sigma_{y_{\mathcal C}}^2(t)$ for a class $\mathcal C \in \{\mathcal H,\mathcal N\}$. The objective is then to maximize:
\begin{equation}
J(t) \;=\; \Delta(t)\;\times\; p_{\rm geom}(t).
\end{equation}

\begin{figure*}[htbp]
    \centering
    \includegraphics[width=\textwidth]{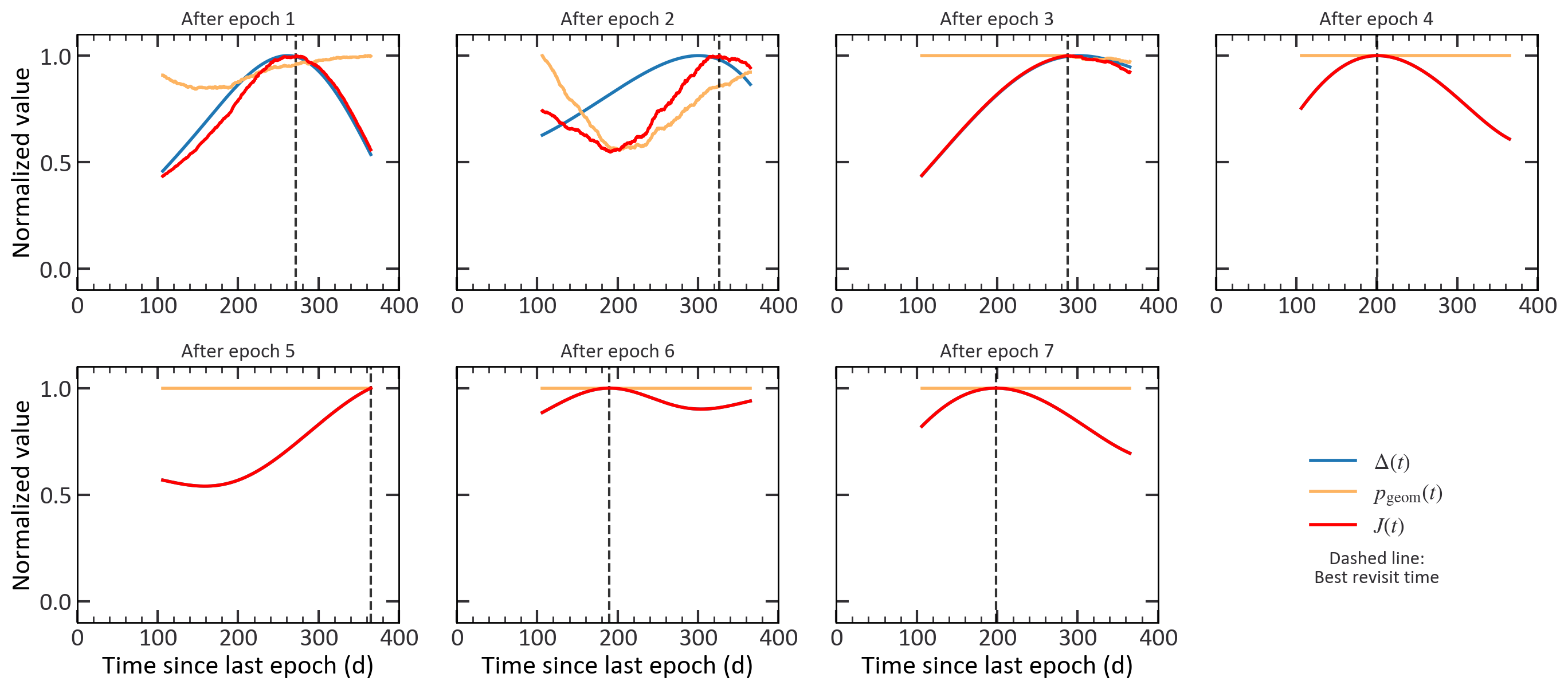}
    \caption{Adaptive scheduling metrics for the second illustrative system from Section \ref{sec:Illustrative Cadence Cases}. Each panel shows the candidate revisit times considered after the corresponding completed epoch, with a minimum and maximum wait time of $0.25\,P_{HZ}-1\,yr$ between epochs (following the definition of $P_{HZ}$ in Equation \ref{eqn:HZscaling}). The blue curve shows the sky-separation weighted by the orbital spread of the HZ and non-HZ orbital class $\Delta(t)$ before HZ classification, or the internal spread of the non-HZ orbits after the non-HZ classification in epoch 2. The gray curve shows the geometric observability fraction $p_{\rm geom}(t)$, and the red curve shows their product $J(t)$, all normalized for display. The vertical dashed line denotes the best revisit time, corresponding to the maximum $J(t)$.}
    \label{fig:AC Diagnostics}
\end{figure*}

\paragraph{Objective for classified planets}
Once the posterior is confidently classified as being in a single class (95\% HZ or 0\% HZ), we always
maximize internal spread to tighten orbital constraints:
\begin{equation} \label{eqn: AC Classified}
J(t) \;=\; \sqrt{\sigma_{x_\mathcal{C}}^2(t) + \sigma_{y_\mathcal{C}}^2(t)}\;\times\; p_{\rm geom}(t),
\qquad
\mathcal{C}=\text{the (only) remaining posterior class.}
\end{equation}

\paragraph{Minimum detectability for epoch selection}
We select the next epoch as
\begin{equation} \label{eqn: Adaptive scheduling}
t^\star \;=\;
\arg\max_{t^\star\in t}
J(t)
\quad\text{such that}\quad
p_{\rm geom}(t^\star)\;\ge\;p_{\min},
\end{equation}
If no candidate satisfies the constraint, we choose $t^\star$ such that $J(t)$ is maximized ignoring the detectability constraint.

\paragraph{Illustrative diagnostic}

Figure \ref{fig:AC Diagnostics} illustrates the behavior of the adaptive scheduling metrics as a function of revisit time for the second illustrative system discussed in Section \ref{sec:Illustrative Cadence Cases}. Each panel shows the evolution of $p_{\rm geom}(t)$, $\Delta(t)$, and $J(t)$ as a function of elapsed time in days after the previous epoch. Before the planet is fully classified, the scheduler tries to maximize the sky separation of the HZ/non-HZ classes weighted by their internal spread, corresponding to Equation \ref{eqn: AC Not classified}. Once the posterior has collapsed into a single class, the scheduler instead uses the internal sky-plane spread of that class, as defined in Equation \ref{eqn: AC Classified}, to continue improving the orbital constraints. For this example, the non-HZ classification occurs in epoch 2, as shown in Figure \ref{fig:orbit_fit_long_period}. In either case, the selected revisit time is determined by the product of this information term with the geometric observability fraction, $p_{\rm geom}(t)$. The vertical dashed line marks the selected revisit epoch.

\section{Derivation and Validation of the Posterior-Marginalized Likelihood}
\label{Appendix: Marginalized Likelihood}

Section \ref{Sec: OR Fitting} accounts for orbital uncertainty by marginalizing each detected planet over the demographic cells supported by its period-eccentricity posterior. Here we derive this likelihood from the standard binned Poisson likelihood and show that it reduces to the ordinary Poisson result when every planet is known to occupy a single cell. We then verify this limiting behavior numerically using controlled orbital uncertainties.

Let $\boldsymbol{\Phi}$ denote the demographic parameters used in the model, and let $\lambda_j(\boldsymbol{\Phi})$ be the expected number of detected planets in a given demographic cell $j$ predicted by the model. If the observed number of planets in that cell is $k_j$, the standard binned Poisson likelihood is:
\begin{equation}
    \ln \mathcal{L}(\boldsymbol{\Phi}) = \sum_j k_j \ln\lambda_j(\boldsymbol{\Phi}) - \sum_j \lambda_j(\boldsymbol{\Phi}) - \sum_j \ln (k_j!)
\end{equation}
The factorial term depends on the observed catalog and adopted binning, but not on $\boldsymbol{\Phi}$, and can therefore be absorbed into an additive constant:
\begin{equation} 
    \ln \mathcal{L}(\boldsymbol{\Phi}) = \sum_j k_j \ln\lambda_j(\boldsymbol{\Phi}) - \sum_j \lambda_j(\boldsymbol{\Phi}) + \mathrm{const}
\end{equation}

Suppose that each detected planet $i$ occupies a known cell $z_i$. The first term can then be written as a sum over the $N_{\rm det}$ individual detections
\begin{equation}
    \sum_j k_j \ln\lambda_j(\boldsymbol{\Phi}) = \sum_{i=1}^{N_{\rm det}} \ln\lambda_{z_i}(\boldsymbol{\Phi})
\end{equation}
giving
\begin{equation} \label{Eqn: Poisson Likelihood}
    \ln \mathcal{L}(\boldsymbol{\Phi}) =\sum_{i=1}^{N_{\rm det}} \ln\lambda_{z_i}(\boldsymbol{\Phi}) - \sum_j \lambda_j(\boldsymbol{\Phi}) + \mathrm{const}
\end{equation}
When the period and eccentricity of planet $i$ are uncertain, its cell assignment $z_i$ is a latent variable. Let $y_i$ denote its astrometric data. Marginalizing over the possible cells gives the event-level contribution to the likelihood:
\begin{equation}
    \Lambda_i(\boldsymbol{\Phi})=\sum_j p(y_i\mid z_i=j)\lambda_j(\boldsymbol{\Phi})
\end{equation}
Therefore, the likelihood becomes
\begin{equation} \label{Eqn: Appendix_Likelihood_before_reweighting}
    \ln \mathcal{L}(\boldsymbol{\Phi}) =\sum_{i=1}^{N_{\rm det}}\ln\left[\sum_j p(y_i\mid z_i = j)\lambda_j(\boldsymbol{\Phi})\right] - \sum_j \lambda_j(\boldsymbol{\Phi}) + \mathrm{const}
\end{equation}
The orbit fit provides the posterior probability rather than a likelihood probability. Let: 
\begin{equation}
    q_{ij} = p(z_i = j\mid y_i,\boldsymbol{\pi})
\end{equation}
be the posterior probability that planet $i$ occupies cell $j$, where $\boldsymbol{\pi}$ denotes the period and eccentricity priors used in the orbit fit and $\pi_j = p(z_i=j\mid\boldsymbol{\pi})$ is its probability mass in cell
$j$. Bayes' theorem gives:
\begin{equation}
    q_{ij} = \frac{p(y_i\mid z_i=j)\pi_j}{p(y_i\mid\boldsymbol{\pi})}
\end{equation}
and therefore:
\begin{equation}
p(y_i\mid z_i=j) = \frac{q_{ij}}{\pi_j}p(y_i\mid\boldsymbol{\pi}).
\end{equation}
The evidence $p(y_i\mid\boldsymbol{\pi})$ does not depend on the demographic parameters and can be absorbed into the normalization. The substitution of this result into Equation \ref{Eqn: Appendix_Likelihood_before_reweighting} gives:
\begin{equation} \label{Eqn: Appendix_Marginalized_likelihood}
    \ln \mathcal{L}(\boldsymbol{\Phi}) =\sum_{i=1}^{N_{\rm det}}\ln\left[\sum_j \frac{q_{ij}}{\pi_j}\lambda_j(\boldsymbol{\Phi})\right] - \sum_j \lambda_j(\boldsymbol{\Phi}) + \mathrm{const}
\end{equation}

\begin{figure*}[htbp]
    \centering
    \includegraphics[width=\textwidth]{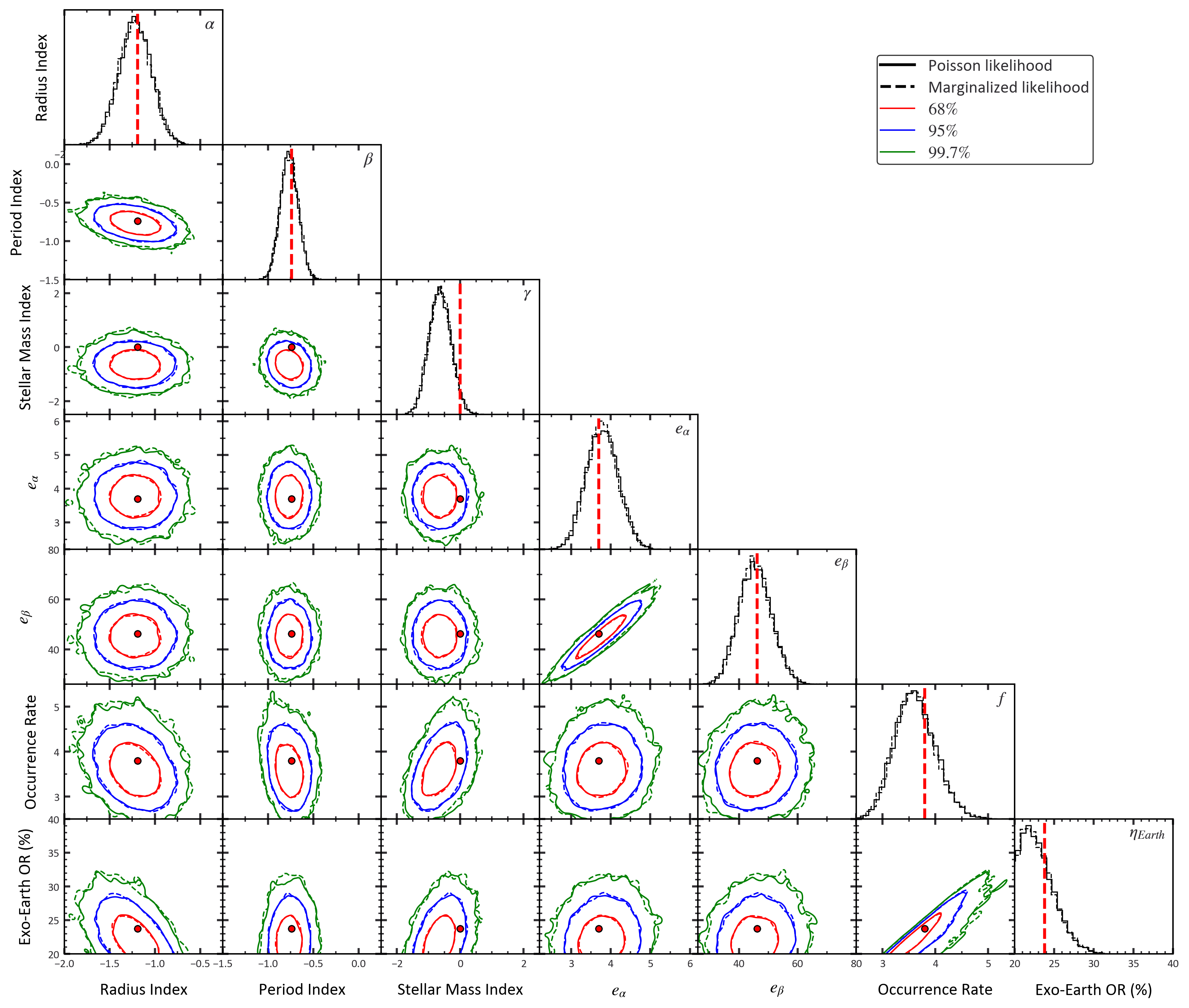}
    \caption{Numerical verification of the zero-uncertainty limit of the posterior-marginalized likelihood. Solid curves and contours show the posterior obtained with the ordinary binned Poisson likelihood, in which each planet is assigned to the cell containing its exact injected period and eccentricity. Dashed curves and contours show the posterior-marginalized calculation when each planet is represented by a zero-width posterior at the same values. Diagonal panels show the one-dimensional marginalized posteriors, while off-diagonal panels show the 68, 95, and 99.7\% joint credible regions. The close agreement verifies that the posterior-marginalized implementation recovers the ordinary Poisson likelihood in the zero-uncertainty limit. Red markers indicate the injected population parameters.}
    \label{fig:poisson_marginalized_comparison}
\end{figure*}

\paragraph{Limiting Case}
If planet $i$ is known to occupy cell $z_i$, then $q_{ij}=\delta_{jz_i}$ and Equation
\ref{Eqn: Appendix_Marginalized_likelihood} reduces to:
\begin{equation}
    \ln\mathcal{L}(\boldsymbol{\Phi}) = \sum_{i=1}^{N_{\rm det}}\ln\lambda_{z_i}(\boldsymbol{\Phi}) - \sum_j\lambda_j(\boldsymbol{\Phi}) - \sum_{i=1}^{N_{\rm det}}\ln\pi_{z_i} + \mathrm{const}
\end{equation}
The prior is independent of $\boldsymbol{\Phi}$ and can also be absorbed into the normalization. The marginalized likelihood therefore reduces exactly to the ordinary Poisson likelihood (Equation \ref{Eqn: Poisson Likelihood}) when all planets are confined to single cells.

We verify this limiting behavior numerically using the detected planet catalog and completeness map for the fiducial architecture. The targets were observed using a fixed cadence rather than the adaptive cadence for computational simplicity, since the numerical verification performed in this experiment is independent of the choice of cadence strategy. In the ordinary Poisson likelihood calculation, each detected planet is assigned to the demographic cell containing its injected period and eccentricity. In the posterior-marginalized likelihood calculation, we instead represent each planet by a zero-width posterior concentrated at the same values. Consequently, the corresponding cell probabilities satisfy $q_{ij}=\delta_{jz_i}$, exactly reproducing the limiting case derived above. The planet radii and host star masses, occurrence rate model, parameter priors, and sampling procedure are held fixed between the two calculations; only the numerical implementation of the likelihood
differs.

Figure \ref{fig:poisson_marginalized_comparison} compares the resulting posterior distributions. The one-dimensional marginalized distributions and joint credible regions from the two likelihoods are nearly indistinguishable. This agreement numerically verifies that the posterior-marginalized implementation recovers the ordinary binned Poisson likelihood when the planet properties are known exactly,
including the covariances among the model parameters. This test validates the zero-uncertainty limit of the implementation. The evolution of the posteriors in the finite uncertainty regime is examined below.

\begin{figure*}[htbp]
    \centering
    \includegraphics[width=\textwidth]{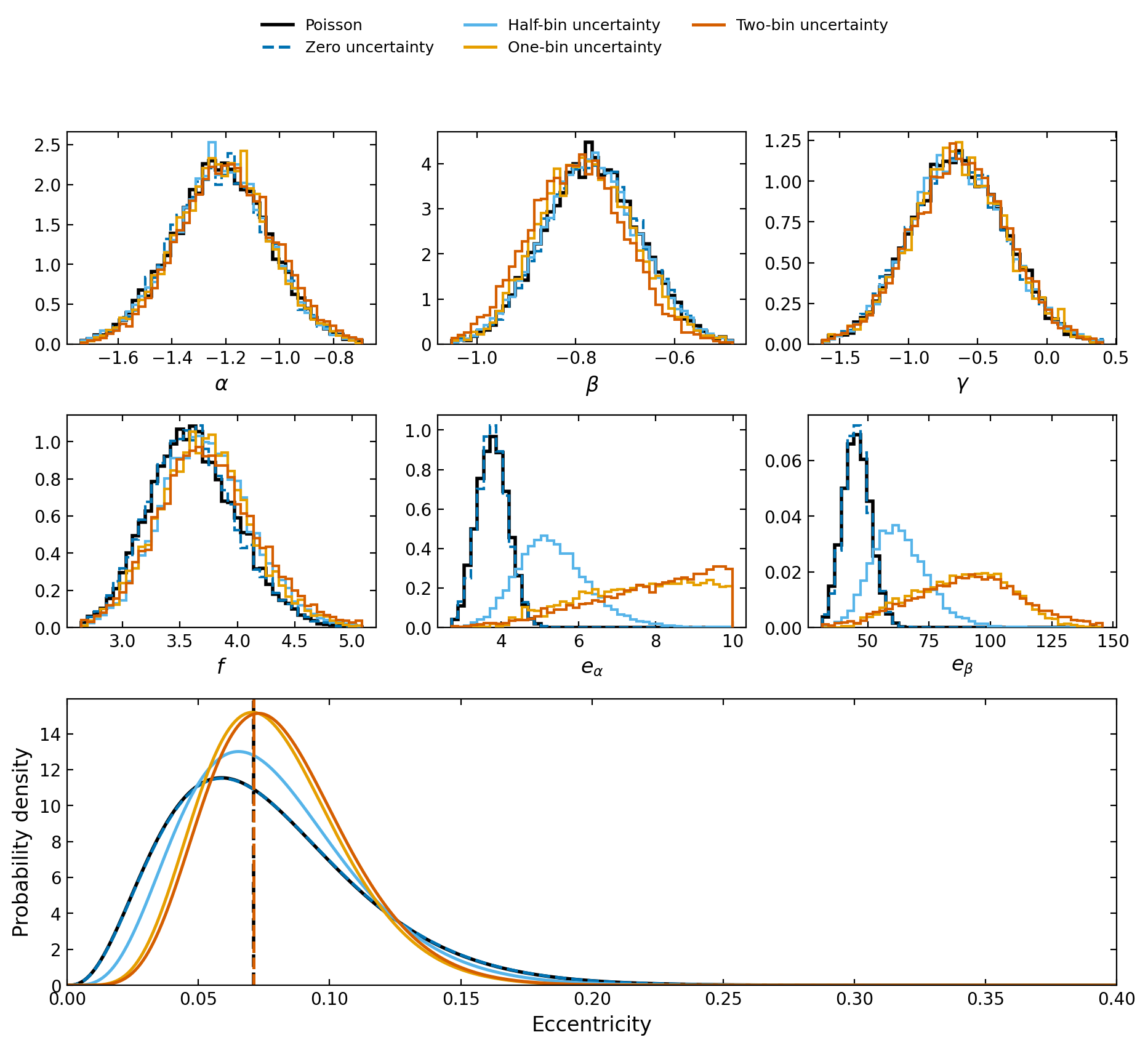}
    \caption{Validation and stress test of the posterior-marginalized occurrence rate likelihood. The upper six panels show the marginalized 1D posteriors for the six demographic parameters. The black curves show the ordinary Poisson analysis using the exact planet parameters, while the colored curves show the posterior-marginalized analysis for orbital uncertainties of zero, one half, one, and two local demographic cell widths. The zero-uncertainty marginalized posteriors closely overlap the ordinary Poisson posteriors, numerically validating the limiting behavior derived in Appendix \ref{Appendix: Marginalized Likelihood}. The lower panel shows the eccentricity distributions evaluated at the posterior median Beta-distribution parameters for each fit. The dashed lines show the median eccentricity of each distribution. This shows the apparently large changes in $e_\alpha$ and $e_\beta$ correspond to more modest changes in the implied eccentricity distribution, and almost no changes in the median eccentricity, because the two parameters are strongly correlated and jointly determine its shape.}
    \label{fig:marginalized_stress_test}
\end{figure*}

\paragraph{Finite-uncertainty stress test.}
We next test how the inferred population changes as the uncertainties in the individual planet properties are increased. For every detected planet, we construct artificial likelihood distributions in period and eccentricity with Gaussian widths equal to 0, 0.5, 1.01, or 2.01 times the width of the demographic cell containing the injected planet. For each nonzero uncertainty level, a mock measured location is first drawn about the injected value and likelihood samples are then drawn about
that measured location, subject to the bounds of the population model. Planet radius and host star mass are held fixed. These artificial likelihoods provide a controlled stress test of the inference framework and are not intended to reproduce the detailed shape of an individual orbit posterior.

The top panels of Figure \ref{fig:marginalized_stress_test} show the resulting one-dimensional posteriors. The demographic parameters governing planet radius, orbital period, stellar mass, and occurrence rate remain comparatively stable as the imposed uncertainties are increased. The largest changes occur in the two Beta shape parameters, $e_\alpha$ and $e_\beta$. These parameters are strongly correlated and should not be interpreted independently: increasing both parameters while preserving their ratio can produce a large displacement in $(e_\alpha,e_\beta)$ while leaving the eccentricity distribution nearly unchanged. Expressed instead through the Beta mean,$\mu_e=e_\alpha/(e_\alpha+e_\beta)$, and concentration, $\kappa_e=e_\alpha+e_\beta$, the inferred mean eccentricity changes only from approximately 0.077 to 0.080 across the full stress test. The principal change is therefore in the inferred concentration, or width, of the eccentricity distribution, as shown directly in the lower panel of Figure \ref{fig:marginalized_stress_test}.

Consequently, the displacement of the raw Beta shape parameters is not evidence of a bias introduced by the posterior-marginalized likelihood. It principally reflects the strong covariance and nonlinear interpretation of the Beta shape parameters as the individual eccentricity likelihoods are broadened. 

This behavior is a known feature of hierarchical inference with the Beta distribution. The shape parameters can be re-expressed in terms of the population mean and concentration,
\begin{equation}
    \mu_e = \frac{e_\alpha}{e_\alpha+e_\beta},
    \qquad
    \kappa_e = e_\alpha+e_\beta.
\end{equation}
At fixed $\mu_e$, increasing $\kappa_e$ produces a narrower eccentricity distribution. Moreover, the transformation from $(\mu_e,\kappa_e)$ to $(e_\alpha,e_\beta)$ has the Jacobian
\begin{equation}
    \left|
    \frac{\partial(e_\alpha,e_\beta)}
         {\partial(\mu_e,\kappa_e)}
    \right| = \kappa_e.
\end{equation}
Thus, within the adopted parameter bounds, independent uniform hyperpriors on $e_\alpha$ and $e_\beta$ are not uniform in concentration: they allocate progressively more prior density to larger $\kappa_e$, and hence to narrower eccentricity distributions.

This prior-volume effect has been demonstrated explicitly in hierarchical eccentricity analyses. \citet{Nagpal2023-EccHyperpriors} found that uniform hyperpriors on the Beta shape parameters can favor artificially narrow population distributions, particularly for small samples or broad individual eccentricity posteriors. They further showed that simply widening the uniform bounds need not remove the effect, whereas alternative hyperpriors can reduce it. The movement toward larger $e_\alpha$ and $e_\beta$ in our most extreme uncertainty tests is consistent with this known behavior. Indeed, the $e_\alpha$ posterior approaches its upper prior boundary in the one- and two-cell cases.

Crucially, this hyperprior sensitivity is distinct from the behavior of the posterior-marginalized likelihood itself. The zero-uncertainty calculation recovers the ordinary Poisson posterior, while the sensitivity emerges only as the eccentricity information assigned to each planet is progressively degraded. We therefore interpret the one- and two-cell uncertainty cases as deliberately conservative stress tests of a weakly identified eccentricity-distribution width, rather than as astrophysical measurements of that width.

\section{Population-Level Orbital Recovery}
\label{Appendix: Orbit Recovery}

To further assess the performance of the orbital fitting framework described in Section \ref{Sec: Orbit Fitting}, we compare the recovered semi-major axes and eccentricities with their injected values across the fiducial simulated planet population. Unlike the illustrative examples in Figures \ref{fig:orbit_fit_short_period}--\ref{fig:orbit_fit_long_period_edge_on}, this comparison evaluates the orbital solutions available across the simulated survey after three and eight attempted observing epochs.

We emphasize that the number of attempted observations does not necessarily correspond to the number of successful astrometric detections. Planets may fall outside the instrumental working angles or below the adopted contrast threshold at individual epochs. Consequently, some planets retain orbital posteriors obtained from earlier successful detections rather than receiving an updated fit at every visit.

\begin{figure*}[t]
    \centering
    \includegraphics[width=\textwidth]{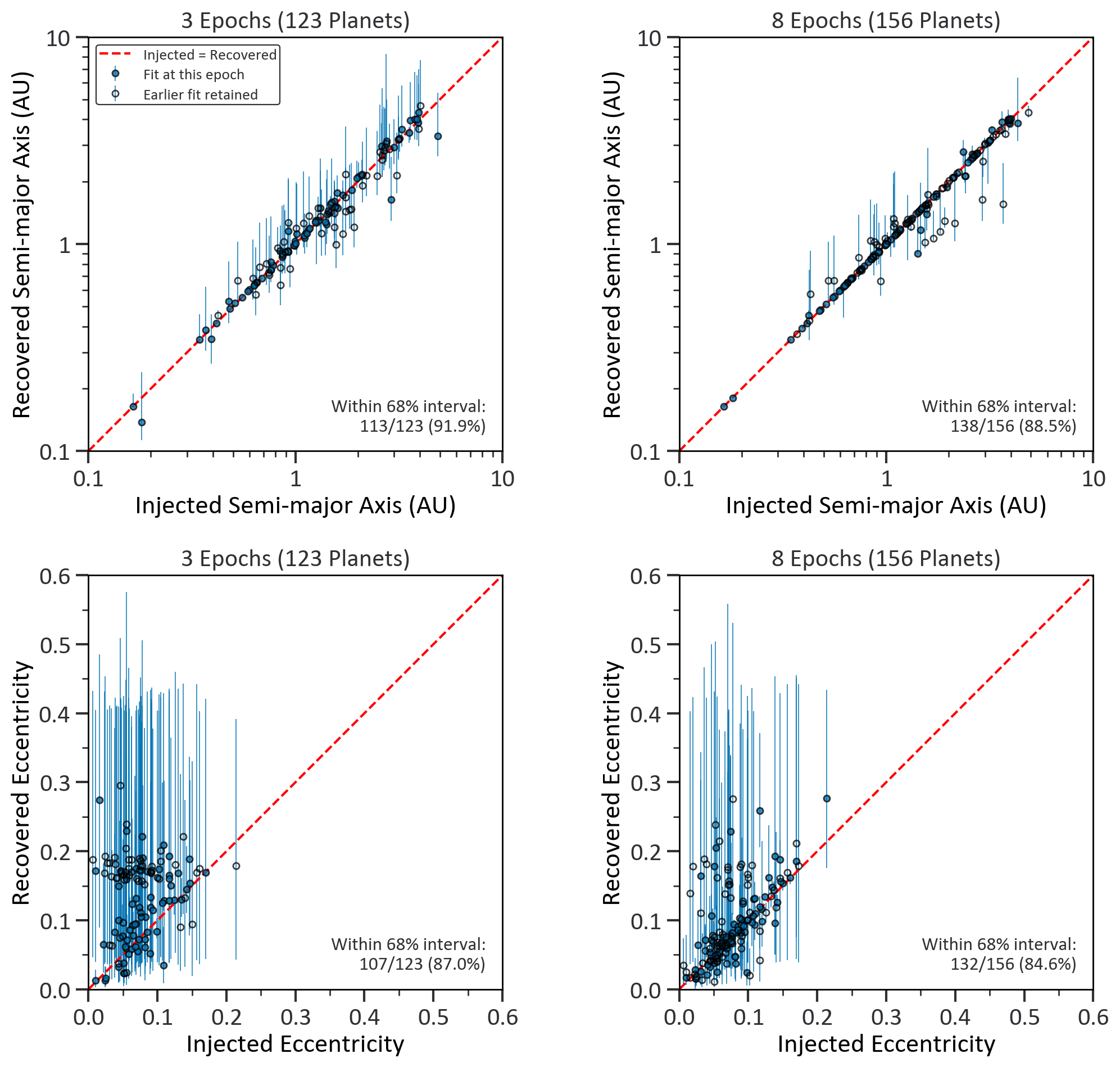}
    \caption{Comparison of injected and recovered orbital parameters across the fiducial simulated survey after three (left) and eight (right) attempted observing epochs. The upper panels show semi-major axis, while the lower panels show eccentricity. Points indicate recovered posterior estimates, with error bars showing the marginal 68\% credible intervals. Filled markers represent orbital fits updated at the indicated epoch, while open markers represent previously obtained fits retained when no new fit was performed. Red dashed lines indicate perfect agreement between injected and recovered values. The samples contain 123 and 156 planets with available orbital solutions after three and eight attempted visits, respectively. The number of successful astrometric detections may be smaller than the number of attempted visits.}
    \label{fig:population_orbit_recovery}
\end{figure*}

Figure \ref{fig:population_orbit_recovery} compares the injected and recovered orbital parameters for 123 planets with available orbital solutions after three attempted observations and 156 planets after eight attempted observations. Of these, 70 and 81 planets, respectively, have newly computed orbital fits at the indicated epoch, while 53 and 75 retain orbital solutions from earlier observations.

The recovered semi-major axes closely follow their injected values at both stages of the observing program, with the posterior intervals generally becoming narrower as additional astrometric information is obtained. Quantitatively, 113 of 123 planets (91.9\%) have injected semi-major axes within their recovered marginal 68\% credible intervals after three attempted visits, compared with 138 of 156 planets (88.5\%) after eight attempted visits.

Eccentricity is less tightly constrained, particularly for planets on nearly circular orbits. After three attempted visits, 107 of 123 planets (87.0\%) have injected eccentricities within their recovered 68\% credible intervals, compared with 132 of 156 planets (84.6\%) after eight attempted visits. The recovered eccentricity distributions are broader than those of semi-major axis, and several low-eccentricity systems have posterior point estimates displaced toward higher eccentricities. For the reported coverage fractions, the injected values and credible-interval endpoints are rounded to two decimal places before comparison.

This behavior is consistent with known limitations of orbital fitting from incomplete direct imaging astrometry. Low eccentricities are particularly difficult to constrain because eccentricity is bounded below by zero, while limited orbital coverage introduces degeneracies among eccentricity, inclination, and orbital phase. \citet{FerrerChavez2021-OrbitBias} demonstrated that these degeneracies can produce broad or displaced eccentricity posteriors, especially for unfavorable viewing geometries. Similarly, \citet{ONeil2019-IncompleteOrbits} showed that orbital parameter estimates from incomplete astrometric arcs can be sensitive to the adopted priors. Previous simulated exo-Earth direct imaging studies have also found that semi-major axis can be constrained relatively efficiently with a small number of well-spaced detections \citep{Guimond2019-ThreeEpochs}. 

Overall, this population-level comparison demonstrates that the orbital fitting framework recovers the injected semi-major axes with generally close agreement, while retaining broader uncertainties in eccentricity where the available astrometric information is less constraining. The results complement the illustrative orbital fits and provide an additional assessment of orbital recovery under the observational conditions adopted in this study.

\bibliography{manuscript}{}

@misc{belikov2017-sag13,
  author = {Belikov, Ruslan and Stark, Christopher C. and Batalha, Natalie and Burke, Chris},
  title = {ExoPAG SAG13: Exoplanet Occurrence Rates and Distributions, Closeout Report},
  year = {2017},
  url = {https://exoplanets.nasa.gov/exep/exopag/sag/#sag13}
}

@ARTICLE{Bixel2021-BioverseFramework,
       author = {{Bixel}, Alex and {Apai}, D{\'a}niel},
        title = "{Bioverse: A Simulation Framework to Assess the Statistical Power of Future Biosignature Surveys}",
      journal = {\aj},
         year = 2021,
        month = may,
       volume = {161},
       number = {5},
          eid = {228},
        pages = {228},
          doi = {10.3847/1538-3881/abe042},
archivePrefix = {arXiv},
       eprint = {2101.10393},
 primaryClass = {astro-ph.EP},
       adsurl = {https://ui.adsabs.harvard.edu/abs/2021AJ....161..228B}
}

@ARTICLE{blunt2017-ofti,
       author = {{Blunt}, Sarah and {Nielsen}, Eric L. and {De Rosa}, Robert J. and {Konopacky}, Quinn M. and {Ryan}, Dominic and {Wang}, Jason J. and {Pueyo}, Laurent and {Rameau}, Julien and {Marois}, Christian and {Marchis}, Franck and {Macintosh}, Bruce and {Graham}, James R. and {Duch{\^e}ne}, Gaspard and {Schneider}, Adam C.},
        title = "{Orbits for the Impatient: A Bayesian Rejection-sampling Method for Quickly Fitting the Orbits of Long-period Exoplanets}",
      journal = {\aj},
         year = 2017,
        month = may,
       volume = {153},
       number = {5},
          eid = {229},
        pages = {229},
          doi = {10.3847/1538-3881/aa6930},
archivePrefix = {arXiv},
       eprint = {1703.10653},
 primaryClass = {astro-ph.EP},
       adsurl = {https://ui.adsabs.harvard.edu/abs/2017AJ....153..229B}
}

@ARTICLE{Bowler2016-DIReview,
       author = {{Bowler}, Brendan P.},
        title = "{Imaging Extrasolar Giant Planets}",
      journal = {\pasp},
         year = 2016,
        month = oct,
       volume = {128},
       number = {968},
        pages = {102001},
          doi = {10.1088/1538-3873/128/968/102001},
archivePrefix = {arXiv},
       eprint = {1605.02731},
 primaryClass = {astro-ph.EP},
       adsurl = {https://ui.adsabs.harvard.edu/abs/2016PASP..128j2001B}
}

@ARTICLE{Brown2005-CompletenessBasedYield,
       author = {{Brown}, Robert A.},
        title = "{Single-Visit Photometric and Obscurational Completeness}",
      journal = {\apj},
         year = 2005,
        month = may,
       volume = {624},
       number = {2},
        pages = {1010-1024},
          doi = {10.1086/429124},
archivePrefix = {arXiv},
       eprint = {astro-ph/0503077},
 primaryClass = {astro-ph},
       adsurl = {https://ui.adsabs.harvard.edu/abs/2005ApJ...624.1010B}
}

@ARTICLE{Brown2010-CompletenessBasedYield,
       author = {{Brown}, Robert A. and {Soummer}, R{\'e}mi},
        title = "{New Completeness Methods for Estimating Exoplanet Discoveries by Direct Detection}",
      journal = {\apj},
         year = 2010,
        month = may,
       volume = {715},
       number = {1},
        pages = {122-131},
          doi = {10.1088/0004-637X/715/1/122},
archivePrefix = {arXiv},
       eprint = {1003.4700},
 primaryClass = {astro-ph.IM},
       adsurl = {https://ui.adsabs.harvard.edu/abs/2010ApJ...715..122B}
}

@ARTICLE{bryson2021-keplerOR,
       author = {{Bryson}, Steve and {Kunimoto}, Michelle and {Kopparapu}, Ravi K. and {Coughlin}, Jeffrey L. and {Borucki}, William J. and {Koch}, David and {Aguirre}, Victor Silva and {Allen}, Christopher and {Barentsen}, Geert and {Batalha}, Natalie M. and {Berger}, Travis and {Boss}, Alan and {Buchhave}, Lars A. and {Burke}, Christopher J. and {Caldwell}, Douglas A. and {Campbell}, Jennifer R. and {Catanzarite}, Joseph and {Chandrasekaran}, Hema and {Chaplin}, William J. and {Christiansen}, Jessie L. and {Christensen-Dalsgaard}, J{\o}rgen and {Ciardi}, David R. and {Clarke}, Bruce D. and {Cochran}, William D. and {Dotson}, Jessie L. and {Doyle}, Laurance R. and {Duarte}, Eduardo Seperuelo and {Dunham}, Edward W. and {Dupree}, Andrea K. and {Endl}, Michael and {Fanson}, James L. and {Ford}, Eric B. and {Fujieh}, Maura and {Gautier}, III, Thomas N. and {Geary}, John C. and {Gilliland}, Ronald L. and {Girouard}, Forrest R. and {Gould}, Alan and {Haas}, Michael R. and {Henze}, Christopher E. and {Holman}, Matthew J. and {Howard}, Andrew W. and {Howell}, Steve B. and {Huber}, Daniel and {Hunter}, Roger C. and {Jenkins}, Jon M. and {Kjeldsen}, Hans and {Kolodziejczak}, Jeffery and {Larson}, Kipp and {Latham}, David W. and {Li}, Jie and {Mathur}, Savita and {Meibom}, S{\o}ren and {Middour}, Chris and {Morris}, Robert L. and {Morton}, Timothy D. and {Mullally}, Fergal and {Mullally}, Susan E. and {Pletcher}, David and {Prsa}, Andrej and {Quinn}, Samuel N. and {Quintana}, Elisa V. and {Ragozzine}, Darin and {Ramirez}, Solange V. and {Sanderfer}, Dwight T. and {Sasselov}, Dimitar and {Seader}, Shawn E. and {Shabram}, Megan and {Shporer}, Avi and {Smith}, Jeffrey C. and {Steffen}, Jason H. and {Still}, Martin and {Torres}, Guillermo and {Troeltzsch}, John and {Twicken}, Joseph D. and {Uddin}, Akm Kamal and {Van Cleve}, Jeffrey E. and {Voss}, Janice and {Weiss}, Lauren M. and {Welsh}, William F. and {Wohler}, Bill and {Zamudio}, Khadeejah A.},
        title = "{The Occurrence of Rocky Habitable-zone Planets around Solar-like Stars from Kepler Data}",
      journal = {\aj},
         year = 2021,
        month = jan,
       volume = {161},
       number = {1},
          eid = {36},
        pages = {36},
          doi = {10.3847/1538-3881/abc418},
archivePrefix = {arXiv},
       eprint = {2010.14812},
 primaryClass = {astro-ph.EP},
       adsurl = {https://ui.adsabs.harvard.edu/abs/2021AJ....161...36B}
}

@ARTICLE{Buchhave2012-SmallPlanetsMetallicity,
       author = {{Buchhave}, Lars A. and {Latham}, David W. and {Johansen}, Anders and {Bizzarro}, Martin and {Torres}, Guillermo and {Rowe}, Jason F. and {Batalha}, Natalie M. and {Borucki}, William J. and {Brugamyer}, Erik and {Caldwell}, Caroline and {Bryson}, Stephen T. and {Ciardi}, David R. and {Cochran}, William D. and {Endl}, Michael and {Esquerdo}, Gilbert A. and {Ford}, Eric B. and {Geary}, John C. and {Gilliland}, Ronald L. and {Hansen}, Terese and {Isaacson}, Howard and {Laird}, John B. and {Lucas}, Philip W. and {Marcy}, Geoffrey W. and {Morse}, Jon A. and {Robertson}, Paul and {Shporer}, Avi and {Stefanik}, Robert P. and {Still}, Martin and {Quinn}, Samuel N.},
        title = "{An abundance of small exoplanets around stars with a wide range of metallicities}",
      journal = {\nat},
         year = 2012,
        month = jun,
       volume = {486},
       number = {7403},
        pages = {375-377},
          doi = {10.1038/nature11121},
       adsurl = {https://ui.adsabs.harvard.edu/abs/2012Natur.486..375B}
}

@ARTICLE{Bush2021-CIC,
       author = {{Bush}, Nathan and {Heymes}, Julian and {Hall}, David and {Holland}, Andrew and {Jordan}, Douglas},
        title = "{Measurement and optimization of clock-induced charge in electron multiplying charge-coupled devices}",
      journal = {Journal of Astronomical Telescopes, Instruments, and Systems},
         year = 2021,
        month = jan,
       volume = {7},
          eid = {016002},
        pages = {016002},
          doi = {10.1117/1.JATIS.7.1.016002},
       adsurl = {https://ui.adsabs.harvard.edu/abs/2021JATIS...7a6002B}
}

@ARTICLE{burke2015,
       author = {{Burke}, Christopher J. and {Christiansen}, Jessie L. and {Mullally}, F. and {Seader}, Shawn and {Huber}, Daniel and {Rowe}, Jason F. and {Coughlin}, Jeffrey L. and {Thompson}, Susan E. and {Catanzarite}, Joseph and {Clarke}, Bruce D. and {Morton}, Timothy D. and {Caldwell}, Douglas A. and {Bryson}, Stephen T. and {Haas}, Michael R. and {Batalha}, Natalie M. and {Jenkins}, Jon M. and {Tenenbaum}, Peter and {Twicken}, Joseph D. and {Li}, Jie and {Quintana}, Elisa and {Barclay}, Thomas and {Henze}, Christopher E. and {Borucki}, William J. and {Howell}, Steve B. and {Still}, Martin},
        title = "{Terrestrial Planet Occurrence Rates for the Kepler GK Dwarf Sample}",
      journal = {\apj},
         year = 2015,
        month = aug,
       volume = {809},
       number = {1},
          eid = {8},
        pages = {8},
          doi = {10.1088/0004-637X/809/1/8},
archivePrefix = {arXiv},
       eprint = {1506.04175},
 primaryClass = {astro-ph.EP},
       adsurl = {https://ui.adsabs.harvard.edu/abs/2015ApJ...809....8B}
}

@ARTICLE{cahoy2010,
       author = {{Cahoy}, Kerri L. and {Marley}, Mark S. and {Fortney}, Jonathan J.},
        title = "{Exoplanet Albedo Spectra and Colors as a Function of Planet Phase, Separation, and Metallicity}",
      journal = {\apj},
         year = 2010,
        month = nov,
       volume = {724},
       number = {1},
        pages = {189-214},
          doi = {10.1088/0004-637X/724/1/189},
archivePrefix = {arXiv},
       eprint = {1009.3071},
 primaryClass = {astro-ph.EP},
       adsurl = {https://ui.adsabs.harvard.edu/abs/2010ApJ...724..189C}
}

@ARTICLE{Carrion-Gonzalez2021-RadiusAlbedoDegeneracy,
       author = {{Carri{\'o}n-Gonz{\'a}lez}, {\'O}. and {Garc{\'\i}a Mu{\~n}oz}, A. and {Santos}, N.~C. and {Cabrera}, J. and {Csizmadia}, Sz. and {Rauer}, H.},
        title = "{Constraining the radius and atmospheric properties of directly imaged exoplanets through multi-phase observations}",
      journal = {\aap},
         year = 2021,
        month = nov,
       volume = {655},
          eid = {A92},
        pages = {A92},
          doi = {10.1051/0004-6361/202141469},
archivePrefix = {arXiv},
       eprint = {2108.10918},
 primaryClass = {astro-ph.EP},
       adsurl = {https://ui.adsabs.harvard.edu/abs/2021A&A...655A..92C}
}

@ARTICLE{Chen2017-Forecaster,
       author = {{Chen}, Jingjing and {Kipping}, David},
        title = "{Probabilistic Forecasting of the Masses and Radii of Other Worlds}",
      journal = {\apj},
         year = 2017,
        month = jan,
       volume = {834},
       number = {1},
          eid = {17},
        pages = {17},
          doi = {10.3847/1538-4357/834/1/17},
archivePrefix = {arXiv},
       eprint = {1603.08614},
 primaryClass = {astro-ph.EP},
       adsurl = {https://ui.adsabs.harvard.edu/abs/2017ApJ...834...17C}
}

@INPROCEEDINGS{Choquet2024-Postprocessing,
       author = {{Choquet}, Elodie and {Altinier}, Lisa and {Godoy}, Nicol{\'a}s. and {Lau}, Alexis and {Vigan}, Arthur and {Mary}, David},
        title = "{ESCAPE project: investigating active observing strategies and post-processing methods for exoplanet high-contrast imaging with future space missions}",
    booktitle = {Space Telescopes and Instrumentation 2024: Optical, Infrared, and Millimeter Wave},
         year = 2024,
       editor = {{Coyle}, Laura E. and {Matsuura}, Shuji and {Perrin}, Marshall D.},
       series = {Society of Photo-Optical Instrumentation Engineers (SPIE) Conference Series},
       volume = {13092},
        month = aug,
          eid = {130926I},
        pages = {130926I},
          doi = {10.1117/12.3019163},
archivePrefix = {arXiv},
       eprint = {2409.02019},
 primaryClass = {astro-ph.EP},
       adsurl = {https://ui.adsabs.harvard.edu/abs/2024SPIE13092E..6IC}
}

@ARTICLE{Damiano2020-MultiPhaseAtmosphicChar,
       author = {{Damiano}, Mario and {Hu}, Renyu and {Hildebrandt}, Sergi R.},
        title = "{Multi-orbital-phase and Multiband Characterization of Exoplanetary Atmospheres with Reflected Light Spectra}",
      journal = {\aj},
         year = 2020,
        month = nov,
       volume = {160},
       number = {5},
          eid = {206},
        pages = {206},
          doi = {10.3847/1538-3881/abb76a},
archivePrefix = {arXiv},
       eprint = {2009.08579},
 primaryClass = {astro-ph.EP},
       adsurl = {https://ui.adsabs.harvard.edu/abs/2020AJ....160..206D}
}

@ARTICLE{Damiano2022-ReflectedLightSpectra,
       author = {{Damiano}, Mario and {Hu}, Renyu},
        title = "{Reflected Spectroscopy of Small Exoplanets II: Characterization of Terrestrial Exoplanets}",
      journal = {\aj},
         year = 2022,
        month = jun,
       volume = {163},
       number = {6},
          eid = {299},
        pages = {299},
          doi = {10.3847/1538-3881/ac6b97},
archivePrefix = {arXiv},
       eprint = {2204.13816},
 primaryClass = {astro-ph.EP},
       adsurl = {https://ui.adsabs.harvard.edu/abs/2022AJ....163..299D}
}

@ARTICLE{Damiano2023-ReflectedLightSpectra,
       author = {{Damiano}, Mario and {Hu}, Renyu and {Mennesson}, Bertrand},
        title = "{Reflected Spectroscopy of Small Exoplanets. III. Probing the UV Band to Measure Biosignature Gases}",
      journal = {\aj},
         year = 2023,
        month = oct,
       volume = {166},
       number = {4},
          eid = {157},
        pages = {157},
          doi = {10.3847/1538-3881/acefd3},
archivePrefix = {arXiv},
       eprint = {2308.08490},
 primaryClass = {astro-ph.EP},
       adsurl = {https://ui.adsabs.harvard.edu/abs/2023AJ....166..157D}
}

@BOOK{Decadal2020,
  author    = {{National Academies of Sciences, Engineering, and Medicine}},
  title     = {Pathways to Discovery in Astronomy and Astrophysics for the 2020s},
  isbn      = {978-0-309-46734-6},
  doi       = {10.17226/26141},
  url       = {https://nap.nationalacademies.org/catalog/26141/pathways-to-discovery-in-astronomy-and-astrophysics-for-the-2020s},
  year      = 2023,
  publisher = {The National Academies Press},
  address   = {Washington, DC}
}

@INPROCEEDINGS{Delacroix2016-exosims2,
       author = {{Delacroix}, Christian and {Savransky}, Dmitry and {Garrett}, Daniel and {Lowrance}, Patrick and {Morgan}, Rhonda},
        title = "{Science yield modeling with the Exoplanet Open-Source Imaging Mission Simulator (EXOSIMS)}",
    booktitle = {Modeling, Systems Engineering, and Project Management for Astronomy VI},
         year = 2016,
       editor = {{Angeli}, George Z. and {Dierickx}, Philippe},
       series = {Society of Photo-Optical Instrumentation Engineers (SPIE) Conference Series},
       volume = {9911},
        month = aug,
          eid = {991119},
        pages = {991119},
          doi = {10.1117/12.2233913},
       adsurl = {https://ui.adsabs.harvard.edu/abs/2016SPIE.9911E..19D}
}

@ARTICLE{dressing&charbonneau2013-small-planet-OR,
       author = {{Dressing}, Courtney D. and {Charbonneau}, David},
        title = "{The Occurrence Rate of Small Planets around Small Stars}",
      journal = {\apj},
         year = 2013,
        month = apr,
       volume = {767},
       number = {1},
          eid = {95},
        pages = {95},
          doi = {10.1088/0004-637X/767/1/95},
archivePrefix = {arXiv},
       eprint = {1302.1647},
 primaryClass = {astro-ph.EP},
       adsurl = {https://ui.adsabs.harvard.edu/abs/2013ApJ...767...95D}
}

@ARTICLE{Dulz2020-RV-DI-Yield,
       author = {{Dulz}, Shannon D. and {Plavchan}, Peter and {Crepp}, Justin R. and {Stark}, Christopher and {Morgan}, Rhonda and {Kane}, Stephen R. and {Newman}, Patrick and {Matzko}, William and {Mulders}, Gijs D.},
        title = "{Joint Radial Velocity and Direct Imaging Planet Yield Calculations. I. Self-consistent Planet Populations}",
      journal = {\apj},
         year = 2020,
        month = apr,
       volume = {893},
       number = {2},
          eid = {122},
        pages = {122},
          doi = {10.3847/1538-4357/ab7b73},
archivePrefix = {arXiv},
       eprint = {2003.01739},
 primaryClass = {astro-ph.EP},
       adsurl = {https://ui.adsabs.harvard.edu/abs/2020ApJ...893..122D}
}

@ARTICLE{Ertel2020-HOSTS,
       author = {{Ertel}, S. and {Defr{\`e}re}, D. and {Hinz}, P. and {Mennesson}, B. and {Kennedy}, G.~M. and {Danchi}, W.~C. and {Gelino}, C. and {Hill}, J.~M. and {Hoffmann}, W.~F. and {Mazoyer}, J. and {Rieke}, G. and {Shannon}, A. and {Stapelfeldt}, K. and {Spalding}, E. and {Stone}, J.~M. and {Vaz}, A. and {Weinberger}, A.~J. and {Willems}, P. and {Absil}, O. and {Arbo}, P. and {Bailey}, V.~P. and {Beichman}, C. and {Bryden}, G. and {Downey}, E.~C. and {Durney}, O. and {Esposito}, S. and {Gaspar}, A. and {Grenz}, P. and {Haniff}, C.~A. and {Leisenring}, J.~M. and {Marion}, L. and {McMahon}, T.~J. and {Millan-Gabet}, R. and {Montoya}, M. and {Morzinski}, K.~M. and {Perera}, S. and {Pinna}, E. and {Pott}, J.-U. and {Power}, J. and {Puglisi}, A. and {Roberge}, A. and {Serabyn}, E. and {Skemer}, A.~J. and {Su}, K.~Y.~L. and {Vaitheeswaran}, V. and {Wyatt}, M.~C.},
        title = "{The HOSTS Survey for Exozodiacal Dust: Observational Results from the Complete Survey}",
      journal = {\aj},
         year = 2020,
        month = apr,
       volume = {159},
       number = {4},
          eid = {177},
        pages = {177},
          doi = {10.3847/1538-3881/ab7817},
archivePrefix = {arXiv},
       eprint = {2003.03499},
 primaryClass = {astro-ph.SR},
       adsurl = {https://ui.adsabs.harvard.edu/abs/2020AJ....159..177E}
}

@ARTICLE{Feng2018-AtmosphericRetrieval,
       author = {{Feng}, Y. Katherina and {Robinson}, Tyler D. and {Fortney}, Jonathan J. and {Lupu}, Roxana E. and {Marley}, Mark S. and {Lewis}, Nikole K. and {Macintosh}, Bruce and {Line}, Michael R.},
        title = "{Characterizing Earth Analogs in Reflected Light: Atmospheric Retrieval Studies for Future Space Telescopes}",
      journal = {\aj},
         year = 2018,
        month = may,
       volume = {155},
       number = {5},
          eid = {200},
        pages = {200},
          doi = {10.3847/1538-3881/aab95c},
archivePrefix = {arXiv},
       eprint = {1803.06403},
 primaryClass = {astro-ph.EP},
       adsurl = {https://ui.adsabs.harvard.edu/abs/2018AJ....155..200F}
}

@ARTICLE{FerrerChavez2021-OrbitBias,
       author = {{Ferrer-Ch{\'a}vez}, Rodrigo and {Wang}, Jason J. and {Blunt}, Sarah},
        title = "{Biases in Orbital Fitting of Directly Imaged Exoplanets with Small Orbital Coverage}",
      journal = {\aj},
         year = 2021,
        month = may,
       volume = {161},
       number = {5},
          eid = {241},
        pages = {241},
          doi = {10.3847/1538-3881/abf0a8},
archivePrefix = {arXiv},
       eprint = {2103.12877},
 primaryClass = {astro-ph.EP},
       adsurl = {https://ui.adsabs.harvard.edu/abs/2021AJ....161..241F}
}

@ARTICLE{Fischer2005-PlanetZCorrelation,
       author = {{Fischer}, Debra A. and {Valenti}, Jeff},
        title = "{The Planet-Metallicity Correlation}",
      journal = {\apj},
         year = 2005,
        month = apr,
       volume = {622},
       number = {2},
        pages = {1102-1117},
          doi = {10.1086/428383},
       adsurl = {https://ui.adsabs.harvard.edu/abs/2005ApJ...622.1102F}
}

@ARTICLE{foremanmackey2013-emcee,
       author = {{Foreman-Mackey}, Daniel and {Hogg}, David W. and {Lang}, Dustin and {Goodman}, Jonathan},
        title = "{emcee: The MCMC Hammer}",
      journal = {\pasp},
         year = 2013,
        month = mar,
       volume = {125},
       number = {925},
        pages = {306},
          doi = {10.1086/670067},
archivePrefix = {arXiv},
       eprint = {1202.3665},
 primaryClass = {astro-ph.IM},
       adsurl = {https://ui.adsabs.harvard.edu/abs/2013PASP..125..306F}
}

@ARTICLE{Fjelde2025-Turing.jl,
author = {Fjelde, Tor Erlend and Xu, Kai and Widmann, David and Tarek, Mohamed and Pfiffer, Cameron and Trapp, Martin and Axen, Seth D. and Sun, Xianda and Hauru, Markus and Yong, Penelope and Tebbutt, Will and Ghahramani, Zoubin and Ge, Hong},
title = {Turing.jl: a general-purpose probabilistic programming language},
year = {2025},
publisher = {Association for Computing Machinery},
address = {New York, NY, USA},
url = {https://doi.org/10.1145/3711897},
doi = {10.1145/3711897},
note = {Just Accepted},
journal = {ACM Trans. Probab. Mach. Learn.},
month = feb
}

@ARTICLE{fressin2013-keplerOR,
       author = {{Fressin}, Fran{\c{c}}ois and {Torres}, Guillermo and {Charbonneau}, David and {Bryson}, Stephen T. and {Christiansen}, Jessie and {Dressing}, Courtney D. and {Jenkins}, Jon M. and {Walkowicz}, Lucianne M. and {Batalha}, Natalie M.},
        title = "{The False Positive Rate of Kepler and the Occurrence of Planets}",
      journal = {\apj},
         year = 2013,
        month = apr,
       volume = {766},
       number = {2},
          eid = {81},
        pages = {81},
          doi = {10.1088/0004-637X/766/2/81},
archivePrefix = {arXiv},
       eprint = {1301.0842},
 primaryClass = {astro-ph.EP},
       adsurl = {https://ui.adsabs.harvard.edu/abs/2013ApJ...766...81F}
}

@ARTICLE{Fulton2017-RadiusGap,
       author = {{Fulton}, Benjamin J. and {Petigura}, Erik A. and {Howard}, Andrew W. and {Isaacson}, Howard and {Marcy}, Geoffrey W. and {Cargile}, Phillip A. and {Hebb}, Leslie and {Weiss}, Lauren M. and {Johnson}, John Asher and {Morton}, Timothy D. and {Sinukoff}, Evan and {Crossfield}, Ian J.~M. and {Hirsch}, Lea A.},
        title = "{The California-Kepler Survey. III. A Gap in the Radius Distribution of Small Planets}",
      journal = {\aj},
         year = 2017,
        month = sep,
       volume = {154},
       number = {3},
          eid = {109},
        pages = {109},
          doi = {10.3847/1538-3881/aa80eb},
archivePrefix = {arXiv},
       eprint = {1703.10375},
 primaryClass = {astro-ph.EP},
       adsurl = {https://ui.adsabs.harvard.edu/abs/2017AJ....154..109F}
}

@ARTICLE{Gaudi2020,
       author = {{Gaudi}, B. Scott and {Seager}, Sara and {Mennesson}, Bertrand and {Kiessling}, Alina and {Warfield}, Keith and {Cahoy}, Kerri and {Clarke}, John T. and {Domagal-Goldman}, Shawn and {Feinberg}, Lee and {Guyon}, Olivier and {Kasdin}, Jeremy and {Mawet}, Dimitri and {Plavchan}, Peter and {Robinson}, Tyler and {Rogers}, Leslie and {Scowen}, Paul and {Somerville}, Rachel and {Stapelfeldt}, Karl and {Stark}, Christopher and {Stern}, Daniel and {Turnbull}, Margaret and {Amini}, Rashied and {Kuan}, Gary and {Martin}, Stefan and {Morgan}, Rhonda and {Redding}, David and {Stahl}, H. Philip and {Webb}, Ryan and {Alvarez-Salazar}, Oscar and {Arnold}, William L. and {Arya}, Manan and {Balasubramanian}, Bala and {Baysinger}, Mike and {Bell}, Ray and {Below}, Chris and {Benson}, Jonathan and {Blais}, Lindsey and {Booth}, Jeff and {Bourgeois}, Robert and {Bradford}, Case and {Brewer}, Alden and {Brooks}, Thomas and {Cady}, Eric and {Caldwell}, Mary and {Calvet}, Rob and {Carr}, Steven and {Chan}, Derek and {Cormarkovic}, Velibor and {Coste}, Keith and {Cox}, Charlie and {Danner}, Rolf and {Davis}, Jacqueline and {Dewell}, Larry and {Dorsett}, Lisa and {Dunn}, Daniel and {East}, Matthew and {Effinger}, Michael and {Eng}, Ron and {Freebury}, Greg and {Garcia}, Jay and {Gaskin}, Jonathan and {Greene}, Suzan and {Hennessy}, John and {Hilgemann}, Evan and {Hood}, Brad and {Holota}, Wolfgang and {Howe}, Scott and {Huang}, Pei and {Hull}, Tony and {Hunt}, Ron and {Hurd}, Kevin and {Johnson}, Sandra and {Kissil}, Andrew and {Knight}, Brent and {Kolenz}, Daniel and {Kraus}, Oliver and {Krist}, John and {Li}, Mary and {Lisman}, Doug and {Mandic}, Milan and {Mann}, John and {Marchen}, Luis and {Marrese-Reading}, Colleen and {McCready}, Jonathan and {McGown}, Jim and {Missun}, Jessica and {Miyaguchi}, Andrew and {Moore}, Bradley and {Nemati}, Bijan and {Nikzad}, Shouleh and {Nissen}, Joel and {Novicki}, Megan and {Perrine}, Todd and {Pineda}, Claudia and {Polanco}, Otto and {Putnam}, Dustin and {Qureshi}, Atif and {Richards}, Michael and {Eldorado Riggs}, A.~J. and {Rodgers}, Michael and {Rud}, Mike and {Saini}, Navtej and {Scalisi}, Dan and {Scharf}, Dan and {Schulz}, Kevin and {Serabyn}, Gene and {Sigrist}, Norbert and {Sikkia}, Glory and {Singleton}, Andrew and {Shaklan}, Stuart and {Smith}, Scott and {Southerd}, Bart and {Stahl}, Mark and {Steeves}, John and {Sturges}, Brian and {Sullivan}, Chris and {Tang}, Hao and {Taras}, Neil and {Tesch}, Jonathan and {Therrell}, Melissa and {Tseng}, Howard and {Valente}, Marty and {Van Buren}, David and {Villalvazo}, Juan and {Warwick}, Steve and {Webb}, David and {Westerhoff}, Thomas and {Wofford}, Rush and {Wu}, Gordon and {Woo}, Jahning and {Wood}, Milana and {Ziemer}, John and {Arney}, Giada and {Anderson}, Jay and {Ma{\'\i}z-Apell{\'a}niz}, Jes{\'u}s and {Bartlett}, James and {Belikov}, Ruslan and {Bendek}, Eduardo and {Cenko}, Brad and {Douglas}, Ewan and {Dulz}, Shannon and {Evans}, Chris and {Faramaz}, Virginie and {Feng}, Y. Katherina and {Ferguson}, Harry and {Follette}, Kate and {Ford}, Saavik and {Garc{\'\i}a}, Miriam and {Geha}, Marla and {Gelino}, Dawn and {G{\"o}tberg}, Ylva and {Hildebrandt}, Sergi and {Hu}, Renyu and {Jahnke}, Knud and {Kennedy}, Grant and {Kreidberg}, Laura and {Isella}, Andrea and {Lopez}, Eric and {Marchis}, Franck and {Macri}, Lucas and {Marley}, Mark and {Matzko}, William and {Mazoyer}, Johan and {McCandliss}, Stephan and {Meshkat}, Tiffany and {Mordasini}, Christoph and {Morris}, Patrick and {Nielsen}, Eric and {Newman}, Patrick and {Petigura}, Erik and {Postman}, Marc and {Reines}, Amy and {Roberge}, Aki and {Roederer}, Ian and {Ruane}, Garreth and {Schwieterman}, Edouard and {Sirbu}, Dan and {Spalding}, Christopher and {Teplitz}, Harry and {Tumlinson}, Jason and {Turner}, Neal and {Werk}, Jessica and {Wofford}, Aida and {Wyatt}, Mark and {Young}, Amber and {Zellem}, Rob},
        title = "{The Habitable Exoplanet Observatory (HabEx) Mission Concept Study Final Report}",
      journal = {arXiv e-prints},
         year = 2020,
        month = jan,
          eid = {arXiv:2001.06683},
        pages = {arXiv:2001.06683},
          doi = {10.48550/arXiv.2001.06683},
archivePrefix = {arXiv},
       eprint = {2001.06683},
 primaryClass = {astro-ph.IM},
       adsurl = {https://ui.adsabs.harvard.edu/abs/2020arXiv200106683G}
}

@ARTICLE{Gilbert2025-PlanetEcc,
       author = {{Gilbert}, Gregory J. and {Petigura}, Erik A. and {Entrican}, Paige M.},
        title = "{Planets larger than Neptune have elevated eccentricities}",
      journal = {Proceedings of the National Academy of Science},
         year = 2025,
        month = mar,
       volume = {122},
       number = {11},
          eid = {e2405295122},
        pages = {e2405295122},
          doi = {10.1073/pnas.2405295122},
archivePrefix = {arXiv},
       eprint = {2507.07840},
 primaryClass = {astro-ph.EP},
       adsurl = {https://ui.adsabs.harvard.edu/abs/2025PNAS..12205295G}
}

@ARTICLE{Guimond2018-FalsePositives,
       author = {{Guimond}, Claire Marie and {Cowan}, Nicolas B.},
        title = "{The Direct Imaging Search for Earth 2.0: Quantifying Biases and Planetary False Positives}",
      journal = {\aj},
         year = 2018,
        month = jun,
       volume = {155},
       number = {6},
          eid = {230},
        pages = {230},
          doi = {10.3847/1538-3881/aabb02},
archivePrefix = {arXiv},
       eprint = {1804.00699},
 primaryClass = {astro-ph.EP},
       adsurl = {https://ui.adsabs.harvard.edu/abs/2018AJ....155..230G}
}

@ARTICLE{Guimond2019-ThreeEpochs,
       author = {{Guimond}, Claire Marie and {Cowan}, Nicolas B.},
        title = "{Three Direct Imaging Epochs Could Constrain the Orbit of Earth 2.0 inside the Habitable Zone}",
      journal = {\aj},
         year = 2019,
        month = may,
       volume = {157},
       number = {5},
          eid = {188},
        pages = {188},
          doi = {10.3847/1538-3881/ab0f2e},
archivePrefix = {arXiv},
       eprint = {1903.06184},
 primaryClass = {astro-ph.EP},
       adsurl = {https://ui.adsabs.harvard.edu/abs/2019AJ....157..188G}
}

@ARTICLE{Hasler2026-Deconfuser,
       author = {{Hasler}, Samantha N. and {Pogorelyuk}, Leonid and {Fitzgerald}, Riley and {Cahoy}, Kerri and {Morgan}, Rhonda},
        title = "{Leveraging Photometry for Deconfusion of Directly Imaged Multi-Planet Systems}",
      journal = {Journal of Astronomical Telescopes, Instruments, and Systems},
         year = 2026,
        month = jan,
       volume = {12},
          eid = {041008},
        pages = {041008},
          doi = {10.1117/1.JATIS.12.4.041008},
archivePrefix = {arXiv},
       eprint = {2510.09841},
 primaryClass = {astro-ph.EP},
       adsurl = {https://ui.adsabs.harvard.edu/abs/2026JATIS..12d1008H}
}

@ARTICLE{Harada2025-SPORES,
       author = {{Harada}, Caleb K. and {Dressing}, Courtney D. and {Turtelboom}, Emma V. and {Kane}, Stephen R. and {Blunt}, Sarah and {Dietrich}, Jamie and {Hinkel}, Natalie R. and {Li}, Zhexing and {Mamajek}, Eric and {Rice}, Malena and {Tuchow}, Noah W. and {Wittenmyer}, Robert A. and {Chin}, Christopher and {Fernandez}, Aidan and {Kulkarni}, Shivani and {Lin}, Emerald and {Liu}, Nykole and {Liu}, Remy and {Nathan}, Abhi and {Zbriger}, Adam},
        title = "{SPORES-HWO. II. Companion Mass Limits and Updated Planet Properties for 120 Future Exoplanet Imaging Targets from 35 yr of Precise Doppler Monitoring}",
      journal = {\aj},
         year = 2025,
        month = dec,
       volume = {170},
       number = {6},
          eid = {343},
        pages = {343},
          doi = {10.3847/1538-3881/ae0b62},
archivePrefix = {arXiv},
       eprint = {2409.10679},
 primaryClass = {astro-ph.EP},
       adsurl = {https://ui.adsabs.harvard.edu/abs/2025AJ....170..343H}
}

@ARTICLE{hu2012,
       author = {{Hu}, Renyu and {Ehlmann}, Bethany L. and {Seager}, Sara},
        title = "{Theoretical Spectra of Terrestrial Exoplanet Surfaces}",
      journal = {\apj},
         year = 2012,
        month = jun,
       volume = {752},
       number = {1},
          eid = {7},
        pages = {7},
          doi = {10.1088/0004-637X/752/1/7},
archivePrefix = {arXiv},
       eprint = {1204.1544},
 primaryClass = {astro-ph.EP},
       adsurl = {https://ui.adsabs.harvard.edu/abs/2012ApJ...752....7H}
}

@InProceedings{Hong2018-Turing.jl,
  title = 	 {Turing: A Language for Flexible Probabilistic Inference},
  author = 	 {Ge, Hong and Xu, Kai and Ghahramani, Zoubin},
  booktitle = 	 {Proceedings of the Twenty-First International Conference on Artificial Intelligence and Statistics},
  pages = 	 {1682--1690},
  year = 	 {2018},
  editor = 	 {Storkey, Amos and Perez-Cruz, Fernando},
  volume = 	 {84},
  series = 	 {Proceedings of Machine Learning Research},
  month = 	 {09--11 Apr},
  publisher =    {PMLR},
  url = 	 {https://proceedings.mlr.press/v84/ge18b.html}
}

@ARTICLE{howard2012-keplerOR,
       author = {{Howard}, Andrew W. and {Marcy}, Geoffrey W. and {Bryson}, Stephen T. and {Jenkins}, Jon M. and {Rowe}, Jason F. and {Batalha}, Natalie M. and {Borucki}, William J. and {Koch}, David G. and {Dunham}, Edward W. and {Gautier}, III, Thomas N. and {Van Cleve}, Jeffrey and {Cochran}, William D. and {Latham}, David W. and {Lissauer}, Jack J. and {Torres}, Guillermo and {Brown}, Timothy M. and {Gilliland}, Ronald L. and {Buchhave}, Lars A. and {Caldwell}, Douglas A. and {Christensen-Dalsgaard}, J{\o}rgen and {Ciardi}, David and {Fressin}, Francois and {Haas}, Michael R. and {Howell}, Steve B. and {Kjeldsen}, Hans and {Seager}, Sara and {Rogers}, Leslie and {Sasselov}, Dimitar D. and {Steffen}, Jason H. and {Basri}, Gibor S. and {Charbonneau}, David and {Christiansen}, Jessie and {Clarke}, Bruce and {Dupree}, Andrea and {Fabrycky}, Daniel C. and {Fischer}, Debra A. and {Ford}, Eric B. and {Fortney}, Jonathan J. and {Tarter}, Jill and {Girouard}, Forrest R. and {Holman}, Matthew J. and {Johnson}, John Asher and {Klaus}, Todd C. and {Machalek}, Pavel and {Moorhead}, Althea V. and {Morehead}, Robert C. and {Ragozzine}, Darin and {Tenenbaum}, Peter and {Twicken}, Joseph D. and {Quinn}, Samuel N. and {Isaacson}, Howard and {Shporer}, Avi and {Lucas}, Philip W. and {Walkowicz}, Lucianne M. and {Welsh}, William F. and {Boss}, Alan and {Devore}, Edna and {Gould}, Alan and {Smith}, Jeffrey C. and {Morris}, Robert L. and {Prsa}, Andrej and {Morton}, Timothy D. and {Still}, Martin and {Thompson}, Susan E. and {Mullally}, Fergal and {Endl}, Michael and {MacQueen}, Phillip J.},
        title = "{Planet Occurrence within 0.25 AU of Solar-type Stars from Kepler}",
      journal = {\apjs},
         year = 2012,
        month = aug,
       volume = {201},
       number = {2},
          eid = {15},
        pages = {15},
          doi = {10.1088/0067-0049/201/2/15},
archivePrefix = {arXiv},
       eprint = {1103.2541},
 primaryClass = {astro-ph.EP},
       adsurl = {https://ui.adsabs.harvard.edu/abs/2012ApJS..201...15H}
}

@ARTICLE{Hsu2019-KeplerDR25+GaiaDR2-OR,
       author = {{Hsu}, Danley C. and {Ford}, Eric B. and {Ragozzine}, Darin and {Ashby}, Keir},
        title = "{Occurrence Rates of Planets Orbiting FGK Stars: Combining Kepler DR25, Gaia DR2, and Bayesian Inference}",
      journal = {\aj},
         year = 2019,
        month = sep,
       volume = {158},
       number = {3},
          eid = {109},
        pages = {109},
          doi = {10.3847/1538-3881/ab31ab},
archivePrefix = {arXiv},
       eprint = {1902.01417},
 primaryClass = {astro-ph.EP},
       adsurl = {https://ui.adsabs.harvard.edu/abs/2019AJ....158..109H}
}

@ARTICLE{kane&gelino2012-eccentric-planets-HZ,
       author = {{Kane}, Stephen R. and {Gelino}, Dawn M.},
        title = "{The Habitable Zone and Extreme Planetary Orbits}",
      journal = {Astrobiology},
         year = 2012,
        month = oct,
       volume = {12},
       number = {10},
        pages = {940-945},
          doi = {10.1089/ast.2011.0798},
archivePrefix = {arXiv},
       eprint = {1205.2429},
 primaryClass = {astro-ph.EP},
       adsurl = {https://ui.adsabs.harvard.edu/abs/2012AsBio..12..940K}
}

@ARTICLE{Kane2013-Eccentricities,
       author = {{Kane}, Stephen R.},
        title = "{Completeness of Imaging Surveys for Eccentric Exoplanets}",
      journal = {\apj},
         year = 2013,
        month = mar,
       volume = {766},
       number = {1},
          eid = {10},
        pages = {10},
          doi = {10.1088/0004-637X/766/1/10},
archivePrefix = {arXiv},
       eprint = {1302.0010},
 primaryClass = {astro-ph.EP},
       adsurl = {https://ui.adsabs.harvard.edu/abs/2013ApJ...766...10K}
}

@ARTICLE{Kane2018-Eccentricity-MaximumAngSeparation,
       author = {{Kane}, Stephen R. and {Meshkat}, Tiffany and {Turnbull}, Margaret C.},
        title = "{Maximum Angular Separation Epochs for Exoplanet Imaging Observations}",
      journal = {\aj},
         year = 2018,
        month = dec,
       volume = {156},
       number = {6},
          eid = {267},
        pages = {267},
          doi = {10.3847/1538-3881/aae981},
archivePrefix = {arXiv},
       eprint = {1810.07328},
 primaryClass = {astro-ph.EP},
       adsurl = {https://ui.adsabs.harvard.edu/abs/2018AJ....156..267K}
}

@ARTICLE{Kasdin2006-Planet_Detection_SNR,
       author = {{Kasdin}, N. Jeremy and {Braems}, Isabelle},
        title = "{Linear and Bayesian Planet Detection Algorithms for the Terrestrial Planet Finder}",
      journal = {\apj},
         year = 2006,
        month = aug,
       volume = {646},
       number = {2},
        pages = {1260-1274},
          doi = {10.1086/505017},
archivePrefix = {arXiv},
       eprint = {astro-ph/0601028},
 primaryClass = {astro-ph},
       adsurl = {https://ui.adsabs.harvard.edu/abs/2006ApJ...646.1260K}
}

@ARTICLE{kipping2013-betaecc,
       author = {{Kipping}, D.~M.},
        title = "{Parametrizing the exoplanet eccentricity distribution with the beta  distribution.}",
      journal = {\mnras},
         year = 2013,
        month = jul,
       volume = {434},
        pages = {L51-L55},
          doi = {10.1093/mnrasl/slt075},
archivePrefix = {arXiv},
       eprint = {1306.4982},
 primaryClass = {astro-ph.EP},
       adsurl = {https://ui.adsabs.harvard.edu/abs/2013MNRAS.434L..51K}
}

@ARTICLE{kopparapu2013-hz,
       author = {{Kopparapu}, Ravi Kumar and {Ramirez}, Ramses and {Kasting}, James F. and {Eymet}, Vincent and {Robinson}, Tyler D. and {Mahadevan}, Suvrath and {Terrien}, Ryan C. and {Domagal-Goldman}, Shawn and {Meadows}, Victoria and {Deshpande}, Rohit},
        title = "{Habitable Zones around Main-sequence Stars: New Estimates}",
      journal = {\apj},
         year = 2013,
        month = mar,
       volume = {765},
       number = {2},
          eid = {131},
        pages = {131},
          doi = {10.1088/0004-637X/765/2/131},
archivePrefix = {arXiv},
       eprint = {1301.6674},
 primaryClass = {astro-ph.EP},
       adsurl = {https://ui.adsabs.harvard.edu/abs/2013ApJ...765..131K}
}

@ARTICLE{Li2025-RV-for-Orbital-Refinement,
       author = {{Li}, Zhexing and {Kane}, Stephen R. and {Blunt}, Sarah and {Harada}, Caleb K.},
        title = "{Radial Velocity Strategies for the Orbital Refinement of Exoplanet Direct Imaging Targets}",
      journal = {\pasp},
         year = 2025,
        month = oct,
       volume = {137},
       number = {10},
          eid = {104401},
        pages = {104401},
          doi = {10.1088/1538-3873/ae0520},
archivePrefix = {arXiv},
       eprint = {2509.17169},
 primaryClass = {astro-ph.EP},
       adsurl = {https://ui.adsabs.harvard.edu/abs/2025PASP..137j4401L}
}

@ARTICLE{Lunine2008-Completeness,
       author = {{Lunine}, J.~I. and {Fischer}, D. and {Hammel}, H. and {Henning}, T. and {Hillenbrand}, L. and {Kasting}, J. and {Laughlin}, G. and {Macintosh}, B. and {Marley}, M. and {Melnick}, G. and {Monet}, D. and {Noecker}, C. and {Peale}, S. and {Quirrenbach}, A. and {Seager}, S. and {Winn}, J.},
        title = "{Worlds Beyond: A Strategy for the Detection and Characterization of Exoplanets}",
      journal = {arXiv e-prints},
         year = 2008,
        month = aug,
          eid = {arXiv:0808.2754},
        pages = {arXiv:0808.2754},
          doi = {10.48550/arXiv.0808.2754},
archivePrefix = {arXiv},
       eprint = {0808.2754},
 primaryClass = {astro-ph},
       adsurl = {https://ui.adsabs.harvard.edu/abs/2008arXiv0808.2754L}
}

@ARTICLE{LUVOIRFinalReport2020,
       author = {{The LUVOIR Team}},
        title = "{The LUVOIR Mission Concept Study Final Report}",
      journal = {arXiv e-prints},
         year = 2019,
        month = dec,
          eid = {arXiv:1912.06219},
        pages = {arXiv:1912.06219},
          doi = {10.48550/arXiv.1912.06219},
archivePrefix = {arXiv},
       eprint = {1912.06219},
 primaryClass = {astro-ph.IM},
       adsurl = {https://ui.adsabs.harvard.edu/abs/2019arXiv191206219T}
}

@misc{mamajek2024-starlist,
  title = {NASA Exoplanet Exploration Program (ExEP) Mission Star List for the Habitable Worlds Observatory (2023)},
  author = {Eric Mamajek and Karl Stapelfeldt},
  year = {2024},
  eprint = {2402.12414},
  archivePrefix = {arXiv},
  primaryClass = {astro-ph.IM},
  url = {https://arxiv.org/abs/2402.12414}
}

@INPROCEEDINGS{Morgan2019-EXOSIMS,
       author = {{Morgan}, Rhonda and {Savransky}, Dmitry and {Turmon}, Michael and {Mennesson}, Bertrand and {Mamajek}, Eric and {Shaklan}, Stuart and {Soto}, Gabriel and {Stapelfeldt}, Karl and {Dula}, Walker and {Keithly}, Dean},
        title = "{Standard exoplanet yield evaluation for the LUVOIR and HabEx concept studies}",
    booktitle = {Society of Photo-Optical Instrumentation Engineers (SPIE) Conference Series},
         year = 2019,
       series = {Society of Photo-Optical Instrumentation Engineers (SPIE) Conference Series},
       volume = {11117},
        month = sep,
          eid = {1111701},
        pages = {1111701},
          doi = {10.1117/12.2530668},
       adsurl = {https://ui.adsabs.harvard.edu/abs/2019SPIE11117E..01M}
}

@ARTICLE{Morgan2021-EPRVYield,
       author = {{Morgan}, Rhonda and {Savransky}, Dmitry and {Turmon}, Michael and {Mennesson}, Bertrand and {Dula}, Walker and {Keithly}, Dean and {Mamajek}, Eric E. and {Newman}, Patrick and {Plavchan}, Peter and {Robinson}, Tyler D. and {Roudier}, Gael and {Stark}, Chris},
        title = "{Faster Exo-Earth yield for HabEx and LUVOIR via extreme precision radial velocity prior knowledge}",
      journal = {Journal of Astronomical Telescopes, Instruments, and Systems},
         year = 2021,
        month = apr,
       volume = {7},
          eid = {021220},
        pages = {021220},
          doi = {10.1117/1.JATIS.7.2.021220},
       adsurl = {https://ui.adsabs.harvard.edu/abs/2021JATIS...7b1220M}
}

@INPROCEEDINGS{Morgan2022,
       author = {{Morgan}, Rhonda and {Savransky}, Dmitry and {Turmon}, Michael and {Genszler}, Grace and {Mamajek}, Eric E. and {Robinson}, Tyler D. and {Stapelfeldt}, Karl},
        title = "{An exploration of expected number of exoplanets for a 6m class direct imaging observatory}",
    booktitle = {Space Telescopes and Instrumentation 2022: Optical, Infrared, and Millimeter Wave},
         year = 2022,
       editor = {{Coyle}, Laura E. and {Matsuura}, Shuji and {Perrin}, Marshall D.},
       series = {Society of Photo-Optical Instrumentation Engineers (SPIE) Conference Series},
       volume = {12180},
        month = aug,
          eid = {1218020},
        pages = {1218020},
          doi = {10.1117/12.2630609},
       adsurl = {https://ui.adsabs.harvard.edu/abs/2022SPIE12180E..20M}
}

@INPROCEEDINGS{Morgan2024,
       author = {{Morgan}, Rhonda and {Savransky}, Dmitry and {Turmon}, Michael and {Damiano}, Mario and {Hu}, Renyu and {Mennesson}, Bertrand and {Mamajek}, Eric E. and {Robinson}, Tyler D. and {Tokadjian}, Armen},
        title = "{HWO yield sensitivities in the NIR and NUV}",
    booktitle = {Space Telescopes and Instrumentation 2024: Optical, Infrared, and Millimeter Wave},
         year = 2024,
       editor = {{Coyle}, Laura E. and {Matsuura}, Shuji and {Perrin}, Marshall D.},
       series = {Society of Photo-Optical Instrumentation Engineers (SPIE) Conference Series},
       volume = {13092},
        month = aug,
          eid = {130925M},
        pages = {130925M},
          doi = {10.1117/12.3020858},
archivePrefix = {arXiv},
       eprint = {2410.16492},
 primaryClass = {astro-ph.EP},
       adsurl = {https://ui.adsabs.harvard.edu/abs/2024SPIE13092E..5MM}
}

@ARTICLE{Morrissey2023-RomanEMCCD,
       author = {{Morrissey}, Patrick and {Harding}, Leon and {Bush}, Nathan and {Bottom}, Michael and {Nemati}, Bijan and {Daniel}, Andrew and {Jun}, Bongim and {Martinez}, Luz Maria Sierra and {Desai}, Niyati and {Barry}, Dave and {Davis}, Rhonda-Topaz and {Demers}, Richard and {Hall}, David and {Holland}, Andrew and {Turner}, Pete and {Shortt}, Brian},
        title = "{Flight photon counting electron multiplying charge coupled device development for the Roman Space Telescope coronagraph instrument}",
      journal = {Journal of Astronomical Telescopes, Instruments, and Systems},
         year = 2023,
        month = jan,
       volume = {9},
          eid = {016003},
        pages = {016003},
          doi = {10.1117/1.JATIS.9.1.016003},
       adsurl = {https://ui.adsabs.harvard.edu/abs/2023JATIS...9a6003M}
}

@ARTICLE{Mulders2015-OR-StellarMass,
       author = {{Mulders}, Gijs D. and {Pascucci}, Ilaria and {Apai}, D{\'a}niel},
        title = "{A Stellar-mass-dependent Drop in Planet Occurrence Rates}",
      journal = {\apj},
         year = 2015,
        month = jan,
       volume = {798},
       number = {2},
          eid = {112},
        pages = {112},
          doi = {10.1088/0004-637X/798/2/112},
archivePrefix = {arXiv},
       eprint = {1406.7356},
 primaryClass = {astro-ph.EP},
       adsurl = {https://ui.adsabs.harvard.edu/abs/2015ApJ...798..112M}
}

@ARTICLE{Nagpal2023-EccHyperpriors,
       author = {{Nagpal}, Vighnesh and {Blunt}, Sarah and {Bowler}, Brendan P. and {Dupuy}, Trent J. and {Nielsen}, Eric L. and {Wang}, Jason J.},
        title = "{The Impact of Bayesian Hyperpriors on the Population-level Eccentricity Distribution of Imaged Planets}",
      journal = {\aj},
         year = 2023,
        month = feb,
       volume = {165},
       number = {2},
          eid = {32},
        pages = {32},
          doi = {10.3847/1538-3881/ac9fd2},
archivePrefix = {arXiv},
       eprint = {2211.02121},
 primaryClass = {astro-ph.EP},
       adsurl = {https://ui.adsabs.harvard.edu/abs/2023AJ....165...32N}
}

@ARTICLE{Nayak2017-RadiusAlbedoDegeneracy,
       author = {{Nayak}, Michael and {Lupu}, Roxana and {Marley}, Mark S. and {Fortney}, Jonathan J. and {Robinson}, Tyler and {Lewis}, Nikole},
        title = "{Atmospheric Retrieval for Direct Imaging Spectroscopy of Gas Giants in Reflected Light. II. Orbital Phase and Planetary Radius}",
      journal = {\pasp},
         year = 2017,
        month = mar,
       volume = {129},
       number = {973},
        pages = {034401},
          doi = {10.1088/1538-3873/129/973/034401},
archivePrefix = {arXiv},
       eprint = {1612.00342},
 primaryClass = {astro-ph.EP},
       adsurl = {https://ui.adsabs.harvard.edu/abs/2017PASP..129c4401N}
}

@INPROCEEDINGS{Nemati_Stahl2024-HWOErrorBudget,
       author = {{Nemati}, Bijan and {Stahl}, H. Philip},
        title = "{Leveraging the Roman coronagraph approach for the HWO error budget}",
    booktitle = {Space Telescopes and Instrumentation 2024: Optical, Infrared, and Millimeter Wave},
         year = 2024,
       editor = {{Coyle}, Laura E. and {Matsuura}, Shuji and {Perrin}, Marshall D.},
       series = {Society of Photo-Optical Instrumentation Engineers (SPIE) Conference Series},
       volume = {13092},
        month = aug,
          eid = {130925J},
        pages = {130925J},
          doi = {10.1117/12.3021198},
       adsurl = {https://ui.adsabs.harvard.edu/abs/2024SPIE13092E..5JN}
}

@ARTICLE{Nielsen2008-NACO,
       author = {{Nielsen}, Eric L. and {Close}, Laird M. and {Biller}, Beth A. and {Masciadri}, Elena and {Lenzen}, Rainer},
        title = "{Constraints on Extrasolar Planet Populations from VLT NACO/SDI and MMT SDI and Direct Adaptive Optics Imaging Surveys: Giant Planets are Rare at Large Separations}",
      journal = {\apj},
         year = 2008,
        month = feb,
       volume = {674},
       number = {1},
        pages = {466-481},
          doi = {10.1086/524344},
archivePrefix = {arXiv},
       eprint = {0706.4331},
 primaryClass = {astro-ph},
       adsurl = {https://ui.adsabs.harvard.edu/abs/2008ApJ...674..466N}
}

@ARTICLE{Nielsen&Close2010-MCCompleteness,
       author = {{Nielsen}, Eric L. and {Close}, Laird M.},
        title = "{A Uniform Analysis of 118 Stars with High-contrast Imaging: Long-period Extrasolar Giant Planets are Rare Around Sun-like Stars}",
      journal = {\apj},
         year = 2010,
        month = jul,
       volume = {717},
       number = {2},
        pages = {878-896},
          doi = {10.1088/0004-637X/717/2/878},
archivePrefix = {arXiv},
       eprint = {0909.4531},
 primaryClass = {astro-ph.EP},
       adsurl = {https://ui.adsabs.harvard.edu/abs/2010ApJ...717..878N}
}

@ARTICLE{nielsen2014-mcmc,
       author = {{Nielsen}, Eric L. and {Liu}, Michael C. and {Wahhaj}, Zahed and {Biller}, Beth A. and {Hayward}, Thomas L. and {Males}, Jared R. and {Close}, Laird M. and {Morzinski}, Katie M. and {Skemer}, Andrew J. and {Kuchner}, Marc J. and {Rodigas}, Timothy J. and {Hinz}, Philip M. and {Chun}, Mark and {Ftaclas}, Christ and {Toomey}, Douglas W.},
        title = "{The Gemini NICI Planet-Finding Campaign: The Orbit of the Young Exoplanet {\ensuremath{\beta}} Pictoris b}",
      journal = {\apj},
         year = 2014,
        month = oct,
       volume = {794},
       number = {2},
          eid = {158},
        pages = {158},
          doi = {10.1088/0004-637X/794/2/158},
archivePrefix = {arXiv},
       eprint = {1403.7195},
 primaryClass = {astro-ph.EP},
       adsurl = {https://ui.adsabs.harvard.edu/abs/2014ApJ...794..158N}
}

@ARTICLE{Nielsen2019,
       author = {{Nielsen}, Eric L. and {De Rosa}, Robert J. and {Macintosh}, Bruce and {Wang}, Jason J. and {Ruffio}, Jean-Baptiste and {Chiang}, Eugene and {Marley}, Mark S. and {Saumon}, Didier and {Savransky}, Dmitry and {Ammons}, S. Mark and {Bailey}, Vanessa P. and {Barman}, Travis and {Blain}, C{\'e}lia and {Bulger}, Joanna and {Burrows}, Adam and {Chilcote}, Jeffrey and {Cotten}, Tara and {Czekala}, Ian and {Doyon}, Rene and {Duch{\^e}ne}, Gaspard and {Esposito}, Thomas M. and {Fabrycky}, Daniel and {Fitzgerald}, Michael P. and {Follette}, Katherine B. and {Fortney}, Jonathan J. and {Gerard}, Benjamin L. and {Goodsell}, Stephen J. and {Graham}, James R. and {Greenbaum}, Alexandra Z. and {Hibon}, Pascale and {Hinkley}, Sasha and {Hirsch}, Lea A. and {Hom}, Justin and {Hung}, Li-Wei and {Dawson}, Rebekah Ilene and {Ingraham}, Patrick and {Kalas}, Paul and {Konopacky}, Quinn and {Larkin}, James E. and {Lee}, Eve J. and {Lin}, Jonathan W. and {Maire}, J{\'e}r{\^o}me and {Marchis}, Franck and {Marois}, Christian and {Metchev}, Stanimir and {Millar-Blanchaer}, Maxwell A. and {Morzinski}, Katie M. and {Oppenheimer}, Rebecca and {Palmer}, David and {Patience}, Jennifer and {Perrin}, Marshall and {Poyneer}, Lisa and {Pueyo}, Laurent and {Rafikov}, Roman R. and {Rajan}, Abhijith and {Rameau}, Julien and {Rantakyr{\"o}}, Fredrik T. and {Ren}, Bin and {Schneider}, Adam C. and {Sivaramakrishnan}, Anand and {Song}, Inseok and {Soummer}, Remi and {Tallis}, Melisa and {Thomas}, Sandrine and {Ward-Duong}, Kimberly and {Wolff}, Schuyler},
        title = "{The Gemini Planet Imager Exoplanet Survey: Giant Planet and Brown Dwarf Demographics from 10 to 100 au}",
      journal = {\aj},
         year = 2019,
        month = jul,
       volume = {158},
       number = {1},
          eid = {13},
        pages = {13},
          doi = {10.3847/1538-3881/ab16e9},
archivePrefix = {arXiv},
       eprint = {1904.05358},
 primaryClass = {astro-ph.EP},
       adsurl = {https://ui.adsabs.harvard.edu/abs/2019AJ....158...13N}
}

@ARTICLE{ONeil2019-IncompleteOrbits,
       author = {{O'Neil}, K. Kosmo and {Martinez}, G.~D. and {Hees}, A. and {Ghez}, A.~M. and {Do}, T. and {Witzel}, G. and {Konopacky}, Q. and {Becklin}, E.~E. and {Chu}, D.~S. and {Lu}, J.~R. and {Matthews}, K. and {Sakai}, S.},
        title = "{Improving Orbit Estimates for Incomplete Orbits with a New Approach to Priors: with Applications from Black Holes to Planets}",
      journal = {\aj},
         year = 2019,
        month = jul,
       volume = {158},
       number = {1},
          eid = {4},
        pages = {4},
          doi = {10.3847/1538-3881/ab1d66},
archivePrefix = {arXiv},
       eprint = {1809.05490},
 primaryClass = {astro-ph.EP},
       adsurl = {https://ui.adsabs.harvard.edu/abs/2019AJ....158....4O}
}

@ARTICLE{Ormel&Liu2018,
       author = {{Ormel}, Chris W. and {Liu}, Beibei},
        title = "{Catching drifting pebbles. II. A stochastic equation of motion for pebbles}",
      journal = {\aap},
         year = 2018,
        month = aug,
       volume = {615},
          eid = {A178},
        pages = {A178},
          doi = {10.1051/0004-6361/201732562},
archivePrefix = {arXiv},
       eprint = {1803.06150},
 primaryClass = {astro-ph.EP},
       adsurl = {https://ui.adsabs.harvard.edu/abs/2018A&A...615A.178O}
}

@ARTICLE{petigura2013-keplerOR,
       author = {{Petigura}, Erik A. and {Howard}, Andrew W. and {Marcy}, Geoffrey W.},
        title = "{Prevalence of Earth-size planets orbiting Sun-like stars}",
      journal = {Proceedings of the National Academy of Science},
         year = 2013,
        month = nov,
       volume = {110},
       number = {48},
        pages = {19273-19278},
          doi = {10.1073/pnas.1319909110},
archivePrefix = {arXiv},
       eprint = {1311.6806},
 primaryClass = {astro-ph.EP},
       adsurl = {https://ui.adsabs.harvard.edu/abs/2013PNAS..11019273P}
}

@ARTICLE{Plavchan2024-DIYield,
       author = {{Plavchan}, Peter and {Berberian}, Jr, John E. and {Kane}, Stephen R and {Morgan}, Rhonda and {Peretz}, Eliad and {Economon}, Sophia},
        title = "{Analytic relations assessing the impact of precursor knowledge and key mission parameters on direct imaging survey yield}",
      journal = {arXiv e-prints},
         year = 2024,
        month = jan,
          eid = {arXiv:2401.02039},
        pages = {arXiv:2401.02039},
          doi = {10.48550/arXiv.2401.02039},
archivePrefix = {arXiv},
       eprint = {2401.02039},
 primaryClass = {astro-ph.EP},
       adsurl = {https://ui.adsabs.harvard.edu/abs/2024arXiv240102039P}
}

@ARTICLE{pogorelyuk2022-deconfuser,
       author = {{Pogorelyuk}, Leonid and {Fitzgerald}, Riley and {Vlahakis}, Sophia and {Morgan}, Rhonda and {Cahoy}, Kerri},
        title = "{Deconfusing Detections in Directly Imaged Multiplanet Systems}",
      journal = {\apj},
         year = 2022,
        month = oct,
       volume = {937},
       number = {2},
          eid = {66},
        pages = {66},
          doi = {10.3847/1538-4357/ac8d56},
       adsurl = {https://ui.adsabs.harvard.edu/abs/2022ApJ...937...66P}
}

@ARTICLE{RomeroWolf2021-StarshadeRendezvous,
       author = {{Romero-Wolf}, Andrew and {Bryden}, Geoffrey and {Agnes}, Greg and {Arenberg}, Jonathan W. and {Bradford}, Samuel Case and {D'Amico}, Simone and {Debes}, John and {Greenhouse}, Matt and {Hu}, Renyu and {Matousek}, Steve and {Rhodes}, Jason and {Ziemer}, John},
        title = "{Starshade Rendezvous: exoplanet orbit constraints from multi-epoch direct imaging}",
      journal = {Journal of Astronomical Telescopes, Instruments, and Systems},
         year = 2021,
        month = apr,
       volume = {7},
          eid = {021219},
        pages = {021219},
          doi = {10.1117/1.JATIS.7.2.021219},
       adsurl = {https://ui.adsabs.harvard.edu/abs/2021JATIS...7b1219R}
}

@ARTICLE{Sagear2023-smallPlanetEcc,
       author = {{Sagear}, Sheila and {Ballard}, Sarah},
        title = "{The orbital eccentricity distribution of planets orbiting M dwarfs}",
      journal = {Proceedings of the National Academy of Science},
         year = 2023,
        month = may,
       volume = {120},
       number = {23},
          eid = {e2217398120},
        pages = {e2217398120},
          doi = {10.1073/pnas.2217398120},
archivePrefix = {arXiv},
       eprint = {2305.17157},
 primaryClass = {astro-ph.EP},
       adsurl = {https://ui.adsabs.harvard.edu/abs/2023PNAS..12017398S}
}

@ARTICLE{Sanghavi2026-RadiusAlbedoDegeneracy,
       author = {{Sanghavi}, Suniti and {West}, Robert A. and {Chen}, Pin},
        title = "{Multi-epoch ultraviolet observables for breaking the radius-albedo degeneracy in directly imaged exoplanets}",
      journal = {arXiv e-prints},
         year = 2026,
        month = aug,
          eid = {arXiv:2608.06649},
        pages = {arXiv:2608.06649},
          doi = {10.48550/arXiv.2608.06649},
archivePrefix = {arXiv},
       eprint = {2608.06649},
 primaryClass = {astro-ph.EP},
       adsurl = {https://ui.adsabs.harvard.edu/abs/2026arXiv260806649S}
}

@ARTICLE{Savransky2010,
       author = {{Savransky}, Dmitry and {Kasdin}, N. Jeremy and {Cady}, Eric},
        title = "{Analyzing the Designs of Planet-Finding Missions}",
      journal = {\pasp},
         year = 2010,
        month = apr,
       volume = {122},
       number = {890},
        pages = {401},
          doi = {10.1086/652181},
archivePrefix = {arXiv},
       eprint = {0903.4915},
 primaryClass = {astro-ph.IM},
       adsurl = {https://ui.adsabs.harvard.edu/abs/2010PASP..122..401S}
}

@ARTICLE{Savransky2016-exosims1,
       author = {{Savransky}, Dmitry and {Garrett}, Daniel},
        title = "{WFIRST-AFTA coronagraph science yield modeling with EXOSIMS}",
      journal = {Journal of Astronomical Telescopes, Instruments, and Systems},
         year = 2016,
        month = jan,
       volume = {2},
          eid = {011006},
        pages = {011006},
          doi = {10.1117/1.JATIS.2.1.011006},
archivePrefix = {arXiv},
       eprint = {1511.02869},
 primaryClass = {astro-ph.IM},
       adsurl = {https://ui.adsabs.harvard.edu/abs/2016JATIS...2a1006S}
}

@ARTICLE{Silburt2015_KeplerPop,
       author = {{Silburt}, Ari and {Gaidos}, Eric and {Wu}, Yanqin},
        title = "{A Statistical Reconstruction of the Planet Population around Kepler Solar-type Stars}",
      journal = {\apj},
         year = 2015,
        month = feb,
       volume = {799},
       number = {2},
          eid = {180},
        pages = {180},
          doi = {10.1088/0004-637X/799/2/180},
archivePrefix = {arXiv},
       eprint = {1406.6048},
 primaryClass = {astro-ph.EP},
       adsurl = {https://ui.adsabs.harvard.edu/abs/2015ApJ...799..180S}
}

@ARTICLE{Spohn2026-HWOFieldofRegard,
       author = {{Spohn}, Corey and {Stark}, Christopher C. and {Savransky}, Dmitry and {Latouf}, Natasha},
        title = "{Understanding HWO's Field of Regard and Characterization Requirement Trade Space with a Dynamic Observation Scheduling Algorithm}",
      journal = {arXiv e-prints},
         year = 2026,
        month = apr,
          eid = {arXiv:2604.22023},
        pages = {arXiv:2604.22023},
          doi = {10.48550/arXiv.2604.22023},
archivePrefix = {arXiv},
       eprint = {2604.22023},
 primaryClass = {astro-ph.IM},
       adsurl = {https://ui.adsabs.harvard.edu/abs/2026arXiv260422023S}
}

@ARTICLE{Stark2014-AYO,
       author = {{Stark}, Christopher C. and {Roberge}, Aki and {Mandell}, Avi and {Robinson}, Tyler D.},
        title = "{Maximizing the ExoEarth Candidate Yield from a Future Direct Imaging Mission}",
      journal = {\apj},
         year = 2014,
        month = nov,
       volume = {795},
       number = {2},
          eid = {122},
        pages = {122},
          doi = {10.1088/0004-637X/795/2/122},
archivePrefix = {arXiv},
       eprint = {1409.5128},
 primaryClass = {astro-ph.SR},
       adsurl = {https://ui.adsabs.harvard.edu/abs/2014ApJ...795..122S}
}

@ARTICLE{Stark2015-ApertureSizeDIMission,
       author = {{Stark}, Christopher C. and {Roberge}, Aki and {Mandell}, Avi and {Clampin}, Mark and {Domagal-Goldman}, Shawn D. and {McElwain}, Michael W. and {Stapelfeldt}, Karl R.},
        title = "{Lower Limits on Aperture Size for an ExoEarth Detecting Coronagraphic Mission}",
      journal = {\apj},
         year = 2015,
        month = aug,
       volume = {808},
       number = {2},
          eid = {149},
        pages = {149},
          doi = {10.1088/0004-637X/808/2/149},
archivePrefix = {arXiv},
       eprint = {1506.01723},
 primaryClass = {astro-ph.SR},
       adsurl = {https://ui.adsabs.harvard.edu/abs/2015ApJ...808..149S}
}

@INPROCEEDINGS{Stark2016-Coronagraphs,
       author = {{Stark}, Christopher C. and {Cady}, Eric J. and {Clampin}, Mark and {Domagal-Goldman}, Shawn and {Lisman}, Doug and {Mandell}, Avi M. and {McElwain}, Michael W. and {Roberge}, Aki and {Robinson}, Tyler D. and {Savransky}, Dmitry and {Shaklan}, Stuart B. and {Stapelfeldt}, Karl R.},
        title = "{A direct comparison of exoEarth yields for starshades and coronagraphs}",
    booktitle = {Space Telescopes and Instrumentation 2016: Optical, Infrared, and Millimeter Wave},
         year = 2016,
       editor = {{MacEwen}, Howard A. and {Fazio}, Giovanni G. and {Lystrup}, Makenzie and {Batalha}, Natalie and {Siegler}, Nicholas and {Tong}, Edward C.},
       series = {Society of Photo-Optical Instrumentation Engineers (SPIE) Conference Series},
       volume = {9904},
        month = jul,
          eid = {99041U},
        pages = {99041U},
          doi = {10.1117/12.2233201},
       adsurl = {https://ui.adsabs.harvard.edu/abs/2016SPIE.9904E..1US}
}

@ARTICLE{Stark2019-ExoEarthYield,
       author = {{Stark}, Christopher C. and {Belikov}, Rus and {Bolcar}, Matthew R. and {Cady}, Eric and {Crill}, Brendan P. and {Ertel}, Steve and {Groff}, Tyler and {Hildebrandt}, Sergi and {Krist}, John and {Lisman}, P. Douglas and {Mazoyer}, Johan and {Mennesson}, Bertrand and {Nemati}, Bijan and {Pueyo}, Laurent and {Rauscher}, Bernard J. and {Riggs}, A.~J. and {Ruane}, Garreth and {Shaklan}, Stuart B. and {Sirbu}, Dan and {Soummer}, Remi and {Laurent}, Kathryn St. and {Zimmerman}, Neil},
        title = "{ExoEarth yield landscape for future direct imaging space telescopes}",
      journal = {Journal of Astronomical Telescopes, Instruments, and Systems},
         year = 2019,
        month = apr,
       volume = {5},
          eid = {024009},
        pages = {024009},
          doi = {10.1117/1.JATIS.5.2.024009},
archivePrefix = {arXiv},
       eprint = {1904.11988},
 primaryClass = {astro-ph.EP},
       adsurl = {https://ui.adsabs.harvard.edu/abs/2019JATIS...5b4009S}
}

@ARTICLE{stark2024-HWOYield,
       author = {{Stark}, Christopher C. and {Mennesson}, Bertrand and {Bryson}, Steve and {Ford}, Eric B. and {Robinson}, Tyler D. and {Belikov}, Ruslan and {Bolcar}, Matthew R. and {Feinberg}, Lee D. and {Guyon}, Olivier and {Latouf}, Natasha and {Mandell}, Avi M. and {Rauscher}, Bernard J. and {Sirbu}, Dan and {Tuchow}, Noah W.},
        title = "{Paths to robust exoplanet science yield margin for the Habitable Worlds Observatory}",
      journal = {Journal of Astronomical Telescopes, Instruments, and Systems},
         year = 2024,
        month = jul,
       volume = {10},
          eid = {034006},
        pages = {034006},
          doi = {10.1117/1.JATIS.10.3.034006},
archivePrefix = {arXiv},
       eprint = {2405.19418},
 primaryClass = {astro-ph.EP},
       adsurl = {https://ui.adsabs.harvard.edu/abs/2024JATIS..10c4006S}
}

@ARTICLE{Tuchow2024-HPICList,
       author = {{Tuchow}, Noah W. and {Stark}, Christopher C. and {Mamajek}, Eric},
        title = "{HPIC: The Habitable Worlds Observatory Preliminary Input Catalog}",
      journal = {\aj},
         year = 2024,
        month = mar,
       volume = {167},
       number = {3},
          eid = {139},
        pages = {139},
          doi = {10.3847/1538-3881/ad25ec},
       adsurl = {https://ui.adsabs.harvard.edu/abs/2024AJ....167..139T}
}

@ARTICLE{VanEylen2019-SmallPlanetEcc,
       author = {{Van Eylen}, Vincent and {Albrecht}, Simon and {Huang}, Xu and {MacDonald}, Mariah G. and {Dawson}, Rebekah I. and {Cai}, Maxwell X. and {Foreman-Mackey}, Daniel and {Lundkvist}, Mia S. and {Silva Aguirre}, Victor and {Snellen}, Ignas and {Winn}, Joshua N.},
        title = "{The Orbital Eccentricity of Small Planet Systems}",
      journal = {\aj},
         year = 2019,
        month = feb,
       volume = {157},
       number = {2},
          eid = {61},
        pages = {61},
          doi = {10.3847/1538-3881/aaf22f},
archivePrefix = {arXiv},
       eprint = {1807.00549},
 primaryClass = {astro-ph.EP},
       adsurl = {https://ui.adsabs.harvard.edu/abs/2019AJ....157...61V}
}

@ARTICLE{Vigan2021-SPHERE,
       author = {{Vigan}, A. and {Fontanive}, C. and {Meyer}, M. and {Biller}, B. and {Bonavita}, M. and {Feldt}, M. and {Desidera}, S. and {Marleau}, G. -D. and {Emsenhuber}, A. and {Galicher}, R. and {Rice}, K. and {Forgan}, D. and {Mordasini}, C. and {Gratton}, R. and {Le Coroller}, H. and {Maire}, A. -L. and {Cantalloube}, F. and {Chauvin}, G. and {Cheetham}, A. and {Hagelberg}, J. and {Lagrange}, A. -M. and {Langlois}, M. and {Bonnefoy}, M. and {Beuzit}, J. -L. and {Boccaletti}, A. and {D'Orazi}, V. and {Delorme}, P. and {Dominik}, C. and {Henning}, Th. and {Janson}, M. and {Lagadec}, E. and {Lazzoni}, C. and {Ligi}, R. and {Menard}, F. and {Mesa}, D. and {Messina}, S. and {Moutou}, C. and {M{\"u}ller}, A. and {Perrot}, C. and {Samland}, M. and {Schmid}, H.~M. and {Schmidt}, T. and {Sissa}, E. and {Turatto}, M. and {Udry}, S. and {Zurlo}, A. and {Abe}, L. and {Antichi}, J. and {Asensio-Torres}, R. and {Baruffolo}, A. and {Baudoz}, P. and {Baudrand}, J. and {Bazzon}, A. and {Blanchard}, P. and {Bohn}, A.~J. and {Brown Sevilla}, S. and {Carbillet}, M. and {Carle}, M. and {Cascone}, E. and {Charton}, J. and {Claudi}, R. and {Costille}, A. and {De Caprio}, V. and {Delboulb{\'e}}, A. and {Dohlen}, K. and {Engler}, N. and {Fantinel}, D. and {Feautrier}, P. and {Fusco}, T. and {Gigan}, P. and {Girard}, J.~H. and {Giro}, E. and {Gisler}, D. and {Gluck}, L. and {Gry}, C. and {Hubin}, N. and {Hugot}, E. and {Jaquet}, M. and {Kasper}, M. and {Le Mignant}, D. and {Llored}, M. and {Madec}, F. and {Magnard}, Y. and {Martinez}, P. and {Maurel}, D. and {M{\"o}ller-Nilsson}, O. and {Mouillet}, D. and {Moulin}, T. and {Orign{\'e}}, A. and {Pavlov}, A. and {Perret}, D. and {Petit}, C. and {Pragt}, J. and {Puget}, P. and {Rabou}, P. and {Ramos}, J. and {Rickman}, E.~L. and {Rigal}, F. and {Rochat}, S. and {Roelfsema}, R. and {Rousset}, G. and {Roux}, A. and {Salasnich}, B. and {Sauvage}, J. -F. and {Sevin}, A. and {Soenke}, C. and {Stadler}, E. and {Suarez}, M. and {Wahhaj}, Z. and {Weber}, L. and {Wildi}, F.},
        title = "{The SPHERE infrared survey for exoplanets (SHINE). III. The demographics of young giant exoplanets below 300 au with SPHERE}",
      journal = {\aap},
         year = 2021,
        month = jul,
       volume = {651},
          eid = {A72},
        pages = {A72},
          doi = {10.1051/0004-6361/202038107},
archivePrefix = {arXiv},
       eprint = {2007.06573},
 primaryClass = {astro-ph.EP},
       adsurl = {https://ui.adsabs.harvard.edu/abs/2021A&A...651A..72V}
}

@INPROCEEDINGS{Ygouf2016-WFIRSTCoronagraph,
       author = {{Ygouf}, Marie and {Zimmerman}, Neil T. and {Pueyo}, Laurent and {Soummer}, R{\'e}mi and {Perrin}, Marshall D. and {Mennesson}, Bertrand E. and {Krist}, John E. and {Vasisht}, Gautam and {Nemati}, Bijan and {Macintosh}, Bruce A.},
        title = "{Data processing and algorithm development for the WFIRST coronagraph: comparison of RDI and ADI strategies and impact of spatial sampling on post-processing}",
    booktitle = {Space Telescopes and Instrumentation 2016: Optical, Infrared, and Millimeter Wave},
         year = 2016,
       editor = {{MacEwen}, Howard A. and {Fazio}, Giovanni G. and {Lystrup}, Makenzie and {Batalha}, Natalie and {Siegler}, Nicholas and {Tong}, Edward C.},
       series = {Society of Photo-Optical Instrumentation Engineers (SPIE) Conference Series},
       volume = {9904},
        month = jul,
          eid = {99045M},
        pages = {99045M},
          doi = {10.1117/12.2231581},
       adsurl = {https://ui.adsabs.harvard.edu/abs/2016SPIE.9904E..5MY}
}

@ARTICLE{Young2024-DecisionTree,
       author = {{Young}, Amber V. and {Crouse}, Jaime and {Arney}, Giada and {Domagal-Goldman}, Shawn and {Robinson}, Tyler D. and {Bastelberger}, Sandra T.},
        title = "{Retrievals Applied to a Decision Tree Framework Can Characterize Earthlike Exoplanet Analogs}",
      journal = {\psj},
         year = 2024,
        month = jan,
       volume = {5},
       number = {1},
          eid = {7},
        pages = {7},
          doi = {10.3847/PSJ/ad09b1},
archivePrefix = {arXiv},
       eprint = {2311.07530},
 primaryClass = {astro-ph.EP},
       adsurl = {https://ui.adsabs.harvard.edu/abs/2024PSJ.....5....7Y}
}

@INPROCEEDINGS{Wilkins2014-HighContrastEMCCD,
       author = {{Wilkins}, Ashlee N. and {McElwain}, Michael W. and {Norton}, Timothy J. and {Rauscher}, Bernie J. and {Rothe}, Johannes F. and {Malatesta}, Michael and {Hilton}, George M. and {Bubeck}, James R. and {Grady}, Carol A. and {Lindler}, Don J.},
        title = "{Characterization of a photon counting EMCCD for space-based high contrast imaging spectroscopy of extrasolar planets}",
    booktitle = {High Energy, Optical, and Infrared Detectors for Astronomy VI},
         year = 2014,
       editor = {{Holland}, Andrew D. and {Beletic}, James},
       series = {Society of Photo-Optical Instrumentation Engineers (SPIE) Conference Series},
       volume = {9154},
        month = jul,
          eid = {91540C},
        pages = {91540C},
          doi = {10.1117/12.2055346},
archivePrefix = {arXiv},
       eprint = {1407.0701},
 primaryClass = {astro-ph.IM},
       adsurl = {https://ui.adsabs.harvard.edu/abs/2014SPIE.9154E..0CW}
}
\bibliographystyle{aasjournalv7.1}

\end{document}